\documentclass[11pt,letterpaper]{article}
\usepackage[T1]{fontenc}
\usepackage{lmodern}
\usepackage[margin=1.08in]{geometry}
\usepackage{mathtools,amssymb,amsthm,booktabs,graphicx,microtype}
\usepackage[round,authoryear]{natbib}
\usepackage[hidelinks]{hyperref}
\usepackage[section]{placeins}
\newtheorem{theorem}{Theorem}[section]
\newtheorem{lemma}[theorem]{Lemma}
\newtheorem{proposition}[theorem]{Proposition}
\newtheorem{corollary}[theorem]{Corollary}
\theoremstyle{remark}
\newtheorem{remark}[theorem]{Remark}
\numberwithin{equation}{section}
\allowdisplaybreaks[1]
\graphicspath{{figures/}}
\hypersetup{
  hidelinks,
  pdftitle={Spread Comparative Statics in Finite-Horizon Portfolio Choice with Constant Relative Risk Aversion and Consumption},
  pdfauthor={Jintao Li},
  pdfsubject={Finite-horizon portfolio choice with proportional transaction costs, constant relative risk aversion, and consumption},
  pdfkeywords={transaction costs, CRRA utility, consumption, comparative statics, free boundaries, singular stochastic control}
}

\newcommand{\dd}{\,\mathrm d}
\newcommand{\E}{\mathbb E}
\newcommand{\CE}{\operatorname{CE}}

\title{Spread Comparative Statics in Finite-Horizon Portfolio Choice with
Constant Relative Risk Aversion and Consumption}
\author{Jintao Li\thanks{New Energy, NUS (Chongqing) Research Institute,
Chongqing 401123, China. Email: \texttt{e0622340@u.nus.edu}.}}
\date{}
\begin{document}
\maketitle
\begin{abstract}
We study how proportional transaction costs shape dynamic portfolio
choice, intermediate consumption, and investor welfare over a finite
horizon under constant relative risk aversion (CRRA). Marking stock at
the bid price for sales and at the ask price for purchases reduces all
trading frictions to the round-trip spread ratio (ask price divided by
bid price), while intermediate consumption ties rebalancing incentives
to continuation welfare. Unit relative risk aversion (unit elasticity
of intertemporal substitution) splits the global comparative statics.
As the spread ratio widens, investors with risk aversion above one
tolerate a higher bid-valued risky share before selling, and their
proportional welfare losses in bid units peak at an all-cash portfolio.
Investors with risk aversion below one instead wait for a lower
ask-valued risky share before buying, and their proportional losses in
ask units fall most heavily on equity-heavy portfolios. Near
logarithmic utility, where both orderings hold, any integrated
departure from marginal-value monotonicity on the complementary side
vanishes linearly in the distance to unit risk aversion, uniformly
across spread ratios. Over a finite horizon, all-cash welfare falls
strictly up to the last-buy cutoff, at and above which every portfolio
attains its no-purchase value in bid units. Under leverage, however,
the bid-adjusted sell trigger freezes strictly earlier while the
ask-adjusted buy trigger remains finite and diverges in proportion to
the reciprocal of the gap to the cutoff.
\end{abstract}


\section{Introduction}

In frictionless markets, an investor with constant relative risk
aversion (CRRA) rebalances continuously to hold the constant
\citet{Merton1971} risky share. Proportional purchase and sale cost
rates $\lambda\ge0$ and $\mu\in[0,1)$ (with $\lambda+\mu>0$) replace
continuous rebalancing with portfolio inertia: the investor refrains
from trading inside a no-trade region and transacts only when the
portfolio reaches a lower buy trigger or an upper sell trigger. Over a
finite investment horizon $T>0$, mandatory terminal liquidation creates
a sharp economic asymmetry between the two sides of the market. Buying
stock requires recovering the round-trip spread ratio
$\theta=(1+\lambda)/(1-\mu)$ from expected excess returns before
maturity, whereas selling converts stock directly into terminal
liquidation cash. Two economic questions then arise. First, as the
spread ratio $\theta$ widens, how do the buy and sell triggers respond,
how does optimal consumption adjust, and which investors bear the
largest proportional welfare loss? Second, when does a finite horizon
cause one or both trading triggers to stop responding to higher
transaction costs altogether?

To answer these questions, let $R>0$ denote the investor's coefficient
of relative risk aversion, so that $1/R$ is the elasticity of
intertemporal substitution (EIS), and set $\gamma=1-R<1$. For
consumption $c>0$, preferences are given by the CRRA utility function
\[
 U_R(c)=\frac{c^{\gamma}}{\gamma}\qquad (R\ne1,\ \gamma\ne0),
 \qquad\text{and}\qquad
 U_1(c)=\log c\qquad (R=1).
\]
Because proportional costs separate sale proceeds from acquisition
outlays, comparing trading boundaries across cost regimes requires
matching stock valuation to the margin of trade: bid pricing ($1-\mu$)
measures the cash netted from a sale, whereas ask pricing ($1+\lambda$)
measures the cash required for a purchase. Once portfolios are marked in
either convention, the spread ratio $\theta$ is a sufficient statistic
for both optimal policy and welfare (Proposition~\ref{prop:isospread}).
At any date $t\in[0,T)$, let $X_t$ denote dollar holdings in the
risk-free bank account, let $Y_t>0$ denote pre-cost dollar holdings in
the stock, and define the cash-to-stock ratio $z=X_t/Y_t$. Let
$x_s(t;\lambda,\mu)$ and $x_b(t;\lambda,\mu)$ denote the sell and buy
boundaries in $z$ at date $t$. Our first main result
(Theorem~\ref{thm:main}) establishes an exact regime split around unit
relative risk aversion:
\begin{align*}
 R>1\ (\gamma<0):&
 &\frac{x_s(t;\lambda,\mu)}{1-\mu}
 &&\text{is nonincreasing in }\theta,\\
 0<R<1\ (0<\gamma<1):&
 &\frac{x_b(t;\lambda,\mu)}{1+\lambda}
 &&\text{is nondecreasing in }\theta.
\end{align*}
At logarithmic utility ($R=1$), both comparisons hold simultaneously. In
risky-share coordinates, widening the spread ratio causes investors with
$R>1$ to tolerate a weakly higher bid-valued risky share before selling,
and causes investors with $R<1$ to wait for a weakly lower ask-valued
risky share before buying.

Why does intermediate consumption split global boundary monotonicity at
$R=1$? \citet{QianLi2026} establish monotonicity of both cost-adjusted
boundaries for logarithmic utility with consumption and for power
utility without consumption, leaving open the coupled power-utility
consumption problem in their Remark~5. Without consumption, or under
logarithmic utility, the double-obstacle equation governing marginal
trading incentives is autonomous. With power utility and intermediate
consumption, by contrast, a wider spread worsens the investment
opportunity set, lowers continuation welfare
(Lemma~\ref{lem:value-order}), and alters the optimal consumption rate
relative to wealth according to whether $\mathrm{EIS}=1/R$ lies below or
above one. When $R>1$ ($\mathrm{EIS}<1$), the wealth effect dominates:
facing higher trading costs, the investor cuts the marginal propensity
to consume out of marked wealth on trading regions
(Proposition~\ref{prop:consumption-propensity}), conserving cash and
signing the consumption coupling remainder in favor of the bid-unit sell
comparison. When $0<R<1$ ($\mathrm{EIS}>1$), intertemporal substitution
dominates: costlier future rebalancing raises current consumption
propensity, reversing the coupling sign in favor of the ask-unit buy
comparison. At $R=1$ ($\mathrm{EIS}=1$), wealth and substitution effects
cancel exactly, so consumption on trading regions stays a fixed
horizon-dependent fraction of marked wealth and both boundaries are
ordered.

Two further consequences follow from the $L^1$ divergence-form
comparison that proves Theorem~\ref{thm:main} across the degenerate
pure-stock state $z=0$. Let $\tau=T-t>0$ denote time to maturity, and
call the derivative of the homothetically reduced log-value with respect
to $z$ the reduced marginal value (defined precisely in Section~3).
First, in the two complementary regimes ($0<R<1$ in bid units and $R>1$
in ask units), where the coupling remainder carries the opposite sign,
Theorem~\ref{thm:defect} bounds the $L^1$ positive-part violation of
monotonicity of the reduced marginal value by $O(|1-R|\tau^3)$ near
logarithmic utility, uniformly across spread ratios. Second, these
marginal-value orderings pin down the incidence of liquidity welfare
losses across initial portfolios (Corollary~\ref{cor:welfare}). In bid
(liquidation) units, $\theta$ taxes exclusively future stock purchases;
for $R\ge1$, proportional certainty-equivalent losses therefore increase
with $z$ and peak at an all-cash portfolio. In ask (replacement-cost)
units, $1/\theta$ acts as a liquidation haircut on existing equity; for
$R\le1$, proportional losses decrease with $z$ and fall most heavily on
stock-heavy and leveraged positions. Distinguishing cost-adjusted
triggers from raw boundaries $(x_s,x_b)$ also separates economic risk
tolerance from accounting valuation: in unleveraged portfolios raw
boundaries inherit the outward orderings of Theorem~\ref{thm:main}
(Corollary~\ref{cor:raw}), whereas under leverage a higher sale fee
$\mu$ imposes a larger collateral haircut $1-\mu$ on equity backing
debt, which can pull the raw sell boundary inward even when the
bid-adjusted trigger is unchanged.

Beyond the direction of comparative statics, a finite horizon limits how
long an investor can amortize round-trip frictions and creates two
distinct cutoffs at which sensitivity to $\theta$ disappears. Let
$\alpha>r>0$ denote the stock's expected return and the bank interest
rate, and write $m=\alpha-r>0$ for the equity risk premium. Defining the
critical spread ratio $\theta_c:=e^{m\tau}$,
\citet[Theorem~4.6]{DaiJiangLiYi2009} show that the buy region vanishes
if and only if $\theta\ge\theta_c$, and \citet[Remark~2]{QianLi2026}
note the resulting sell-boundary plateau for logarithmic utility.
Theorem~\ref{thm:plateau} characterizes $\theta_c$ at the level of full
portfolio welfare across all CRRA preferences: because an all-cash
investor bears no first-order portfolio variance on an infinitesimal
purchase, all-cash welfare decreases strictly in $\theta$ on
$(1,\theta_c]$, which in turn makes the buy-side consumption propensity
response strict whenever $R\ne1$ (Corollary~\ref{cor:buystrict}). Once
$\theta\ge\theta_c$, expected excess returns over $\tau$ can no longer
cover the entry spread, so the bid-normalized value function coincides
identically with the sell-only (no-purchase) value across every initial
portfolio and the bid-adjusted sell boundary is completely independent of
$\theta$.

Our second structural finding is that under leverage the sell boundary
can freeze strictly before the option to purchase stock loses value.
Let $\sigma>0$ denote stock return volatility, so that the frictionless
Merton risky share is $\pi_M=(\alpha-r)/(R\sigma^2)$. When $\pi_M>1$,
the risk-adjusted drift $d=m-R\sigma^2=\alpha-r-R\sigma^2$ is strictly
positive. Whereas an all-cash buyer evaluates marginal entry at the raw
excess return $m$, an investor already in debt ($X_t\le0$) carries full
stock exposure and bears the volatility risk penalty $R\sigma^2$,
lowering the relevant hurdle rate to $d$. Theorem~\ref{thm:separation}
proves that $\theta\ge e^{d\tau}$ is sufficient to freeze both the
bid-adjusted sell boundary and the bid-normalized value on all
nonpositive cash balances: buying is suboptimal throughout $z<0$, while
debt interest and positive consumption pull nonpositive cash balances
further negative and dynamically decouple leveraged states from the
positive-cash buy region. Throughout the nondegenerate interval
\[
 e^{d\tau}\le\theta<\theta_c=e^{m\tau},
\]
cash-rich investors still buy stock at a finite boundary. Moreover,
Theorem~\ref{thm:rate} establishes sharp two-sided bounds showing that
at a fixed date the ask-adjusted buy boundary diverges at the rate
$(\theta_c-\theta)^{-1}$ as $\theta\uparrow\theta_c$, or equivalently
that the ask-valued buy risky share collapses proportionally to
$\theta_c-\theta$. Consequently, for any spread ratio in
$[e^{d\tau},\theta_c)$, a larger spread ratio in the same interval can
yield an identical bid-adjusted sell boundary alongside an arbitrarily
large outward jump in the finite ask-adjusted buy boundary
(Corollary~\ref{cor:move}).

Numerical computations via a constraint-preserving splitting scheme
illustrate the economic magnitude of this finite-horizon asymmetry. In
our benchmark calibration at $\tau=1.5$ years (where
$\theta_c=e^{0.12}\approx1.1275$), widening the spread ratio from $1.01$
to $1.07$ lowers the ask-valued buy risky-share trigger by $57.8\%$ to
$60.4\%$ across $R\in\{0.5,1,3\}$, because a $7\%$ spread already
absorbs more than half of the cumulative log excess return available to
amortize new purchases. Over the same spread increase, the bid-valued
sell trigger shifts by at most $0.7\%$ (and is already provably flat for
$R=1$, where $e^{d\tau}=e^{0.06}\approx1.0618<1.07$). Across 240
randomized parameter draws testing the two complementary boundary
directions not globally signed by Theorem~\ref{thm:main}, no departure
from weak monotonicity exceeds $10^{-8}$.

Table~\ref{tab:tri} summarizes the global trading, consumption, and
welfare comparative statics. The remainder of the paper proceeds as
follows. Section~\ref{sec:literature} reviews the related literature on
singular control, finite-horizon free boundaries, and transaction-cost
comparative statics. Sections~3 and~4 formulate the continuous-time
model, derive the reduced variational inequalities, and introduce the
bid and ask normalizations. Sections~\ref{sec:compare} and~\ref{sec:main}
establish value ordering, sign the consumption coupling remainder, and
prove the global comparison theorem and near-logarithmic $L^1$ defect
bound, whose implications for welfare incidence, consumption, Merton
triggers, and raw boundaries are developed in Section~7.
Section~\ref{sec:freeze} analyzes full-value saturation, leveraged
separation, and the buy-boundary divergence rate;
Section~\ref{sec:numerics} presents the numerical analysis; and
Section~10 concludes. To keep the main exposition focused on economic
mechanisms and proof architecture, the technical PDE and
stochastic-control proofs for Sections~\ref{sec:main} and~\ref{sec:freeze}
are collected in Appendices~\ref{app:main} and~\ref{app:freeze}.

\begin{table}[ht]
\centering
\caption{Global trading, consumption, and welfare effects of a higher
spread ratio $\theta$. Consumption propensity refers to optimal
consumption per unit of bid- or ask-marked wealth on the respective
trading regions (compared on the buy side when the common ask-normalized
buy region is nonempty; Proposition~\ref{prop:consumption-propensity});
the last column gives the direction of the proportional
certainty-equivalent loss as the initial cash-to-stock ratio increases
(Corollary~\ref{cor:welfare}). Both rows apply at $R=1$, where the
consumption propensity is constant.}
\label{tab:tri}
\small
\begin{tabular}{@{}lllll@{}}
\toprule
Risk aversion & Stock valuation & Risky-share trigger & Consumption propensity & Proportional loss\\
\midrule
$R\ge1$ & Bid & Sell: nondecreasing & Nonincreasing & Nondecreasing\\
$R\le1$ & Ask & Buy: nonincreasing & Nondecreasing & Nonincreasing\\
\bottomrule
\end{tabular}
\end{table}

\section{Related literature}
\label{sec:literature}

Our analysis builds on four strands of the transaction-cost portfolio
choice literature: infinite-horizon singular control foundations,
finite-horizon parabolic free-boundary theory, stationary exact
solutions and small-cost asymptotics, and global comparative statics
across spread ratios. Whereas stationary ODEs and small-cost expansions
characterize infinite-horizon policies or vanishing frictions, global
spread comparative statics over a finite horizon with CRRA consumption
require time-dependent PDE comparison arguments that account for
terminal liquidation and value-level coupling.

\subsection{Foundations: no-trade regions and singular control}

The frictionless benchmark of \citet{Merton1971} predicts a constant
optimal risky share when investment opportunities are constant and
preferences are CRRA. Introducing proportional trading costs breaks
continuous rebalancing and creates a cone-shaped no-trade region, as
first identified by \citet{MagillConstantinides1976}. Over infinite
horizons, \citet{TaksarKlassAssaf1988} and \citet{DavisNorman1990}
characterize the resulting stationary control-band policy, with the
latter providing a rigorous free-boundary treatment of joint investment
and consumption, while \citet{DumasLuciano1991} derive an explicit
two-barrier rule for long-horizon terminal wealth.

The general analytical foundations for these singular control problems
rest on viscosity solutions and martingale duality. For the
infinite-horizon consumption model, \citet{ShreveSoner1994} establish
the viscosity-solution and state-constraint framework, which
\citet{AkianMenaldiSulem1996} extend to multiple risky assets alongside
a policy-iteration algorithm. From the dual perspective,
\citet{CvitanicKaratzas1996} formulate a martingale approach to hedging
and portfolio optimization under proportional transaction costs.

\subsection{Finite horizons and exact CRRA geometry}

Imposing a finite investment horizon $T$ fundamentally alters trading
behavior because stock holdings are liquidated at maturity and time to
maturity becomes a state variable. Approximating a deterministic
horizon by analytically tractable random horizons,
\citet{LiuLoewenstein2002} document strongly horizon-dependent, largely
buy-and-hold behavior near maturity in the terminal-wealth problem.
For deterministic horizons without consumption, \citet{DaiYi2009}
reformulate optimal investment as a parabolic double-obstacle problem
and establish free-boundary regularity, while \citet{Bichuch2012}
derives rigorous small-cost expansions for terminal-wealth power
utility.

When intermediate consumption is also present, the parabolic
variational inequality becomes coupled to the value level.
\citet{DaiJiangLiYi2009} connect this singular control problem to
optimal stopping and establish free-boundary regularity. They also
locate the trading boundaries relative to the frictionless Merton line,
compare the consumption and no-consumption policies, and identify the
exact last-buy time. \citet{DaiYang2016} subsequently remove the
positive power-exponent restriction to cover $R>1$ and establish
consumption estimates. On the computational side, \citet{DaiZhong2010} develop a
penalty method for the finite-horizon variational inequality, and
\citet{Yang2025} derives a Volterra-integral representation and fast
numerical solver for logarithmic utility.

\subsection{Stationary exact solutions, shadow prices, and small costs}

A parallel literature uses shadow prices, exact ODE reductions, and
local asymptotics to analyze portfolio policies when costs are small or
horizons are infinite. For the stationary logarithmic Davis--Norman
model, \citet{KallsenMuhleKarbe2010} construct an explicit shadow
price, which \citet{GerholdMuhleKarbeSchachermayer2012} exploit to
obtain higher-order small-cost expansions. For infinite-horizon power
utility with consumption, \citet{ChoiSirbuZitkovic2013} reduce the
problem to a first-order free-boundary ODE and establish
well-posedness. Extending that stationary framework,
\citet{HobsonTseZhu2019} provide a complete CRRA classification that
uncovers leverage regimes in which raw trading boundaries fail to be
monotone and the sell boundary, together with the value on the
leveraged side, becomes independent of the purchase cost rate; see also
the recursive-preference extension in
\citet[Remark~5.9]{HerdegenHobsonTse2026}.

Complementing these exact stationary results, small-cost asymptotics
quantify how the width of the no-trade region scales as frictions
vanish. In infinite-horizon CRRA models with consumption,
\citet{JanecekShreve2004} establish the leading $\lambda^{1/3}$
boundary width, and \citet{KallsenMuhleKarbe2017} characterize
leading-order policy and welfare effects under small, possibly
stochastic transaction costs. Over finite horizons,
\citet{MiaoZhang2026} develop formal CRRA expansions for general cost
structures and prove a verification theorem when a fixed-cost component
is present. Because these expansions operate around zero cost, they do
not address global monotonicity across arbitrary spread ratios or the
large-spread divergence near the finite-horizon last-buy cutoff.

\subsection{Comparisons across spread ratios}

Closest to our work, \citet{QianLi2026} establish global monotonicity
of the bid-adjusted sell boundary and the ask-adjusted buy boundary in
the spread ratio for two tractable cases: logarithmic utility with
consumption, and general CRRA utility without consumption. They show
that cost-adjusted boundaries depend on $(\lambda,\mu)$ exclusively
through $\theta=(1+\lambda)/(1-\mu)$, deduce raw-boundary monotonicity
in the unleveraged regime, and point out both the sell-boundary plateau
after purchases cease and the failure of raw-boundary monotonicity
under leverage near maturity (their Remarks~2 and~3). In a separate leveraged logarithmic result with subjective discount rate
$\beta\le1$, their Theorem~2 gives a stationary high-cost condition
under which the sell boundary is independent of the purchase cost rate
at all dates while purchases continue at positive cash states.

The present paper takes up the coupled power-utility problem with
consumption posed in \citet[Remark~5]{QianLi2026}.
Sections~\ref{sec:compare}--\ref{sec:main} trace the sign of the
consumption coupling remainder to global monotonicity of one trading
boundary on each side of logarithmic utility and bound the $L^1$ defect
on the opposite side. Section~\ref{sec:freeze} then develops a
horizon-dependent sufficient condition for leveraged sell-side
invariance across all power and logarithmic utilities with $\beta>0$,
paired with sharp two-sided bounds on the divergence of the finite buy
boundary at the last-buy cutoff. We begin in the next section by
setting out the continuous-time model and its homothetic reduction.

\section{Model, homogeneity, and free boundaries}

We formulate the finite-horizon investment and consumption problem in
continuous time, reduce the state space by CRRA homogeneity to the
cash-to-stock ratio, and record the resulting variational inequalities
for both the reduced value and its spatial derivative.

\subsection{Market and objective}

Fix a terminal horizon $T>0$ and an initial date $t\in[0,T]$. The
market consists of a risk-free bank account earning rate $r>0$ and a
risky stock with expected return $\alpha>r$ and volatility $\sigma>0$;
the investor's subjective discount rate is $\beta>0$, and proportional
purchase and sale cost rates satisfy $\lambda\ge0$, $0\le\mu<1$, and
$\lambda+\mu>0$. Let $(B_s)_{s\ge t}$ be a standard Brownian motion on a
filtered probability space $(\Omega,\mathcal F,(\mathcal F_s)_{s\ge t},\mathbb P)$,
where $(\mathcal F_s)_{s\ge t}$ is the usual augmentation of the
filtration generated by $(B_s-B_t)_{s\ge t}$.

For $s\in[t,T]$, let $X_s$ and $Y_s$ denote dollar holdings in the bank
account and the stock, with pre-trade left limit $Y_{s-}$. Cumulative
dollar stock purchases $L_s$ and sales $M_s$ are adapted,
right-continuous, nondecreasing, and finite on $[t,T]$ with
$L_{t-}=M_{t-}=0$, and the consumption rate $c_s\ge0$ is progressively
measurable and almost surely integrable on $[t,T]$. Starting from a
deterministic pre-trade state $(X_{t-},Y_{t-})=(x,y)$, with trades at
$t$ permitted, the account balances evolve for $s\in[t,T]$ according to
\begin{align}
 \dd X_s&=(rX_s-c_s)\dd s-(1+\lambda)\dd L_s
 +(1-\mu)\dd M_s,\label{eq:X}\\
 \dd Y_s&=\alpha Y_s\dd s+\sigma Y_{s-}\dd B_s
 +\dd L_s-\dd M_s.\label{eq:Y}
\end{align}
Following \citet{DaiJiangLiYi2009} and \citet{DaiYang2016}, we impose the
no-short-sale constraint $Y_s\ge0$ and define liquidation wealth by
\[
 W_s=X_s+(1-\mu)Y_s.
\]
For any initial state $(x,y)$ in the solvency cone
$\{(x,y)\in\mathbb R\times[0,\infty):x+(1-\mu)y\ge0\}$, let
$\mathcal A_t^{\lambda,\mu}(x,y)$ denote the set of admissible control
triples $(L,M,c)$ for which $Y_s\ge0$ and $W_s\ge0$ on $[t,T]$ and the
expected utility payoff below is well defined. For relative risk
aversion $R>0$ and $\gamma=1-R<1$, define $U_R(h)=h^\gamma/\gamma$ for
$R\ne1$, $U_1(h)=\log h$ for $R=1$, and
$U_R(0):=\lim_{h\downarrow0}U_R(h)\in[-\infty,0]$. Writing $\E_t^{x,y}$
for expectation given $(X_{t-},Y_{t-})=(x,y)$, the value function is
\begin{equation}
 \Phi^{\lambda,\mu}(x,y,t)=
 \sup_{(L,M,c)\in\mathcal A_t^{\lambda,\mu}(x,y)}\E_t^{x,y}\!\left[
 \int_t^T e^{-\beta(s-t)}U_R(c_s)\dd s
 +e^{-\beta(T-t)}
 U_R(W_T)
 \right].\label{eq:value}
\end{equation}
Whenever $x+(1-\mu)y>0$, $\Phi^{\lambda,\mu}(x,y,t)$ is finite:
immediate liquidation into the bank account gives a finite lower bound,
and the frictionless Merton problem at the bid price gives a finite
upper bound. At $x+(1-\mu)y=0$, solvency forces $c=0$ almost everywhere
and $W_T=0$.

Suppressing the superscript $(\lambda,\mu)$ when the cost pair is
fixed, scaling controls $(L,M,c)\mapsto(kL,kM,kc)$ for any $k>0$ yields
a bijection $\mathcal A_t^{\lambda,\mu}(x,y)\to\mathcal A_t^{\lambda,\mu}(kx,ky)$.
Hence the power-utility value function ($R\ne1$) is homogeneous of
degree $\gamma$ on the entire closed solvency cone
$\{(x,y)\in\mathbb R\times[0,\infty):x+(1-\mu)y\ge0\}$ (with
$k^\gamma(-\infty)=-\infty$ on $x+(1-\mu)y=0$):
\begin{equation}
 \Phi(kx,ky,t)=k^\gamma\Phi(x,y,t),\qquad k>0.
 \label{eq:homogeneity}
\end{equation}
For $y>0$ and $z=x/y>-(1-\mu)$, note that $\gamma\Phi(z,1,t)>0$, and
define the reduced value $w(z,t)$ and reduced marginal value $v(z,t)$ by
\begin{equation}
 w(z,t)=\frac1\gamma\log\!\left(\gamma\Phi(z,1,t)\right),
 \qquad v(z,t)=w_z(z,t).\label{eq:wdef}
\end{equation}
Then
\begin{equation}
 \Phi(x,y,t)=\frac1\gamma y^\gamma e^{\gamma w(x/y,t)}.
 \label{eq:representation}
\end{equation}
Direct differentiation gives, with $w,v,v_z$ evaluated at $(z,t)=(x/y,t)$,
\begin{align}
 \Phi_x&=y^{\gamma-1}e^{\gamma w}v,\label{eq:phix}\\
 \Phi_y&=y^{\gamma-1}e^{\gamma w}(1-zv),\label{eq:phiy}\\
 \Phi_{yy}&=y^{\gamma-2}e^{\gamma w}
 \left[(\gamma-1)(1-2zv)+z^2v_z+\gamma z^2v^2\right].
 \label{eq:phiyy}
\end{align}

The sale and purchase gradient constraints are, respectively,
\[
 -(1-\mu)\Phi_x+\Phi_y\ge0,
 \qquad (1+\lambda)\Phi_x-\Phi_y\ge0.
\]
From \eqref{eq:phix}--\eqref{eq:phiy}, the marginal shadow price of
stock relative to cash is $\Phi_y/\Phi_x=v(z,t)^{-1}-z$. The two
gradient inequalities therefore state that this shadow price lies
between the effective bid price $1-\mu$ and the effective ask price
$1+\lambda$, reaching the bid when selling and the ask when buying; in
terms of $v(z,t)$, they read
\begin{equation}
 \frac1{z+1+\lambda}\le v(z,t)\le
 \frac1{z+1-\mu}.
 \label{eq:obstacles-original}
\end{equation}

\begin{remark}[Interior equivalence under weak solvency and initial trades]
\label{rem:solvency}
On the interior cone $\{y>0,\ x+(1-\mu)y>0\}$, weak solvency
($W_s\ge0$) and allowing an initial trade at $t$ yield the same value
function as the strict-solvency, no-initial-trade formulation of
\citet[Section~2]{DaiJiangLiYi2009}, \citet{DaiYang2016}, and
\citet{QianLi2026}. Indeed, let $\tilde\Phi\in C^1$ denote the
strict-solvency, no-initial-trade value function on
$\{y>0,\ x+(1-\mu)y>0\}$; inclusion of admissible sets gives
$\tilde\Phi(x,y,t)\le\Phi^{\lambda,\mu}(x,y,t)$. For the reverse
inequality, fix $(x,y)$ with $y>0$ and $x+(1-\mu)y>0$, and write
\[
 \mathcal J_t(L,M,c):=\E_t^{x,y}\!\left[
  \int_t^T e^{-\beta(s-t)}U_R(c_s)\dd s
  +e^{-\beta(T-t)}U_R(W_T)\right]
\]
for the objective in \eqref{eq:value}. Set
\[
 \eta:=\min\!\left\{\frac12,\,\frac{x+(1-\mu)y}{2(1-\mu)y}\right\}\in\Bigl(0,\frac12\Bigr],
 \qquad
 x_0:=x+(1-\mu)(1-\eta)y\ge\frac12\bigl(x+(1-\mu)y\bigr)>0.
\]
Let $c^0$ be the deterministic bank-optimal consumption stream from
initial cash $x_0>0$, and set $(L^0,M^0):=(0,\,(1-\eta)y\,\mathbf 1_{[t,T]})$.
Under $(L^0,M^0,c^0)$, the cash balance $X_s^0>0$ is deterministic on
$[t,T]$, stock evolves as
$Y_s^0=\eta y\exp\bigl((\alpha-\frac12\sigma^2)(s-t)+\sigma(B_s-B_t)\bigr)>0$
almost surely, liquidation wealth satisfies
$W_s^0=X_s^0+(1-\mu)Y_s^0>X_s^0>0$ almost surely on $[t,T]$, and
$|\mathcal J_t(L^0,M^0,c^0)|<\infty$ (bounded below by the finite bank
value from $x_0$ since $W_T^0>X_T^0$, and above by
$\Phi^{\lambda,\mu}(x,y,t)<\infty$). Given any weakly solvent policy
$(L,M,c)\in\mathcal A_t^{\lambda,\mu}(x,y)$ with finite payoff and any
$\varepsilon\in(0,1)$, the convex combination
$(L^\varepsilon,M^\varepsilon,c^\varepsilon):=(1-\varepsilon)(L,M,c)+\varepsilon(L^0,M^0,c^0)$
is admissible; by linearity of \eqref{eq:X}--\eqref{eq:Y} and concavity
of $U_R$,
\begin{align*}
 Y_s^\varepsilon&\ge\varepsilon Y_s^0>0,\qquad
 W_s^\varepsilon\ge\varepsilon W_s^0>0
  \qquad (s\in[t,T]),\\
 \mathcal J_t(L^\varepsilon,M^\varepsilon,c^\varepsilon)
  &\ge(1-\varepsilon)\mathcal J_t(L,M,c)
    +\varepsilon\mathcal J_t(L^0,M^0,c^0)
  \xrightarrow{\varepsilon\downarrow0}\mathcal J_t(L,M,c).
\end{align*}
Next, for any deterministic initial trade
$(\Delta L_t,\Delta M_t)\in[0,\infty)^2$ moving $(x,y)$ to an interior
post-trade state $(x',y')\in\{y>0,\ x+(1-\mu)y>0\}$ given by
\[
 (x',y'):=\bigl(x-(1+\lambda)\Delta L_t+(1-\mu)\Delta M_t,\ y+\Delta L_t-\Delta M_t\bigr),
\]
integrating $\frac{\mathrm d}{\mathrm du}\tilde\Phi((1-u)(x,y)+u(x',y'),t)$
over $u\in[0,1]$ and applying the two gradient inequalities above gives
\[
 \tilde\Phi(x',y',t)-\tilde\Phi(x,y,t)
 =\int_0^1\!\Bigl[-\bigl((1+\lambda)\tilde\Phi_x-\tilde\Phi_y\bigr)\Delta L_t
  -\bigl(-(1-\mu)\tilde\Phi_x+\tilde\Phi_y\bigr)\Delta M_t\Bigr]\dd u\le0.
\]
Because $\mathcal F_t$ is $\mathbb P$-trivial, the initial jump
$(\Delta L_t^\varepsilon,\Delta M_t^\varepsilon)\in[0,\infty)^2$ of
$(L^\varepsilon,M^\varepsilon,c^\varepsilon)$ is almost surely
deterministic and moves $(x,y)$ to a strictly interior post-trade state
$(x'_\varepsilon,y'_\varepsilon)\in\{y>0,\ x+(1-\mu)y>0\}$. Its shifted
continuation $(L^\varepsilon-\Delta L_t^\varepsilon,\,M^\varepsilon-\Delta M_t^\varepsilon,\,c^\varepsilon)$
makes no initial jump at $t$ and maintains $Y_s^\varepsilon>0$ and
$W_s^\varepsilon>0$ on $[t,T]$, so
\[
 \mathcal J_t(L^\varepsilon,M^\varepsilon,c^\varepsilon)
 \le\tilde\Phi(x'_\varepsilon,y'_\varepsilon,t)
 \le\tilde\Phi(x,y,t).
\]
Sending $\varepsilon\downarrow0$ gives
$\mathcal J_t(L,M,c)\le\tilde\Phi(x,y,t)$, hence
$\Phi^{\lambda,\mu}(x,y,t)=\tilde\Phi(x,y,t)$. The all-cash boundary
$y=0$ is treated directly in Section~\ref{sec:freeze}.
\end{remark}

By \citet{DaiJiangLiYi2009}, \citet{DaiYang2016}, and \citet{QianLi2026}, at each date
$t\in[0,T)$ there exist free boundaries $-(1-\mu)<x_s(t)<x_b(t)\le+\infty$
such that selling is optimal for $z\le x_s(t)$, no trading for
$x_s(t)<z<x_b(t)$, and buying for $z\ge x_b(t)$, with $x_b(t)=+\infty$
when the buying region is empty. Unless stated otherwise, free-boundary
statements refer to dates $t\in[0,T)$.

\subsection{Reduced HJB and optimal consumption}

In the no-trade region the HJB equation before optimizing consumption is
\begin{equation}
 0=\Phi_t+rx\Phi_x+\alpha y\Phi_y
 +\frac12\sigma^2y^2\Phi_{yy}-\beta\Phi
 +\sup_{c\ge0}\left\{\frac{c^\gamma}{\gamma}-c\Phi_x\right\}.
 \label{eq:HJB-unoptimized}
\end{equation}
The first-order condition and Legendre transform are
\begin{equation}
 c^*=\Phi_x^{-1/(1-\gamma)},\qquad
 \sup_{c\ge0}\left\{\frac{c^\gamma}{\gamma}-c\Phi_x\right\}
 =\frac{1-\gamma}{\gamma}\Phi_x^{-\gamma/(1-\gamma)}.
 \label{eq:legendre}
\end{equation}
To write the reduced problem on $(z,t)\in(-(1-\mu),\infty)\times[0,T)$,
define the differential operator $\mathcal L_0^\gamma$ and the
consumption term $\mathcal C_0$ by
\begin{align}
 \mathcal L_0^\gamma w
 &=\frac12\sigma^2z^2w_{zz}
 -(\alpha-r-(1-\gamma)\sigma^2)z w_z
 +\frac12\gamma\sigma^2z^2w_z^2,\label{eq:L0}\\
 \mathcal C_0(w,v)
 &=\frac\beta\gamma-\alpha-\frac{\gamma-1}{2}\sigma^2
 -\frac{1-\gamma}{\gamma}
 e^{-\frac{\gamma}{1-\gamma}w}
 v^{-\frac{\gamma}{1-\gamma}}.\label{eq:C0}
\end{align}
Substituting \eqref{eq:representation}--\eqref{eq:phiyy} and
\eqref{eq:legendre} into \eqref{eq:HJB-unoptimized} yields the reduced
variational inequality
\begin{equation}
 \min\left\{-w_t-\mathcal L_0^\gamma w+\mathcal C_0(w,v),\;
 \frac1{z+1-\mu}-v,\;v-\frac1{z+1+\lambda}\right\}=0,
 \label{eq:wVI}
\end{equation}
with terminal data
\begin{equation}
 w(z,T)=\log(z+1-\mu),\qquad
 v(z,T)=\frac1{z+1-\mu}.
 \label{eq:terminal-original}
\end{equation}

Next, define the differentiated operator $\mathcal L_1^\gamma$ and
marginal consumption coupling term $\mathcal C_1$ by
\begin{align}
 \mathcal L_1^\gamma v
 &=\frac12\sigma^2z^2v_{zz}
 -(\alpha-r-(2-\gamma)\sigma^2)zv_z
 -(\alpha-r-(1-\gamma)\sigma^2)v\notag\\
 &\quad+\gamma\sigma^2(z^2vv_z+zv^2),\label{eq:L1}\\
 \mathcal C_1(w,v)
 &=e^{-\frac{\gamma}{1-\gamma}w}
 v^{-\frac1{1-\gamma}}(v^2+v_z).
 \label{eq:C1}
\end{align}
In the no-trade region, direct differentiation of
\eqref{eq:L0}--\eqref{eq:C0} yields the exact identity
$\partial_z(-w_t-\mathcal L_0^\gamma w+\mathcal C_0(w,v))
=-v_t-\mathcal L_1^\gamma v+\mathcal C_1(w,v)$. Combining this with the
marginal obstacle characterization on the contact sets in
\citet[Section~2 and Theorem~5.1]{DaiJiangLiYi2009} ($0<\gamma<1$),
\citet[Section~2]{DaiYang2016} ($\gamma<0$), and
\citet[Section~2]{QianLi2026} ($\gamma=0$) gives the double-obstacle
problem
\begin{equation}
\begin{cases}
 -v_t-\mathcal L_1^\gamma v+\mathcal C_1(w,v)=0,
 &\displaystyle \frac1{z+1+\lambda}<v<\frac1{z+1-\mu}
 \quad\text{(no-trade region)},\\[4pt]
 -v_t-\mathcal L_1^\gamma v+\mathcal C_1(w,v)\le0,
 &\displaystyle v=\frac1{z+1-\mu}
 \quad\text{(sell region)},\\[4pt]
 -v_t-\mathcal L_1^\gamma v+\mathcal C_1(w,v)\ge0,
 &\displaystyle v=\frac1{z+1+\lambda}
 \quad\text{(buy region)}.
\end{cases}
\label{eq:vVI-original}
\end{equation}
Concavity of the certainty equivalent yields the curvature bound
\begin{equation}
 v_z\le-v^2,
 \qquad\text{so}\qquad \mathcal C_1(w,v)\le0.
 \label{eq:curvature}
\end{equation}
Indeed, linearity of \eqref{eq:X}--\eqref{eq:Y} and of the solvency
constraint $W_s\ge0$, together with concavity of $U_R$, implies that
$\Phi(\cdot,\cdot,t)$ is concave on the solvency cone
\citep[Section~2]{ShreveSoner1994}. Define
$F(x,y):=(\gamma\Phi(x,y,t))^{1/\gamma}>0$ on the interior cone; $F$ is
homogeneous of degree one, and $q\mapsto(\gamma q)^{1/\gamma}$ is
strictly increasing on $\{q:\gamma q>0\}$ for both $0<\gamma<1$ and
$\gamma<0$ (with derivative $(\gamma q)^{(1/\gamma)-1}>0$). Given any
two interior states $p_1,p_2$ with $f_i:=F(p_i)>0$, set
$\tilde p_i:=p_i/f_i$, so that $F(\tilde p_i)=1$ and
$\Phi(\tilde p_i,t)=1/\gamma$. By concavity of $\Phi$ with weight
$f_1/(f_1+f_2)\in(0,1)$,
\[
 \Phi\!\left(\frac{p_1+p_2}{f_1+f_2},t\right)
 \ge \frac{f_1}{f_1+f_2}\Phi(\tilde p_1,t)
     +\frac{f_2}{f_1+f_2}\Phi(\tilde p_2,t)
 =\frac1\gamma.
\]
Applying $q\mapsto(\gamma q)^{1/\gamma}$ and one-homogeneity gives
$F(p_1+p_2)\ge f_1+f_2=F(p_1)+F(p_2)$; superadditivity and
one-homogeneity together imply that $F$ is concave. Since
$w\in W^{2,1}_{2,\mathrm{loc}}$ away from $z=0$
\citep{DaiJiangLiYi2009,DaiYang2016}, concavity of
$z\mapsto F(z,1)=e^{w(z,t)}$ yields
$\partial_{zz}F(z,1)=e^{w(z,t)}(v_z+v^2)\le0$ almost everywhere.

For logarithmic utility ($R=1$), define the horizon discount factor
$g(t)>0$ by
\[
 g(t)=\int_0^{T-t}e^{-\beta u}\dd u+e^{-\beta(T-t)}.
\]
The same control scaling $(L,M,c)\mapsto(kL,kM,kc)$ ($k>0$) adds
$g(t)\log k$ to $\Phi_1$ on the entire closed solvency cone (with
$-\infty+g(t)\log k=-\infty$ on $x+(1-\mu)y=0$), and on the interior
solvency cone $\{y>0,\ x+(1-\mu)y>0\}$ defines the reduced value
$w(z,t)$ via
\[
 \Phi_1(x,y,t)=g(t)\,[\log y+w(x/y,t)].
\]
Maximizing $\log c-c\Phi_{1,x}$ replaces $\mathcal L_0^\gamma,\mathcal C_0$
in \eqref{eq:wVI} and $\mathcal L_1^\gamma,\mathcal C_1$ in
\eqref{eq:vVI-original} by $\mathcal L_0^0,\mathcal L_1^0$ together with
\[
 \mathcal C_0^{(1)}(w,v)=-\alpha+\frac{\sigma^2}{2}
 +\frac{w+\log(g(t)v)+1}{g(t)},\qquad
 \mathcal C_1^{(1)}(v)=\frac{1}{g(t)}\!\left(v+\frac{v_z}{v}\right).
\]
The same concavity argument applies to $\exp(\Phi_1/g)$. Throughout the
paper, we adopt the logarithmic formulation of \citet{QianLi2026}, and
formulas involving $1/\gamma$ apply to power utility ($\gamma\ne0$).

In the raw coordinates $(x,y)$ used above, changing the transaction
cost rates $(\lambda,\mu)$ simultaneously shifts both obstacles in
\eqref{eq:obstacles-original} and alters the terminal liquidation datum
in \eqref{eq:terminal-original}. To isolate the comparative-static
effect of transaction costs cleanly, we next re-denominate the stock
account at either its bid price or its ask price.

\section{Bid--ask normalization and exact cost reduction}

Because a proportional transaction cost drives a wedge between the
cash proceeds of a sale and the cash outlay of a purchase, portfolio
accounting depends on which price is used to mark equity holdings.
Valuing the stock at its bid (net liquidation) price renders selling
and terminal liquidation frictionless in the normalized units,
concentrating the entire round-trip spread ratio
$\theta=(1+\lambda)/(1-\mu)$ into the purchase price and fixing the
upper (sell) obstacle. Conversely, valuing the stock at its ask
(replacement) price renders purchases frictionless in the normalized
units, transferring a liquidation haircut $\rho=1/\theta$ onto sales
and terminal wealth and fixing the lower (buy) obstacle. Bid units
therefore provide the natural setting for comparing sell boundaries,
whereas ask units provide the natural setting for comparing buy
boundaries.

\subsection{Bid units}

Define
\[
 \widehat Y=(1-\mu)Y,\quad
 \widehat L=(1-\mu)L,\quad
 \widehat M=(1-\mu)M,\quad
 \theta=\frac{1+\lambda}{1-\mu}>1.
\]
Equations \eqref{eq:X}--\eqref{eq:Y} become
\begin{align}
 \dd X_s&=(rX_s-c_s)\dd s-\theta\dd\widehat L_s
 +\dd\widehat M_s,\notag\\
 \dd\widehat Y_s&=\alpha\widehat Y_s\dd s
 +\sigma\widehat Y_{s-}\dd B_s+\dd\widehat L_s-\dd\widehat M_s.
 \label{eq:bid-dynamics}
\end{align}
Terminal wealth is $X_T+\widehat Y_T$.  Hence the bid-normalized problem
depends on $(\lambda,\mu)$ only through $\theta$.

Let $\widehat\Phi^\theta(x,\widehat y,t):=\Phi^{\lambda,\mu}(x,\widehat y/(1-\mu),t)$
denote the bid-normalized value function on the bid solvency cone
$\{(x,\widehat y)\in\mathbb R\times[0,\infty):x+\widehat y\ge0\}$.
For $\widehat y>0$, let $z=x/\widehat y>-1$ denote the bid-normalized
cash-to-stock ratio (corresponding to raw ratio $x/y=(1-\mu)z$), and
define $\widehat w(z,t;\theta)$ and
$\widehat v(z,t;\theta)=\widehat w_z(z,t;\theta)$ as in \eqref{eq:wdef}.
Power homogeneity gives
\begin{align}
 \widehat\Phi^\theta(z,1,t)
 &=(1-\mu)^{-\gamma}
 \Phi^{\lambda,\mu}((1-\mu)z,1,t),\label{eq:Phi-transform}\\
 \widehat w(z,t;\theta)
 &=w((1-\mu)z,t;\lambda,\mu)-\log(1-\mu),\label{eq:w-transform}\\
 \widehat v(z,t;\theta)
 &=(1-\mu)v((1-\mu)z,t;\lambda,\mu).
 \label{eq:v-transform}
\end{align}
For logarithmic utility (writing $\widehat\Phi_1^\theta$ for the $R=1$
bid-normalized value function), the first identity reads
$\widehat\Phi_1^\theta(z,1,t)=\Phi_1^{\lambda,\mu}((1-\mu)z,1,t)-g(t)\log(1-\mu)$,
while \eqref{eq:w-transform}--\eqref{eq:v-transform} remain unchanged.
The normalized obstacles and terminal data are
\begin{equation}
 \frac1{z+\theta}\le\widehat v(z,t;\theta)\le\frac1{z+1},
 \qquad \widehat w(z,T;\theta)=\log(z+1),\qquad z>-1.
 \label{eq:bid-obstacles}
\end{equation}
Both the reduced-value and marginal operators retain the forms
\eqref{eq:L0}--\eqref{eq:C0} and \eqref{eq:L1}--\eqref{eq:C1} (with
$\mathcal L_0^0,\mathcal C_0^{(1)}$ and $\mathcal L_1^0,\mathcal C_1^{(1)}$
at $R=1$). The normalized
boundaries satisfy
\begin{equation}
 \widehat x_s(t;\theta)=\frac{x_s(t;\lambda,\mu)}{1-\mu},
 \qquad
 \widehat x_b(t;\theta)=\frac{x_b(t;\lambda,\mu)}{1-\mu}.
 \label{eq:bid-boundaries}
\end{equation}

\subsection{Ask units}

Symmetrically, marking the stock position at its ask (replacement)
price eliminates explicit purchase costs and shifts the round-trip
friction onto sales and terminal liquidation. Define
$(\overline Y,\overline L,\overline M)=(1+\lambda)(Y,L,M)$ and
$\rho=1/\theta$. In ask units,
\begin{align*}
 \dd X_s&=(rX_s-c_s)\dd s-\dd\overline L_s
 +\rho\dd\overline M_s,\\
 \dd\overline Y_s&=\alpha\overline Y_s\dd s
 +\sigma\overline Y_{s-}\dd B_s+\dd\overline L_s-\dd\overline M_s,
\end{align*}
and terminal wealth is $X_T+\rho\overline Y_T$. Let
$\overline\Phi^\theta(x,\overline y,t):=\Phi^{\lambda,\mu}(x,\overline y/(1+\lambda),t)$
denote the ask-normalized value function on
$\{(x,\overline y)\in\mathbb R\times[0,\infty):x+\rho\overline y\ge0\}$.
For $\overline y>0$, let $z=x/\overline y>-\rho$ denote the
ask-normalized cash-to-stock ratio (corresponding to raw ratio
$x/y=(1+\lambda)z$), and define
$\overline w(z,t;\theta)=\gamma^{-1}\log(\gamma\overline\Phi^\theta(z,1,t))$
for power utility,
$\overline w(z,t;\theta)=\overline\Phi_1^\theta(z,1,t)/g(t)$ for
logarithmic utility (writing $\overline\Phi_1^\theta$ for the $R=1$
ask-normalized value function), and
$\overline v(z,t;\theta)=\overline w_z(z,t;\theta)$. Analogously to
\eqref{eq:w-transform}--\eqref{eq:v-transform}, homogeneity yields
\[
 \overline w(z,t;\theta)=w((1+\lambda)z,t;\lambda,\mu)-\log(1+\lambda),
 \qquad
 \overline v(z,t;\theta)=(1+\lambda)v((1+\lambda)z,t;\lambda,\mu).
\]
With the same reduced operators, the ask-normalized marginal value and
terminal datum satisfy
\begin{equation}
 \frac1{z+1}\le\overline v(z,t;\theta)\le\frac1{z+\rho},
 \qquad \overline w(z,T;\theta)=\log(z+\rho),
 \qquad z>-\rho.
 \label{eq:ask-obstacles}
\end{equation}
The common lower obstacle is the buy obstacle, and the ask-normalized
boundaries satisfy $\overline x_s(t;\theta)=x_s(t;\lambda,\mu)/(1+\lambda)$
and
\begin{equation}
\overline x_b(t;\theta)=
 \frac{x_b(t;\lambda,\mu)}{1+\lambda}.
 \label{eq:ask-boundary}
\end{equation}

Following \citet{QianLi2026}, these normalizations yield an exact
scaling relation across cost pairs that share the same spread ratio.

\begin{proposition}[Exact equivalence at a common spread ratio]
\label{prop:isospread}
Consider two cost pairs $(\lambda_i,\mu_i)$ ($i=1,2$) with the same
$\theta=(1+\lambda_i)/(1-\mu_i)$, put
$k=(1-\mu_2)/(1-\mu_1)=(1+\lambda_2)/(1+\lambda_1)$, and let
$S_i:=\{(x,y)\in\mathbb R\times[0,\infty):x+(1-\mu_i)y\ge0\}$ denote
the solvency cone of $(\lambda_i,\mu_i)$. Then, for every $t\in[0,T)$ in
\eqref{eq:iso-boundary}, and for every $t\in[0,T]$ and $(x,y)\in S_2$
(equivalently $(x/k,y)\in S_1$) in \eqref{eq:iso-value},
\begin{align}
 x_j(t;\lambda_2,\mu_2)&=k\,x_j(t;\lambda_1,\mu_1),
 \qquad j\in\{s,b\},\label{eq:iso-boundary}\\
 \Phi^{\lambda_2,\mu_2}(x,y,t)
 &=k^\gamma\Phi^{\lambda_1,\mu_1}(x/k,y,t).
 \label{eq:iso-value}
\end{align}
For logarithmic utility, the right side of \eqref{eq:iso-value} becomes
$\Phi_1^{\lambda_1,\mu_1}(x/k,y,t)+g(t)\log k$.
Thus, after marking stock at the bid (or at the ask), the spread ratio
$\theta$ is a sufficient statistic for both policy and welfare.
\end{proposition}

\begin{proof}
Both bid-normalized problems share the spread ratio $\theta$, hence
identical dynamics \eqref{eq:bid-dynamics}, solvency constraints,
terminal payoffs, and objectives. Consequently, their bid-normalized
value functions $\widehat\Phi^\theta$ and boundaries
$\widehat x_j(t;\theta)$ ($j\in\{s,b\}$) coincide. Using
\eqref{eq:bid-boundaries} and $1-\mu_2=k(1-\mu_1)$ with $k>0$ gives
\eqref{eq:iso-boundary} (including the case $x_b=+\infty$):
\[
 x_j(t;\lambda_2,\mu_2)
 =(1-\mu_2)\widehat x_j(t;\theta)
 =k(1-\mu_1)\widehat x_j(t;\theta)
 =k\,x_j(t;\lambda_1,\mu_1),
 \qquad j\in\{s,b\}.
\]
For each $i\in\{1,2\}$ and every $(x,y)\in S_i$ (including $y=0$ and
$x+(1-\mu_i)y=0$),
\[
 \Phi^{\lambda_i,\mu_i}(x,y,t)
 =\widehat\Phi^\theta\bigl(x,(1-\mu_i)y,t\bigr).
\]
Fix $(x,y)\in S_2$ (so $(x/k,y)\in S_1$). For power utility ($R\ne1$),
closed-cone $\gamma$-homogeneity of $\widehat\Phi^\theta$ and
$1-\mu_2=k(1-\mu_1)$ yield \eqref{eq:iso-value}:
\[
 \Phi^{\lambda_2,\mu_2}(x,y,t)
 =\widehat\Phi^\theta\bigl(x,k(1-\mu_1)y,t\bigr)
 =k^\gamma\widehat\Phi^\theta\bigl(x/k,(1-\mu_1)y,t\bigr)
 =k^\gamma\Phi^{\lambda_1,\mu_1}(x/k,y,t).
\]
For logarithmic utility ($R=1$), the closed-cone logarithmic scaling of
$\widehat\Phi_1^\theta$ adds $g(t)\log k$:
\begin{align*}
 \Phi_1^{\lambda_2,\mu_2}(x,y,t)
 &=\widehat\Phi_1^\theta\bigl(x,k(1-\mu_1)y,t\bigr)
  =\widehat\Phi_1^\theta\bigl(x/k,(1-\mu_1)y,t\bigr)+g(t)\log k\\
 &=\Phi_1^{\lambda_1,\mu_1}(x/k,y,t)+g(t)\log k.\qedhere
\end{align*}
\end{proof}

Proposition~\ref{prop:isospread} captures an exact fee-incidence
invariance: splitting a fixed round-trip spread ratio $\theta$
differently between purchase and sale cost rates merely rescales the
nominal unit of stock accounting without altering real welfare or the
cost-adjusted trading boundaries. Comparing two transaction-cost regimes
therefore reduces to varying the single scalar $\theta$ while holding
one obstacle fixed. To determine how the reduced marginal values
$\widehat v$ and $\overline v$ move with $\theta$, we next establish
the monotonicity of the value functions and sign the resulting
consumption coupling term.

\section{Value ordering and the comparison remainder}
\label{sec:compare}

Without intermediate consumption, the double-obstacle equation
\eqref{eq:vVI-original} is autonomous in the reduced marginal value
$v$, so a change in $\theta$ enters only through the obstacles. When
the investor consumes over $[t,T]$, however, the continuation value $w$
enters the consumption term $\mathcal C_1(w,v)$ directly. Ordering the
value functions across spread ratios is therefore the first step in
comparing trading boundaries.

Fix two spread ratios $1<\theta_1<\theta_2$ and put
$\rho_i=1/\theta_i$ ($i=1,2$). Write
$w_i(z,t):=\widehat w(z,t;\theta_i)$ in bid units and
$\overline w_i(z,t):=\overline w(z,t;\theta_i)$ in ask units. With
$g(t)$ as in Section~3, define the bid-normalized certainty equivalent
$\widehat{\CE}^{\theta_i}(x,\widehat y,t)$ by
$(\gamma\widehat\Phi^{\theta_i}(x,\widehat y,t)/g(t))^{1/\gamma}$ for
$R\ne1$ and $\exp(\widehat\Phi_1^{\theta_i}(x,\widehat y,t)/g(t))$ for
$R=1$, and define the ask-normalized certainty equivalent
$\overline{\CE}^{\theta_i}(x,\overline y,t)$ analogously from
$\overline\Phi^{\theta_i}$ (and $\overline\Phi_1^{\theta_i}$ at $R=1$).

\begin{lemma}[Value and certainty-equivalent ordering]
\label{lem:value-order}
For every $(x,\widehat y)$ with $\widehat y\ge0$ and $x+\widehat y>0$,
and every $z>-1$,
\begin{equation}
 \widehat\Phi^{\theta_1}(x,\widehat y,t)
 \ge\widehat\Phi^{\theta_2}(x,\widehat y,t),
 \qquad \widehat{\CE}^{\theta_1}(x,\widehat y,t)
 \ge\widehat{\CE}^{\theta_2}(x,\widehat y,t),
 \qquad w_1(z,t)\ge w_2(z,t).
 \label{eq:value-order}
\end{equation}
The bid value inequality is strict if an optimizer for the $\theta_2$
problem makes a positive cumulative purchase with positive probability
before $T$.

For the ask-normalized problems, on their common solvency domain
$\{(x,\overline y):\overline y\ge0,\ x+\rho_2\overline y>0\}$ and for
every $z>-\rho_2$,
\begin{equation}
 \overline\Phi^{\theta_1}(x,\overline y,t)
 \ge\overline\Phi^{\theta_2}(x,\overline y,t),
 \qquad \overline{\CE}^{\theta_1}(x,\overline y,t)
 \ge\overline{\CE}^{\theta_2}(x,\overline y,t),
 \qquad \overline w_1(z,t)\ge\overline w_2(z,t).
 \label{eq:ask-value-order}
\end{equation}
\end{lemma}

\begin{proof}
We first record a positive-part integrability bound at $R=1$. For any
solvent control $(\widehat L,\widehat M,c)$ under $\theta_i$ from
$(x,\widehat y)$ with $x+\widehat y>0$, let $(0,0,1)$ be the
deterministic bank-only plan from initial cash $K:=T-t+1$; since $r>0$,
its cash balance satisfies
$X_s^b=e^{r(s-t)}\bigl(K-\int_t^s e^{-r(u-t)}\dd u\bigr)\ge e^{r(s-t)}\ge1$
on $[t,T]$. By linearity of \eqref{eq:bid-dynamics},
$(\widehat L,\widehat M,c+1)$ is solvent from $(x+K,\widehat y)$ with
$c_s+1\ge1$ and terminal wealth $W_T+X_T^b\ge W_T+1\ge1$, so its
nonnegative payoff is well defined and $\log(h+1)\ge(\log h)^+\ge0$
yields
\[
 \E_t\!\left[\int_t^T e^{-\beta(s-t)}(\log c_s)^+\dd s
             +e^{-\beta(T-t)}(\log W_T)^+\right]
 \le\widehat\Phi_1^{\theta_i}(x+K,\widehat y,t)<\infty,
\]
and analogously with $\overline\Phi_1^{\theta_i}(x+K,\overline y,t)<\infty$
in ask units for $x+\rho_i\overline y>0$. Together with the constant
sign of $U_R$ for $R\ne1$, this ensures that every solvent control has a
well-defined expected payoff in $[-\infty,\infty)$.

Take any control $(\widehat L,\widehat M,c)$ admissible for the
$\theta_2$ problem from $(x,\widehat y)$ and apply it under
$\theta_1<\theta_2$. Because the stock equation in
\eqref{eq:bid-dynamics} is independent of $\theta$, both paths share the
same stock process $\widehat Y$. The cash difference
$D_s:=X_s^{(1)}-X_s^{(2)}$ satisfies
\[
 \dd D_s=rD_s\dd s+(\theta_2-\theta_1)\dd\widehat L_s,
 \quad D_{t-}=0
 \implies
 D_s=(\theta_2-\theta_1)\int_{[t,s]}e^{r(s-u)}\dd\widehat L_u\ge0
 \quad (s\in[t,T]).
\]
Consequently,
\[
 X_s^{(1)}+\widehat Y_s=X_s^{(2)}+\widehat Y_s+D_s\ge0
 \quad (s\in[t,T]),
 \qquad
 W_T^{(1)}=W_T^{(2)}+D_T\ge W_T^{(2)},
\]
so $(\widehat L,\widehat M,c)$ remains admissible under $\theta_1$ (with
well-defined expected payoff) with identical consumption and weakly
larger terminal wealth. Since $U_R$ is strictly increasing, taking
suprema yields
$\widehat\Phi^{\theta_1}(x,\widehat y,t)\ge\widehat\Phi^{\theta_2}(x,\widehat y,t)$.
Applying the strictly increasing maps $q\mapsto\gamma^{-1}\log(\gamma q)$
on $\{\gamma q>0\}$ (for $R\ne1$) or $q\mapsto q/g(t)$ (for $R=1$), and
the corresponding certainty-equivalent maps, gives \eqref{eq:value-order}.
If an optimizer $(\widehat L^*,\widehat M^*,c^*)$ for $\theta_2$
satisfies $\mathbb P(\widehat L_T^*>0)>0$, then
$\mathbb P(D_T>0)=\mathbb P(\widehat L_T^*>0)>0$. Put
$J_c:=\int_t^T e^{-\beta(s-t)}U_R(c_s^*)\dd s$ and
$J_T:=e^{-\beta(T-t)}U_R(W_T^{(2)})$. Because
$\widehat\Phi^{\theta_2}(x,\widehat y,t)=\E_t[J_c+J_T]$ is finite for
$x+\widehat y>0$ and $J_c^+,J_T^+\in L^1(\mathbb P)$ (by constant sign
for $R\ne1$, and by the positive-part bound above for $R=1$), the
inequalities $J_c^-\le(J_c+J_T)^-+J_T^+$ and
$J_T^-\le(J_c+J_T)^-+J_c^+$ imply both $J_c\in L^1(\mathbb P)$ and
$U_R(W_T^{(2)})\in L^1(\mathbb P)$ (forcing $W_T^{(2)}>0$ almost surely
when $R\ge1$). Strict monotonicity of $U_R$ therefore yields
\begin{align*}
 \E_t\bigl[U_R(W_T^{(2)}+D_T)\bigr]&>\E_t\bigl[U_R(W_T^{(2)})\bigr]\\
 \implies
 \widehat\Phi^{\theta_1}(x,\widehat y,t)
 &\ge\E_t[J_c]+e^{-\beta(T-t)}\E_t\bigl[U_R(W_T^{(2)}+D_T)\bigr]
  >\widehat\Phi^{\theta_2}(x,\widehat y,t).
\end{align*}

For the ask normalization, apply any control $(\overline L,\overline M,c)$
admissible under $\rho_2$ to the $\rho_1$ problem ($\rho_1>\rho_2$). The
stock processes $\overline Y$ coincide, while
$D_s:=X_s^{(1)}-X_s^{(2)}$ satisfies
\[
 \dd D_s=rD_s\dd s+(\rho_1-\rho_2)\dd\overline M_s,
 \quad D_{t-}=0
 \implies
 D_s=(\rho_1-\rho_2)\int_{[t,s]}e^{r(s-u)}\dd\overline M_u\ge0
 \quad (s\in[t,T]).
\]
Hence, at every $s\in[t,T]$,
\[
 X_s^{(1)}+\rho_1\overline Y_s
 =X_s^{(2)}+\rho_2\overline Y_s
   +D_s+(\rho_1-\rho_2)\overline Y_s\ge0,
\]
which (together with the well-definedness bound above) ensures
admissibility under $\rho_1$ and, at $s=T$, gives
$W_T^{(1)}\ge W_T^{(2)}$. Applying the same strictly increasing
transforms yields \eqref{eq:ask-value-order}.
\end{proof}

To isolate how the welfare reduction $w_1\ge w_2$ feeds into the
double-obstacle equation for the reduced marginal value, we decompose
the difference of consumption terms into a linearized transport and
reaction part evaluated at the frozen continuation value $w_2$, plus a
level-coupling remainder. For either normalization, let $(w_i,q_i)$
denote the reduced value and reduced marginal value under $\theta_i$
(that is, $(\widehat w(\cdot;\theta_i),\widehat v(\cdot;\theta_i))$ in
bid units, or $(\overline w(\cdot;\theta_i),\overline v(\cdot;\theta_i))$
in ask units). Define the constants and curvature quantity
\begin{equation}
 a=\frac{\gamma}{1-\gamma}=\frac{1-R}{R},\qquad
 p=\frac1{1-\gamma}=\frac{1}{R}=1+a,\qquad
 Q(q)=q^2+q_z,
 \label{eq:apQ}
\end{equation}
where $Q(q_i)\le0$ almost everywhere away from $z=0$ by \eqref{eq:curvature}.
For power utility ($R\ne1$), we have $\mathcal C_1(w,q)=e^{-aw}q^{-p}Q(q)$.
Define $H(q,\eta):=q^{-p}(q^2+\eta)$, set
$H_i:=H(q_i,q_{iz})=q_i^{-p}Q(q_i)$ for $i=1,2$, and define the
level-coupling remainder by
\begin{equation}
 \mathfrak R:=\left(e^{-aw_1}-e^{-aw_2}\right)q_1^{-p}Q(q_1).
 \label{eq:remainder}
\end{equation}
Adding and subtracting $e^{-aw_2}H_1$ yields the decomposition
\begin{equation}
 \mathcal C_1(w_1,q_1)-\mathcal C_1(w_2,q_2)
 =e^{-aw_2}(H_1-H_2)+\mathfrak R.
 \label{eq:C-split}
\end{equation}
To put $e^{-aw_2}(H_1-H_2)$ in divergence form, set $u:=q_1-q_2$,
define the convex combination $q_\xi^*:=(1-\xi)q_2+\xi q_1$ for
$\xi\in[0,1]$, and put
\[
 B_H:=\int_0^1(q_\xi^*)^{-p}\dd\xi.
\]
Since $p=1+a$, integrating $\frac{\mathrm d}{\mathrm d\xi}(q_\xi^*)^{-a}=-a(q_\xi^*)^{-p}u$
over $[0,1]$ gives $a B_H u=q_2^{-a}-q_1^{-a}$, so differentiating
weakly away from $z=0$ yields $(B_H u)_z=q_1^{-p}q_{1z}-q_2^{-p}q_{2z}$
(which also holds at $a=0$, where $B_H u=\log q_1-\log q_2$). Using
$\partial_z w_2=q_2$ and
$q_1^{1-a}-q_2^{1-a}+a q_2 B_H u
=q_1^{1-a}-q_2^{1-a}+q_2(q_2^{-a}-q_1^{-a})=q_1^{-a}u$, we compute
\begin{align}
 e^{-aw_2}(H_1-H_2)
 &=e^{-aw_2}\big[(B_H u)_z-a q_2 B_H u\big]
   +e^{-aw_2}\big(q_1^{1-a}-q_2^{1-a}+a q_2 B_H u\big)\notag\\
 &=\partial_z(e^{-aw_2} B_H u)+ e^{-aw_2}q_1^{-a}u,
 \label{eq:fluxsplit}
\end{align}
whose zeroth-order coefficient $e^{-aw_2}q_1^{-a}$ is strictly positive.

\begin{lemma}[Sign of the level--marginal coupling]
\label{lem:Rsign}
Under either value order in Lemma~\ref{lem:value-order} and
\eqref{eq:curvature}, almost everywhere away from $z=0$ on the common
spatial domain ($z>-1$ in bid units; $z>-\rho_2$ in ask units),
\begin{equation}
 \operatorname{sgn}\mathfrak R=\operatorname{sgn}\gamma
 \quad\text{whenever }\mathfrak R\ne0.
 \label{eq:Rsign}
\end{equation}
More explicitly, $\mathfrak R\le0$ for $\gamma<0$ and
$\mathfrak R\ge0$ for $0<\gamma<1$ almost everywhere away from $z=0$.
\end{lemma}

\begin{proof}
By \eqref{eq:bid-obstacles}, \eqref{eq:ask-obstacles}, and
\eqref{eq:curvature}, we have $q_1>0$ (so $q_1^{-p}>0$) and
$Q(q_1)\le0$ almost everywhere away from $z=0$, while $w_1\ge w_2$ by
Lemma~\ref{lem:value-order}. Substituting these signs into
\eqref{eq:remainder} yields
\begin{align*}
 \gamma<0\iff a<0:&\qquad
  e^{-aw_1}-e^{-aw_2}\ge0,\quad q_1^{-p}Q(q_1)\le0
  \implies \mathfrak R\le0,\\
 0<\gamma<1\iff a>0:&\qquad
  e^{-aw_1}-e^{-aw_2}\le0,\quad q_1^{-p}Q(q_1)\le0
  \implies \mathfrak R\ge0,
\end{align*}
which proves \eqref{eq:Rsign}.
\end{proof}

Lemma~\ref{lem:Rsign} translates a textbook trade-off of CRRA
consumption theory into the sign structure of the PDE comparison. Since
optimal consumption per unit of normalized stock satisfies
$c^*=e^{-aw}q^{-p}$ with
$a=(1-R)/R=\mathrm{EIS}-1$, a drop in continuation welfare ($w_2\le w_1$)
lowers consumption when $R>1$ ($\mathrm{EIS}<1$, where the wealth
effect dominates) and raises consumption when $0<R<1$ ($\mathrm{EIS}>1$,
where intertemporal substitution toward current consumption dominates).
In the marginal comparison, the resulting remainder $\mathfrak R$ has
the sign of $\gamma=1-R$: it favors the bid-unit sell comparison when
$R>1$ and favors the ask-unit buy comparison when $R<1$. Turning this
local sign into a global comparison of the free boundaries requires a
comparison principle valid across the entire solvency domain, including
the pure-stock state $z=0$ where the diffusion coefficient degenerates.
We develop that global comparison in Section~\ref{sec:main}.

\section{Global marginal comparison}
\label{sec:main}

We now pass from the local sign of $\mathfrak R$ in
Lemma~\ref{lem:Rsign} to a global ordering of the reduced marginal
values and trading boundaries. Writing the difference of the two
double-obstacle equations in divergence form exposes a structural
difficulty: the diffusion coefficient $A(z)=\frac12\sigma^2 z^2$
vanishes at the pure-stock state $z=0$. To cross this degenerate point
using only interior continuity of $w$ and $q$, we establish an $L^1$
positive-part estimate (Lemma~\ref{lem:kato}) and pair it with
certainty-equivalent envelopes from the bank and frictionless Merton
benchmarks (Lemma~\ref{lem:bounds}) to control initial continuity,
slopes, and far-field growth.

Pass to time to maturity $s=T-t\in[0,T]$, write $\partial_s$ for
differentiation with respect to $s$ (so $\partial_s=-\partial_t$), and
write $w_i(z,s)$ and $q_i(z,s)$ for the time-reversed reduced value and
reduced marginal value under $\theta_i$ in either normalization. Set
\[
 A(z):=\tfrac12\sigma^2 z^2,\qquad
 m:=\alpha-r,\qquad d:=m-R\sigma^2 .
\]
Because $A'(z)=\sigma^2 z$ and $d-\sigma^2=\alpha-r-(2-\gamma)\sigma^2$,
the operator in \eqref{eq:L1} satisfies
$-\mathcal L_1^\gamma q=-(Aq_z)_z+\partial_z(dzq-\gamma A q^2)$. For a
pair $(w,q)$, the left side of the time-reversed continuation equation
\eqref{eq:vVI-original} therefore reads
\[
 F(w,q)=\partial_s q-(Aq_z)_z+\partial_z(dzq-\gamma A q^2)
               +\mathcal C_1(w,q).
\]
Set $u:=q_1-q_2$, recall $a,p,B_H,\mathfrak R$ from
\eqref{eq:apQ}--\eqref{eq:fluxsplit}, and define the linearized drift
and strictly positive reaction coefficient
\[
 b:=dz-\gamma A(q_1+q_2)+e^{-aw_2}B_H,\qquad
 c_0:=e^{-aw_2}q_1^{-a}>0.
\]
In either normalization, subtracting $F(w_2,q_2)$ from $F(w_1,q_1)$ and
applying \eqref{eq:C-split} and \eqref{eq:fluxsplit} yields
\begin{equation}
 F(w_1,q_1)-F(w_2,q_2)
   =\partial_s u-(Au_z)_z+(bu)_z+c_0 u+\mathfrak R. \label{eq:linear}
\end{equation}
At $R=1$ (logarithmic utility), take $\mathfrak R=0$, $p=1$, $a=0$, and
replace $e^{-aw_2}$ in both $b$ and $c_0$ by $1/g(T-s)$.

By \citet[Lemma~2.3 and Theorem~5.1]{DaiJiangLiYi2009},
\citet{DaiYang2016}, and \citet[Sections~2 and~3.3]{QianLi2026}, in each
normalization $w$ and $q=w_z$ are continuous on the interior domain
(including across the degenerate point $z=0$), satisfy the obstacle
problems almost everywhere away from $z=0$ with
$w\in W^{2,1}_{2,\mathrm{loc}}$ and $q\in W^{2,1}_{j,\mathrm{loc}}$ for
some $j>3$ (so $q_z$ is locally H\"older continuous and hence locally
bounded away from $z=0$ by one-dimensional parabolic Sobolev embedding;
see \citealp[Chapter~II, Lemma~3.3]{LadyzenskajaSolonnikovUralceva1968}),
and admit the ray contact sets of Section~3. Lemma~\ref{lem:bounds}
below yields continuity up to $s=0$.

\begin{lemma}[Integrated positive-part estimate]
\label{lem:kato}
Write $x^+:=\max(x,0)$ for the positive part of a real number.
On $I=(\ell,\infty)$ with $\ell<0$, let $h\in C(I\times[0,T])$ and let
$b(z,s)$ be continuous in $I\times(0,T]$. Away from $z=0$, assume that
$h\in W^{2,1}_{j,\mathrm{loc}}$ for some $j>3$ and that the weak
derivative $b_z$ is locally bounded. Let $c_0$ be nonnegative and
locally bounded in $I\times(0,T)$ (including across $z=0$), and assume
$|b(z,s)|\le C(1+z)$ for large $z$ uniformly in $s\in(0,T]$. Suppose that
\begin{equation}
 \partial_s h-(Ah_z)_z+(bh)_z+c_0h\le f
 \qquad\text{on }\{h>0\}\setminus\{z=0\}
 \label{eq:sub}
\end{equation}
almost everywhere, where $\mathbf 1_{\{h>0\}}f^+$ is locally integrable
in the interior, including across $z=0$. Assume that $h^+(\cdot,0)=0$,
that $h^+=0$ on $(\ell,\ell+\delta_0]\times[0,T]$ for some
$\delta_0>0$, and that $h^+(z,s)=O(z^{-2})$ as $z\to\infty$
uniformly in $s\in[0,T]$. Then, for every $s\in[0,T]$,
\begin{equation}
 \int_I h^+(z,s)\dd z\le
 \int_0^s\!\int_{I\cap\{h(\cdot,\tilde s)>0\}} f^+(z,\tilde s)\dd z\,\dd\tilde s.
 \label{eq:kato}
\end{equation}
\end{lemma}

\paragraph{Proof sketch.}
Smooth convex approximations of $x\mapsto x^+$ give the distributional
inequality for $h^+$ away from $z=0$. Because $A(z)=O(z^2)$ vanishes
quadratically at $z=0$ and $bh^+$ is continuous across the pure-stock
line, symmetric spatial cutoffs extend the inequality across the
degeneracy with vanishing boundary error; spatial truncation at large
$z$ then uses $h^+=O(z^{-2})$ and $b=O(1+z)$ to yield \eqref{eq:kato}.
The complete proof is given in Appendix~\ref{app:main}.

To verify the initial-continuity and far-field hypotheses of
Lemma~\ref{lem:kato}, and later to control the opposite-sign coupling
remainder in Theorem~\ref{thm:defect}, we bracket the certainty
equivalent between two frictionless extremes: immediate liquidation
into the bank account and frictionless Merton trading at the sale price.

\begin{lemma}[Certainty-equivalent envelopes]
\label{lem:bounds}
Recall $a=(1-R)/R$, $m=\alpha-r$, and $g(t)$ from Section~3. For
$s\in[0,T]$, set $G(s):=g(T-s)$, define the probability measure
$\nu_s(\dd\tilde s):=(e^{-\beta\tilde s}\dd\tilde s+
e^{-\beta s}\delta_s(\dd\tilde s))/G(s)$ on $[0,s]$ (where $\delta_s$ is
the Dirac point mass at $s$), and set $k:=m^2/(2R\sigma^2)$. Put
\[
 C_s(j):=G(s)^{-1}\left(\int_{[0,s]} e^{a(j-\beta)\tilde s}\nu_s(\dd\tilde s)\right)^{1/a},
 \qquad l_s:=C_s(r),\qquad M_s:=C_s(r+k),
\]
using the geometric-mean limit
$G(s)^{-1}\exp\!\bigl((j-\beta)\int_{[0,s]} \tilde s\,\nu_s(\dd\tilde s)\bigr)$
at $a=0$ ($R=1$). In either normalization, for $i\in\{1,2\}$ write
$E_i(z,s)$ for the time-reversed normalized certainty equivalent at
stock coordinate $1$ (namely $E_i(z,s):=\widehat{\CE}^{\theta_i}(z,1,T-s)$
in bid units with sale price $c_i:=1$, or
$E_i(z,s):=\overline{\CE}^{\theta_i}(z,1,T-s)$ in ask units with sale
price $c_i:=\rho_i=1/\theta_i$), and define its spatial slope
$\eta_i(z,s):=\partial_z E_i(z,s)=E_i(z,s)q_i(z,s)$. Then, for all
$z>-c_i$,
\begin{equation}
 l_s(z+c_i)\le E_i(z,s)\le M_s(z+c_i),\qquad
 l_s\le \eta_i(z,s)\le M_s,\qquad
 0\le\log(M_s/l_s)\le ks .
 \label{eq:envelope}
\end{equation}
Moreover, $E_i(z,s)\to z+c_i$ and $q_i(z,s)\to(z+c_i)^{-1}$ locally
uniformly on $(-c_i,\infty)$ as $s\downarrow0$.
\end{lemma}

\paragraph{Proof sketch.}
Immediate liquidation into the bank account yields the lower envelope
$l_s(z+c_i)$, while trading frictionlessly at the sale price $c_i$
yields the Merton upper envelope $M_s(z+c_i)$. Concavity of
$z\mapsto E_i(z,s)$ traps its slope $\eta_i=\partial_z E_i$ between
$l_s$ and $M_s$, and taking $s\downarrow0$ gives local uniform
convergence to the maturity datum. The complete proof is given in
Appendix~\ref{app:main}.

We now verify the left-strip, initial, far-field, and drift-growth
hypotheses of Lemma~\ref{lem:kato} in both normalizations, setting
$(I,h):=((-1,\infty),q_2-q_1)$ in bid units and
$(I,h):=((-\rho_2,\infty),q_1-q_2)$ in ask units (note that
$-\rho_1<-\rho_2<0$ since $1<\theta_1<\theta_2$).
\begin{itemize}
\item \emph{Left-strip vanishing:} By
\citet[Proposition~4.1, Theorem~4.3, and Remark~4.5]{DaiJiangLiYi2009},
\citet[Theorem~1.1]{DaiYi2009}, \citet{DaiYang2016}, and
\citet{QianLi2026}, the sell
boundary is bounded below by the no-consumption sell boundary, which is
uniformly separated from insolvency over $[0,T]$. Hence there exists
$\delta_0>0$ such that on $(\ell,\ell+\delta_0]\times[0,T]$,
\begin{align*}
 \text{bid}\ (\ell=-1):&\quad q_1=q_2=(z+1)^{-1}
  \implies (q_2-q_1)^+=0,\\
 \text{ask}\ (\ell=-\rho_2):&\quad q_2=(z+\rho_2)^{-1}>(z+\rho_1)^{-1}\ge q_1
  \implies (q_1-q_2)^+=0.
\end{align*}
\item \emph{Initial datum ($s=0$):} By \eqref{eq:bid-obstacles} and
\eqref{eq:ask-obstacles},
\[
 h(z,0)=0\quad\text{(bid)},\qquad
 h(z,0)=(z+\rho_1)^{-1}-(z+\rho_2)^{-1}<0\quad\text{(ask)},
\]
so $h^+(\cdot,0)=0$ in both normalizations.
\item \emph{Far-field decay ($z\to\infty$):} The obstacle bounds yield
\begin{align*}
 q_2-q_1&\le\frac{1}{z+1}-\frac{1}{z+\theta_1}
        =\frac{\theta_1-1}{(z+1)(z+\theta_1)}
 &&\text{(bid)},\\
 q_1-q_2&\le\frac{1}{z+\rho_1}-\frac{1}{z+1}
        =\frac{1-\rho_1}{(z+\rho_1)(z+1)}
 &&\text{(ask)},
\end{align*}
so $h^+(z,s)=O(z^{-2})$ uniformly in $s\in[0,T]$.
\item \emph{Reaction and drift regularity and linear growth:} The
reaction coefficient $c_0=e^{-aw_2}q_1^{-a}$ (replaced by $G(s)^{-1}$
at $R=1$) is continuous and strictly positive on $I\times(0,T]$, hence
nonnegative and locally bounded across $z=0$. The drift $b$ is
continuous on $I\times(0,T]$, and $b_z$ is locally bounded away from
$z=0$ because $w_{2z}=q_2$, the obstacle bounds keep $q_i$ locally
bounded away from $0$, and $q_{iz}\in L^\infty_{\mathrm{loc}}$ off
$z=0$. As $z\to\infty$, the obstacles give $A(q_1+q_2)=O(z)$ and
$B_H=O(z^p)$ uniformly in $s\in[0,T]$, while \eqref{eq:envelope} and
$a/\gamma=1/R$ give $e^{-aw_2}=G(s)^{-1/R}E_2(z,s)^{-a}=O(z^{-a})$
uniformly in $s\in[0,T]$ (and at $R=1$, the prefactor
$1/g(T-s)=G(s)^{-1}$ matches $G(s)^{-1/R}E_2(z,s)^{-a}$ with $a=0$).
Since $p-a=1$,
\[
 |b(z,s)|\le|d|\,|z|+|\gamma|A(z)(q_1+q_2)+G(s)^{-1/R}E_2(z,s)^{-a}B_H
 \le C(1+z)
\]
uniformly in $s\in(0,T]$.
\end{itemize}

\begin{theorem}[Asymmetric spread-ratio comparison]
\label{thm:main}
Let $1<\theta_1<\theta_2$ and $t\in[0,T)$. The marginal-value orders
below hold for $z>-1$ in bid units and for $z>-\rho_2=-1/\theta_2$ in
ask units.
\begin{enumerate}
\item If $R>1$ (equivalently $\gamma<0$), then in bid units
\begin{equation}
 \widehat v(z,t;\theta_1)\ge\widehat v(z,t;\theta_2),
 \qquad
 \widehat x_s(t;\theta_1)\ge\widehat x_s(t;\theta_2).
 \label{eq:bid-main}
\end{equation}
Thus $x_s/(1-\mu)$ is nonincreasing in the spread ratio.
\item If $0<R<1$ (equivalently $0<\gamma<1$), then in ask units
\begin{equation}
 \overline v(z,t;\theta_1)\le\overline v(z,t;\theta_2),
 \qquad
 \overline x_b(t;\theta_1)\le\overline x_b(t;\theta_2).
 \label{eq:ask-main}
\end{equation}
Thus $x_b/(1+\lambda)$ is nondecreasing in the spread ratio.
\item At $R=1$ (logarithmic utility), the coupling remainder vanishes
and both marginal-value and boundary comparisons hold, as in
\citet{QianLi2026}.
\end{enumerate}
\end{theorem}

\begin{proof}
On $\{h>0\}\setminus\{z=0\}$, the obstacle bounds yield the strict chains
\begin{align*}
 \text{bid}\ (h=q_2-q_1>0):&\quad
  (z+\theta_2)^{-1}<(z+\theta_1)^{-1}\le q_1<q_2\le(z+1)^{-1},\\
 \text{ask}\ (h=q_1-q_2>0):&\quad
  (z+1)^{-1}\le q_2<q_1\le(z+\rho_1)^{-1}<(z+\rho_2)^{-1}.
\end{align*}
Consequently, in bid units $q_1$ lies strictly below $(z+1)^{-1}$ and
$q_2$ lies strictly above $(z+\theta_2)^{-1}$, whereas in ask units
$q_1$ lies strictly above $(z+1)^{-1}$ and $q_2$ lies strictly below
$(z+\rho_2)^{-1}$. By \eqref{eq:vVI-original} and \eqref{eq:linear},
almost everywhere on $\{h>0\}\setminus\{z=0\}$,
\begin{align*}
 \text{bid}\ (h=-u):&\quad
  F(w_1,q_1)\ge0\ge F(w_2,q_2)
  \implies \partial_s h-(Ah_z)_z+(bh)_z+c_0h\le \mathfrak R,\\
 \text{ask}\ (h=+u):&\quad
  F(w_1,q_1)\le0\le F(w_2,q_2)
  \implies \partial_s h-(Ah_z)_z+(bh)_z+c_0h\le -\mathfrak R,
\end{align*}
giving \eqref{eq:sub} with $f=\mathfrak R$ in bid units and
$f=-\mathfrak R$ in ask units.

In regimes (1)--(2), Lemma~\ref{lem:Rsign} yields $f\le0$ (and $f=0$ at
$R=1$ in both normalizations). Applying Lemma~\ref{lem:kato} and using
continuity of $h^+$ on $I$, we obtain
\[
 \int_I h^+(z,s)\dd z\le0
 \implies h^+(z,s)=0\quad\text{for all }z\in I,
\]
which proves the pointwise marginal-value inequalities in
\eqref{eq:bid-main} and \eqref{eq:ask-main}. For the trading boundaries,
in bid units the ordering $q_2\le q_1\le(z+1)^{-1}$ on $(-1,\infty)$
gives
\begin{align*}
 \bigl(-1,\widehat x_s(t;\theta_2)\bigr]
 &=\{z>-1:q_2(z,s)=(z+1)^{-1}\}\\
 &\subset\{z>-1:q_1(z,s)=(z+1)^{-1}\}
  =\bigl(-1,\widehat x_s(t;\theta_1)\bigr],
\end{align*}
hence $\widehat x_s(t;\theta_1)\ge\widehat x_s(t;\theta_2)$. In ask
units, $\overline x_b(t;\theta_1)\le\overline x_b(t;\theta_2)$ holds
immediately if $\overline x_b(t;\theta_2)=+\infty$; if
$\overline x_b(t;\theta_2)<\infty$, then
$\overline x_b(t;\theta_2)>\overline x_s(t;\theta_2)>-\rho_2$, so
$[\overline x_b(t;\theta_2),\infty)\subset I=(-\rho_2,\infty)$, where
$(z+1)^{-1}\le q_1\le q_2$ gives
\begin{align*}
 \bigl[\overline x_b(t;\theta_2),\infty\bigr)
 &=\{z>-\rho_2:q_2(z,s)=(z+1)^{-1}\}\\
 &\subset\{z>-\rho_2:q_1(z,s)=(z+1)^{-1}\}\\
 &=(-\rho_2,\infty)\cap\bigl[\overline x_b(t;\theta_1),\infty\bigr)
  \subset\bigl[\overline x_b(t;\theta_1),\infty\bigr),
\end{align*}
hence $\overline x_b(t;\theta_1)\le\overline x_b(t;\theta_2)$.
\end{proof}

\subsection{A quantitative bound for the complementary regimes}

Theorem~\ref{thm:main} signs one cost-adjusted boundary on each side of
logarithmic utility because the coupling remainder $\mathfrak R$ aids
the comparison in only one normalization. In the complementary regimes
($0<R<1$ in bid units and $R>1$ in ask units), the source term in
\eqref{eq:sub} enters with the opposite sign. Integrating this positive
source over $\{h>0\}$ bounds the $L^1$ violation of monotonicity of the
reduced marginal value uniformly across spread ratios.

\begin{theorem}[Integrated marginal defect]
\label{thm:defect}
Let $1<\theta_1<\theta_2$, $t\in[0,T)$, and $s=T-t\in(0,T]$. Take
$(h,I)=(q_2-q_1,(-1,\infty))$ in bid units when $0<R<1$, or
$(h,I)=(q_1-q_2,(-\rho_2,\infty))$ in ask units when $R>1$. Recall
$a=(1-R)/R$ and $G,l,M$ from Lemma~\ref{lem:bounds}, and set
$L_{\tilde s}:=\log(M_{\tilde s}/l_{\tilde s})$ for $\tilde s\in[0,s]$. Then
\begin{equation}
 \int_I h^+(z,s)\dd z
 \le |a|\int_0^s G(\tilde s)^{-1/R}L_{\tilde s}^2
      \max_{l_{\tilde s}^2/M_{\tilde s}\le x\le M_{\tilde s}} x^{-a}\dd\tilde s .
 \label{eq:defect}
\end{equation}
For $R$ in any compact neighborhood of one in $(0,\infty)$, the right
side is at most $C|1-R|s^3$, with $C$ independent of $\theta_1$ and
$\theta_2$.
\end{theorem}

\paragraph{Proof sketch.}
As in Theorem~\ref{thm:main}, the obstacle test yields \eqref{eq:sub}
with source $f=\pm\mathfrak R$, whose positive part is now integrated
over $\{h>0\}$. Factoring $|\mathfrak R|$ via the certainty-equivalent
slope $\eta_1=E_1 q_1$ and the log-value gap $\Delta=w_1-w_2$, the
envelope bounds of Lemma~\ref{lem:bounds} bound the prefactor by
$|a|G(\tilde s)^{-1/R}L_{\tilde s}\max x^{-a}$ while concavity bounds
the spatial integral of $-Q(q_1)/q_1$ on $I\setminus\{0\}$ by
$L_{\tilde s}$. Applying Tonelli's theorem and Lemma~\ref{lem:kato}
gives \eqref{eq:defect}, and inserting $L_{\tilde s}\le k\tilde s$
yields the uniform $O(|1-R|s^3)$ rate near $R=1$. The complete proof is
given in Appendix~\ref{app:main}.

Together, Theorems~\ref{thm:main} and~\ref{thm:defect} complete the
global PDE comparison: on each side of logarithmic utility, one
cost-adjusted boundary is globally ordered in the spread ratio, while
any $L^1$ violation of marginal-value monotonicity on the complementary
side vanishes at rate $|1-R|\tau^3$ as preferences approach logarithmic
utility. In the next section, we translate these analytical orderings
into their concrete financial consequences for welfare incidence,
consumption, risky-share triggers, and raw trading boundaries.

\section{Economic and comparative-static consequences}

The marginal-value and value-function orderings of
Sections~\ref{sec:compare} and~\ref{sec:main} have direct implications
for investor welfare and portfolio management. Below, we examine who
bears the largest proportional welfare cost from wider spreads
(Section~7.1), how illiquidity alters optimal consumption in trading
regions through the elasticity of intertemporal substitution
(Section~7.2), how cost-adjusted triggers widen relative to the
frictionless Merton share (Section~7.3), and why nominal cash-to-stock
boundaries can behave very differently from cost-adjusted triggers once
optimal portfolios use leverage (Section~7.4).

\subsection{Policy interpretation}

Bid-valued stock shares are the natural units for a sale, and
ask-valued shares are the natural units for a purchase. A change in the
spread ratio alters both the incentive to trade and the price at which a
portfolio is marked. The next corollary fixes the valuation convention
(bid or ask) within each comparison.

\begin{corollary}[Incidence of the welfare loss]
\label{cor:welfare}
Let $1<\theta_1<\theta_2$, $t\in[0,T)$, and $s=T-t$. For $i\in\{1,2\}$,
recall the normalized certainty equivalents $E_i(z,s)$ from
Lemma~\ref{lem:bounds} on the common domain ($z>-1$ in bid units;
$z>-1/\theta_2$ in ask units). At any fixed positive level of marked
wealth, the proportional certainty-equivalent loss
$1-E_2(z,s)/E_1(z,s)$ from raising the spread ratio from $\theta_1$ to
$\theta_2$ is nondecreasing in $z$ in bid units when $R\ge1$, and
nonincreasing in $z$ in ask units when $R\le1$. It is constant on the
respective common contact regions. The highest bid loss in the first
case is attained at all cash. The right side of \eqref{eq:defect} bounds
the negative variation of the loss in bid units for $R<1$ and its
positive variation in ask units for $R>1$.
\end{corollary}

\begin{proof}
One-homogeneity of the certainty equivalent cancels marked wealth in
the ratio $E_2/E_1$. Since $\partial_z E_i=E_i q_i$ and
$0<E_2/E_1\le1$ by Lemma~\ref{lem:value-order}, differentiating gives
\[
 \partial_z\!\left(1-\frac{E_2}{E_1}\right)
 =-\frac{E_2}{E_1}\,\partial_z\log\frac{E_2}{E_1}
 =\frac{E_2}{E_1}(q_1-q_2).
\]
By Theorem~\ref{thm:main}, we have $\partial_z(1-E_2/E_1)\ge0$ in bid
units when $R\ge1$ ($q_1\ge q_2$) and $\partial_z(1-E_2/E_1)\le0$ in ask
units when $R\le1$ ($q_1\le q_2$). On each common contact region,
$q_1=q_2=(z+1)^{-1}$, so $\partial_z(1-E_2/E_1)=0$ and the proportional
loss is constant. Writing $V^-(f;I):=\int_I(-f'(z))^+\dd z$ and
$V^+(f;I):=\int_I(f'(z))^+\dd z$ for the negative and positive
variations of $f\in C^1(I)$, using $0<E_2/E_1\le1$ gives, in bid units
when $0<R<1$,
\[
 V^-\!\left(1-\frac{E_2(\cdot,s)}{E_1(\cdot,s)};\,(-1,\infty)\right)
 =\int_{-1}^\infty\frac{E_2}{E_1}(q_2-q_1)^+\dd z
 \le\int_{-1}^\infty(q_2-q_1)^+\dd z,
\]
and in ask units when $R>1$,
\[
 V^+\!\left(1-\frac{E_2(\cdot,s)}{E_1(\cdot,s)};\,(-\rho_2,\infty)\right)
 =\int_{-\rho_2}^\infty\frac{E_2}{E_1}(q_1-q_2)^+\dd z
 \le\int_{-\rho_2}^\infty(q_1-q_2)^+\dd z;
\]
both right-hand sides are bounded by \eqref{eq:defect}.

For the all-cash limit in bid units, immediate liquidation
$(z,1)\to(z+1,0)$ and immediate purchase $(z+\theta,0)\to(z,1)$ yield,
for every $z>-1$,
\begin{equation}
 \widehat\Phi^\theta(z+1,0,t)\le \widehat\Phi^\theta(z,1,t)
             \le \widehat\Phi^\theta(z+\theta,0,t).
 \label{eq:cashsqueeze}
\end{equation}
Converting \eqref{eq:cashsqueeze} to certainty equivalents and applying
one-homogeneity at $\widehat y=0$ gives, for $i\in\{1,2\}$ and $z>0$,
\begin{align*}
 \left(1+\frac1z\right)\widehat{\CE}^{\theta_i}(1,0,t)
 &\le\frac{E_i(z,s)}{z}
  \le\left(1+\frac{\theta_i}{z}\right)\widehat{\CE}^{\theta_i}(1,0,t),\\
 \lim_{z\to\infty}\frac{E_i(z,s)}{z}
 &=\widehat{\CE}^{\theta_i}(1,0,t)
 \implies
 \lim_{z\to\infty}\!\left(1-\frac{E_2(z,s)}{E_1(z,s)}\right)
 =1-\frac{\widehat{\CE}^{\theta_2}(1,0,t)}{\widehat{\CE}^{\theta_1}(1,0,t)},
\end{align*}
which attains the maximum when $R\ge1$.
\end{proof}

The welfare incidence in Corollary~\ref{cor:welfare} has a transparent
economic interpretation rooted in how each marking convention assigns
trading frictions. In bid (liquidation) units, existing stock holdings
are already marked at their net liquidation value $(1-\mu)Y$, so the
spread ratio $\theta$ taxes exclusively future stock purchases. An
investor starting with more cash relative to stock must pay this entry
spread on a larger share of wealth to access the equity premium; when
$R\ge1$, the proportional certainty-equivalent loss therefore rises
monotonically with $z$ and peaks at an all-cash portfolio. Conversely,
in ask (replacement-cost) units, stock purchases are frictionless while
$\rho=1/\theta$ acts as a liquidation haircut on sales and terminal
stock holdings. Investors with lower cash-to-stock ratios hold more
equity per dollar of ask-marked wealth and therefore suffer a larger
proportional loss when $R\le1$. Finally, inside any common trading
region, immediate rebalancing shifts every initial state along a ray of
constant marked wealth to the boundary of the no-trade region, which
explains why the proportional loss is flat across each common contact
region.

\subsection{A liquidity effect on optimal consumption}

While Theorem~\ref{thm:main} and Corollary~\ref{cor:welfare} characterize
when the investor trades and how welfare losses vary across initial
portfolios, the value ordering of Lemma~\ref{lem:value-order} also
determines how a wider spread ratio alters optimal consumption whenever
the investor is actively rebalancing.

\begin{proposition}[Spread ratio and the marginal propensity to consume]
\label{prop:consumption-propensity}
Let $(\lambda_1,\mu_1)$ and $(\lambda_2,\mu_2)$ be two cost pairs with
spread ratios $1<\theta_1<\theta_2$, where
$\theta_i=(1+\lambda_i)/(1-\mu_i)$, and let $c_i^*(X,Y,t)$ denote the
corresponding optimal feedback consumption rate from \eqref{eq:legendre}.
For any date $t\in[0,T)$, for $(X,Y)$ in the sell region of
$(\lambda_i,\mu_i)$ define
\[
 \kappa_s(t;\theta_i)
 =\frac{c_i^*(X,Y,t)}{X+(1-\mu_i)Y},
\]
and, whenever the buy region of $(\lambda_i,\mu_i)$ is nonempty, for
$(X,Y)$ in that buy region define
\[
 \kappa_b(t;\theta_i)
 =\frac{c_i^*(X,Y,t)}{X+(1+\lambda_i)Y}.
\]
Each defined ratio is independent of the particular state inside its
respective trading region and depends on the cost pair only through
$\theta_i$. For $j=s$, and for $j=b$ whenever the common ask-normalized
buy region is nonempty,
\begin{align}
 R>1:\qquad &\kappa_j(t;\theta_1)\ge
                    \kappa_j(t;\theta_2),             \label{eq:kappa-high-R}\\
 0<R<1:\qquad &\kappa_j(t;\theta_1)\le
                    \kappa_j(t;\theta_2).             \label{eq:kappa-low-R}
\end{align}
Both buy-side inequalities are strict when the common ask-normalized buy
region is nonempty, as shown in Corollary~\ref{cor:buystrict} below.
At $R=1$, both marked-wealth propensities equal $1/g(t)$. Thus the
direction of the consumption response depends on whether the elasticity
of intertemporal substitution $1/R$ is above or below one.
\end{proposition}

\begin{proof}
For power utility ($R\ne1$), the first-order condition
\eqref{eq:legendre} is $(c_i^*)^{\gamma-1}=\Phi_x^{\lambda_i,\mu_i}(X,Y,t)$.
In bid units, set $\widehat Y:=(1-\mu_i)Y>0$ and $z:=X/\widehat Y>-1$.
Differentiating $\Phi^{\lambda_i,\mu_i}(X,Y,t)=\widehat\Phi^{\theta_i}(X,\widehat Y,t)$
via \eqref{eq:phix} and raising to $(\gamma-1)^{-1}=-p$ (with $a,p$ from
\eqref{eq:apQ}) yields
\begin{equation}
 \Phi_x^{\lambda_i,\mu_i}(X,Y,t)
 =\widehat Y^{\gamma-1}e^{\gamma\widehat w_i(z,t)}\widehat v_i(z,t)
 \implies
 c_i^*(X,Y,t)=\widehat Y\,e^{-a\widehat w_i(z,t)}\widehat v_i(z,t)^{-p}.
 \label{eq:consumption-feedback}
\end{equation}
On the bid-normalized sell region ($z\le\widehat x_s(t;\theta_i)$), we
have $\widehat v_i(z,t)=(z+1)^{-1}$. Integrating
$\partial_z\widehat w_i=\widehat v_i$ and using $p-a=1$ gives
\begin{align*}
 \widehat w_i(z,t)&=\log(z+1)+C_{s,i}(t),\\
 c_i^*(X,Y,t)&=e^{-aC_{s,i}(t)}\widehat Y(z+1)
              =e^{-aC_{s,i}(t)}\bigl(X+(1-\mu_i)Y\bigr),
 \qquad
 \kappa_s(t;\theta_i)=e^{-aC_{s,i}(t)},
\end{align*}
where $C_{s,i}(t)$ depends on the cost pair only through $(t,\theta_i)$.
By Lemma~\ref{lem:value-order}, on any common sell state,
\[
 \widehat w_1\ge\widehat w_2
 \implies C_{s,1}(t)\ge C_{s,2}(t)
 \implies
 \begin{cases}
  \kappa_s(t;\theta_1)\ge\kappa_s(t;\theta_2) & (R>1,\ a<0),\\
  \kappa_s(t;\theta_1)\le\kappa_s(t;\theta_2) & (0<R<1,\ a>0).
 \end{cases}
\]

Symmetrically, in ask units set $\overline Y:=(1+\lambda_i)Y>0$ and
$z:=X/\overline Y>-\rho_i$, so
$c_i^*(X,Y,t)=\overline Y\,e^{-a\overline w_i(z,t)}\overline v_i(z,t)^{-p}$.
Whenever the ask-normalized buy region ($z\ge\overline x_b(t;\theta_i)$)
is nonempty, $\overline v_i(z,t)=(z+1)^{-1}$ yields
$\overline w_i(z,t)=\log(z+1)+C_{b,i}(t)$ (which also holds for $R=1$,
with $C_{b,i}(t)$ depending on the cost pair only through $(t,\theta_i)$),
and hence for $R\ne1$,
\[
 c_i^*(X,Y,t)=e^{-aC_{b,i}(t)}\bigl(X+(1+\lambda_i)Y\bigr),\qquad
 \kappa_b(t;\theta_i)=e^{-aC_{b,i}(t)}.
\]
When the common ask-normalized buy region is nonempty, evaluating the
ask value order $\overline w_1\ge\overline w_2$ of
Lemma~\ref{lem:value-order} on any common buy state (which satisfies
$z\ge\overline x_b(t;\theta_2)>-\rho_2$) implies
$C_{b,1}(t)\ge C_{b,2}(t)$ and gives
\eqref{eq:kappa-high-R}--\eqref{eq:kappa-low-R} for $j=b$.
For logarithmic utility ($R=1$), the first-order condition
$c_i^*=(\Phi_{1,x}^{\lambda_i,\mu_i})^{-1}$ yields, on each common
obstacle $(z+1)^{-1}$,
\begin{align*}
 \text{sell}:\quad c_i^*(X,Y,t)
  &=\frac{\widehat Y}{g(t)\widehat v_i(z,t)}
   =\frac{X+(1-\mu_i)Y}{g(t)},\\
 \text{buy}:\quad c_i^*(X,Y,t)
  &=\frac{\overline Y}{g(t)\overline v_i(z,t)}
   =\frac{X+(1+\lambda_i)Y}{g(t)},
\end{align*}
so both marked-wealth propensities equal $1/g(t)$. Finally, on the
all-cash ray $\{Y=0,\ X>0\}$ inside the buy cone, \eqref{eq:cashsqueeze}
in raw coordinates gives, for fixed $X>0$,
\[
 \Phi^{\lambda_i,\mu_i}\bigl(X+(1-\mu_i)Y,\,0,\,t\bigr)
 \le\Phi^{\lambda_i,\mu_i}(X,Y,t)
 \le\Phi^{\lambda_i,\mu_i}\bigl(X+(1+\lambda_i)Y,\,0,\,t\bigr),
\]
where inside the buy region $\Phi^{\lambda_i,\mu_i}(X,Y,t)$ equals
$\gamma^{-1}e^{\gamma C_{b,i}(t)}(X+\overline Y)^\gamma$ ($R\ne1$) and
$g(t)[\log(X+\overline Y)+C_{b,i}(t)]$ ($R=1$). Sending $Y\downarrow0$
(using homogeneity and continuity at $Y=0$) identifies
$\Phi^{\lambda_i,\mu_i}(X,0,t)=\gamma^{-1}e^{\gamma C_{b,i}(t)}X^\gamma$
(resp.\ $g(t)[\log X+C_{b,i}(t)]$), and differentiating in $X>0$ extends
the same buy-side propensity $\kappa_b(t;\theta_i)$ to $\{Y=0,\ X>0\}$.
\end{proof}

Proposition~\ref{prop:consumption-propensity} makes visible the same
intertemporal trade-off that drove the sign of the coupling remainder
in Section~\ref{sec:compare}. A wider spread lowers the effective
return on dynamic rebalancing and reduces continuation welfare. When
$\mathrm{EIS}=1/R<1$ ($R>1$), the investor prioritizes consumption
smoothing across dates: the wealth effect dominates, so the optimal
consumption-to-marked-wealth ratio falls to preserve capital against
higher trading costs. When $\mathrm{EIS}=1/R>1$ ($R<1$), intertemporal
substitution dominates: because investing in the stock has become more
costly, the investor shifts resources into current consumption and the
propensity rises. At $\mathrm{EIS}=1$ ($R=1$), the two forces offset
exactly, leaving optimal consumption equal to the fixed horizon share
$1/g(t)$ of marked wealth regardless of liquidity.

\subsection{The Merton benchmark}

To express the trading-boundary comparative statics in portfolio-weight
coordinates standard in asset allocation, we relate the cost-adjusted
boundaries to the frictionless Merton benchmark. The frictionless
Merton risky share and cash-to-stock ratio are
\begin{equation}
 \pi_M=\frac{\alpha-r}{R\sigma^2},
 \qquad
 x_M^{(R)}=\frac{1-\pi_M}{\pi_M}
 =-1+\frac{R\sigma^2}{\alpha-r}.
 \label{eq:Merton}
\end{equation}
The following benchmark properties are established by
\citet[Theorems~4.3 and~4.6]{DaiJiangLiYi2009}, with the negative-power
extension of \citet{DaiYang2016}; see also \citet{QianLi2026} for
logarithmic utility.

\begin{proposition}[Finite-horizon CRRA geometry]
\label{prop:known}
For every $t<T$,
\begin{align}
 x_s(t;\lambda,\mu)&\le(1-\mu)x_M^{(R)},
 \label{eq:known-sell}\\
 x_b(t;\lambda,\mu)&\ge(1+\lambda)x_M^{(R)}.
 \label{eq:known-buy}
\end{align}
Furthermore,
\begin{equation}
 \operatorname{sgn}x_s(t)=
 \operatorname{sgn}\left(R\sigma^2-(\alpha-r)\right),
 \label{eq:sign-xs}
\end{equation}
with equality identically in the knife-edge case $R\sigma^2=\alpha-r$.  If $x_s^0,x_b^0$ denote
the no-consumption boundaries and $x_s^c,x_b^c$ the consumption boundaries,
then
\begin{equation}
 x_s^c(t)\ge x_s^0(t),
 \qquad x_b^c(t)\ge x_b^0(t).
 \label{eq:cons-order}
\end{equation}
\end{proposition}

Dividing \eqref{eq:known-sell}--\eqref{eq:known-buy} by the respective
price factors gives the cost-adjusted Merton bounds
\begin{equation}
 \frac{x_s(t;\lambda,\mu)}{1-\mu}
 \le x_M^{(R)}\le
 \frac{x_b(t;\lambda,\mu)}{1+\lambda}.
 \label{eq:Merton-sandwich}
\end{equation}

Define the bid-valued sell trigger and ask-valued buy trigger by
\begin{equation}
 \pi_s^{\rm bid}(t;\theta)=
 \frac1{1+\widehat x_s(t;\theta)},
 \qquad
 \pi_b^{\rm ask}(t;\theta)=
 \frac1{1+\overline x_b(t;\theta)}.
 \label{eq:trigger-shares}
\end{equation}
These are, respectively, the stock shares of bid liquidation wealth
$X+(1-\mu)Y$ and ask-marked wealth $X+(1+\lambda)Y$. Equation
\eqref{eq:Merton-sandwich} is equivalent to
\begin{equation}
 \pi_b^{\rm ask}(t;\theta)\le\pi_M\le
 \pi_s^{\rm bid}(t;\theta).
 \label{eq:share-sandwich}
\end{equation}
Because $q\mapsto1/(1+q)$ is strictly decreasing on $(-1,\infty)$,
Theorem~\ref{thm:main} implies directly that as $\theta$ increases, the
sell trigger $\pi_s^{\rm bid}$ is nondecreasing (moving weakly outward
from $\pi_M$) when $R\ge1$, and the buy trigger $\pi_b^{\rm ask}$ is
nonincreasing (moving weakly outward from $\pi_M$) when $R\le1$; both
hold at $R=1$.

\subsection{Raw boundaries and the leverage threshold}

In practice, portfolio mandates and empirical studies often monitor
unadjusted cash-to-stock ratios $(x_s,x_b)$ rather than bid- or
ask-adjusted coordinates. Moving from cost-adjusted triggers back to
raw boundaries introduces a valuation factor ($1-\mu$ on the sell side
and $1+\lambda$ on the buy side) whose sign interaction depends
critically on whether the optimal frictionless portfolio uses leverage.
The no-leverage condition
\begin{equation}
 \alpha-r\le R\sigma^2
 \label{eq:no-leverage}
\end{equation}
is equivalent to $x_M^{(R)}\ge0$ and $\pi_M\le1$.  By
\eqref{eq:sign-xs} and $x_b>x_s$, both raw boundaries are then nonnegative.

\begin{corollary}[Trading costs and raw boundaries]
\label{cor:raw}
Fix $t\in[0,T)$, and consider the raw sell and buy boundaries
$x_s(t;\lambda,\mu)$ and $x_b(t;\lambda,\mu)$.
\begin{enumerate}
\item If $R>1$, the raw sell boundary is nonincreasing in the purchase
cost rate $\lambda$. Under \eqref{eq:no-leverage}, it is nonincreasing
in both $\lambda$ and $\mu$.
\item If $0<R<1$, the raw buy boundary is nondecreasing in the sale
cost rate $\mu$. Under \eqref{eq:no-leverage}, it is nondecreasing in both
$\lambda$ and $\mu$.
\item If $R=1$ and \eqref{eq:no-leverage} holds, both raw boundaries
move weakly outward with either cost rate, as in \citet{QianLi2026}.
\end{enumerate}
\end{corollary}

\begin{proof}
For $R>1$, write $x_s(t;\lambda,\mu)=(1-\mu)\widehat x_s(t;\theta)$,
where $\widehat x_s(t;\theta)$ is nonincreasing in $\theta$ by
Theorem~\ref{thm:main}. Holding $\mu$ fixed shows that $x_s$ is
nonincreasing in $\lambda$. Under \eqref{eq:no-leverage}, we have
$\widehat x_s(t;\theta)\ge0$ by \eqref{eq:sign-xs}, so for
$\mu_2>\mu_1$ (hence $\theta_2>\theta_1$),
\[
 (1-\mu_2)\widehat x_s(t;\theta_2)
 \le(1-\mu_1)\widehat x_s(t;\theta_2)
 \le(1-\mu_1)\widehat x_s(t;\theta_1),
\]
proving the sale-cost monotonicity.

For $0<R<1$, write $x_b(t;\lambda,\mu)=(1+\lambda)\overline x_b(t;\theta)$,
where $\overline x_b(t;\theta)$ is nondecreasing in $\theta$ by
Theorem~\ref{thm:main}. Holding $\lambda$ fixed shows that $x_b$ is
nondecreasing in $\mu$. Under \eqref{eq:no-leverage}, we have
$\overline x_b(t;\theta)\ge x_M^{(R)}\ge0$ by \eqref{eq:Merton-sandwich},
so for $\lambda_2>\lambda_1$ (hence $\theta_2>\theta_1$),
\[
 (1+\lambda_1)\overline x_b(t;\theta_1)
 \le(1+\lambda_2)\overline x_b(t;\theta_1)
 \le(1+\lambda_2)\overline x_b(t;\theta_2),
\]
proving the purchase-cost monotonicity (including when
$\overline x_b=+\infty$). Combining both cases yields $R=1$.
\end{proof}

Under leverage, a higher sale cost rate can move the raw sell boundary
strictly inward while the bid-adjusted sell boundary stays fixed
(see the example following Corollary~\ref{cor:terminal-raw-phase}).

When the adjusted boundaries $\widehat x_s(t;\theta)$ and
$\overline x_b(t;\theta)$ are finite and differentiable in $\theta$ at
a fixed date, the chain rule gives
\[
 \partial_\lambda x_s=\partial_\theta\widehat x_s,\qquad
 \partial_\mu x_s=-\widehat x_s+\theta\,\partial_\theta\widehat x_s,\qquad
 \partial_\mu x_b=\theta^2\,\partial_\theta\overline x_b,\qquad
 \partial_\lambda x_b=\overline x_b+\theta\,\partial_\theta\overline x_b.
\]
The leading terms $-\widehat x_s$ and $\overline x_b$ reflect the
change in bid or ask valuation; in a leveraged portfolio they can
oppose the response of the cost-adjusted boundary. Economically, when
the investor borrows cash ($X<0$) against equity collateral ($Y>0$),
raising the sale cost rate $\mu$ imposes a larger liquidation haircut
on the stock collateral backing a fixed dollar debt $|X|$. Even if the
investor's true economic risk limit $\pi_s^{\rm bid}$ does not change,
the lower net liquidation value $(1-\mu)Y$ brings the leveraged
portfolio closer to that risk limit, so deleveraging begins at a less
negative raw cash-to-stock ratio $x_s=(1-\mu)\widehat x_s$.

All comparative statics established thus far are weak inequalities.
They leave open a basic economic question for finite-horizon markets:
when does a higher spread ratio strictly reduce welfare and shift
trading triggers, and when does sensitivity to $\theta$ disappear
altogether on one or both sides of the market? Section~\ref{sec:freeze}
resolves this distinction.

\section{When a higher spread ratio ceases to matter}
\label{sec:freeze}

Over a finite horizon $\tau=T-t$, an investor must recover trading
frictions before terminal liquidation at $T$. This amortization
constraint creates two distinct regimes in which marginal increases in
the spread ratio cease to matter. First, once $\theta$ reaches the
all-cash entry breakeven cutoff $\theta_c=e^{(\alpha-r)\tau}$, the
expected equity premium over the remaining horizon no longer covers the
round-trip spread, so the option to purchase stock loses all value
across every initial portfolio (Sections~8.1--8.2). Second, when the
frictionless risky share exceeds one, volatility risk lowers the
relevant cutoff for an investor already in debt, freezing the
bid-adjusted sell boundary at the earlier threshold $e^{d\tau}$ while
cash-rich investors still face a finite buy trigger that retreats
rapidly as $\theta\uparrow\theta_c$ (Sections~8.3--8.4). We then trace
the implications of both plateaus for raw trading boundaries
(Section~8.5).

\subsection{The last-buy time}

Let $\tau=T-t>0$ be time to maturity and define the last-buy horizon
\begin{equation}
 \tau_0(\theta)=
 \frac1{\alpha-r}\log\!\left(\frac{1+\lambda}{1-\mu}\right)
 =\frac{\log\theta}{\alpha-r}.
 \label{eq:tau0}
\end{equation}
Equivalently, at a fixed remaining horizon $\tau$ define the critical spread ratio
\begin{equation}
 \theta_c(\tau)=e^{(\alpha-r)\tau}.
 \label{eq:theta-critical}
\end{equation}
\citet[Theorem~4.6]{DaiJiangLiYi2009}, together with the negative-power
extension of \citet{DaiYang2016} and the logarithmic formulation of \citet{QianLi2026}, give
for every $R>0$
\begin{equation}
 x_b(t;\lambda,\mu)=+\infty
 \quad\Longleftrightarrow\quad
 0<T-t\le\tau_0(\theta).
 \label{eq:last-buy}
\end{equation}
The cutoff is independent of risk aversion and discounting. On this
interval, the expected proceeds from buying stock and holding it to
maturity are at most the terminal value of investing its purchase
price in the bank.

For logarithmic utility with fixed $\mu$, \citet[Remark~2]{QianLi2026}
observe that the sell boundary is independent of $\lambda$ once
$\theta\ge\theta_c$. To determine how the cutoff $\theta_c$ shapes
investor welfare and optimal rebalancing across all CRRA preferences and
all initial portfolios (including an all-cash position), we compare the
full problem against a benchmark in which stock purchases are prohibited.

For a bid-normalized initial state $(x,\widehat y)$ at time $t$, let
$\mathcal A^{\mathrm{np}}_t(x,\widehat y)$ be the set of admissible pairs
$(\widehat M,c)$ with the same admissibility requirements as in
Section~3.1 ($\widehat M$ adapted, right-continuous, nondecreasing, and
finite on $[t,T]$ with $\widehat M_{t-}=0$; $c\ge0$ progressively
measurable and almost surely integrable on $[t,T]$; and the expected
utility payoff well defined) for which
\begin{align}
 \dd X_s&=(rX_s-c_s)\dd s+\dd\widehat M_s,\notag\\
 \dd\widehat Y_s&=\alpha\widehat Y_s\dd s
 +\sigma\widehat Y_{s-}\dd B_s-\dd\widehat M_s,
 \qquad \widehat Y_s\ge0,\quad X_s+\widehat Y_s\ge0,
                                                        \label{eq:no-purchase-dynamics}
\end{align}
with $(X_{t-},\widehat Y_{t-})=(x,\widehat y)$.  Define the no-purchase value
\begin{equation}
 \widehat\Phi^{\mathrm{np}}(x,\widehat y,t)
 :=\sup_{(\widehat M,c)\in\mathcal A^{\mathrm{np}}_t(x,\widehat y)}
 \E_t\!\left[\int_t^T e^{-\beta(s-t)}U_R(c_s)\dd s
 +e^{-\beta(T-t)}U_R(X_T+\widehat Y_T)\right].
 \label{eq:no-purchase-value}
\end{equation}
We use the extended-value convention at zero. In bid units, both
the admissible set and the objective in \eqref{eq:no-purchase-value}
are independent of $\theta$.

\subsection{Strict decrease at all cash and saturation of the full value}

Equivalence \eqref{eq:last-buy} tells us when the buy region disappears
at finite cash-to-stock ratios, but leaves open what happens to an
all-cash investor ($y=0$) and whether optimal welfare across all
initial states collapses to the no-purchase value $\widehat\Phi^{\rm np}$
at $\theta_c$. Economically, an all-cash investor faces zero
first-order portfolio risk on an infinitesimal stock purchase: for
$\theta<\theta_c=e^{m\tau}$, expected buy-and-hold stock returns beat
the bank account net of the round-trip spread, so each spread increase
strictly erodes all-cash welfare; once $\theta\ge\theta_c$, expected
excess returns cannot amortize the entry cost, and prohibiting
purchases altogether entails no welfare loss from any starting
portfolio. Theorem~\ref{thm:plateau} makes both statements exact.

\begin{theorem}[Value saturation]
\label{thm:plateau}
Let $R>0$, $t\in[0,T)$, $\tau=T-t>0$, $m=\alpha-r>0$, and
$\theta_c=e^{m\tau}$. For every $x>0$,
$\theta\mapsto\widehat\Phi^\theta(x,0,t)$ is strictly decreasing on
$(1,\theta_c]$ and constant on $[\theta_c,\infty)$. Furthermore,
\begin{equation}
 \widehat\Phi^\theta(\cdot,\cdot,t)=
 \widehat\Phi^{\mathrm{np}}(\cdot,\cdot,t)
 \ \text{on }\{(x,\widehat y)\in\mathbb R\times[0,\infty):x+\widehat y\ge0\}
 \quad\Longleftrightarrow\quad \theta\ge\theta_c.
 \label{eq:freezing-single-value}
\end{equation}
Thus for $\theta\ge\theta_c$ the bid-adjusted sell boundary is common
to all such problems; denote it by $\widehat x_s^{\rm np}(t)$.
\end{theorem}

\paragraph{Proof sketch.}
Working in bid units, we first establish a bid risk-neutral budget
bound that gives uniform integrability of positive utility across
admissible policies. When $\theta\ge\theta_c$, the deterministic
multiplier $k_s=e^{m(T-s)}\in[1,\theta]$ turns discounted portfolio
wealth plus cumulative consumption and trading expenses into a
$\mathbb P$-supermartingale, forcing the all-cash value to equal the
deterministic bank value $\mathcal B_t(x)$; when $\theta<\theta_c$, an
infinitesimal buy-and-hold perturbation beats $\mathcal B_t(x)$, and
tightness of terminal wealth forces discounted purchases to vanish in
probability, giving strict pairwise decrease on $(1,\theta_c]$. To prove \eqref{eq:freezing-single-value}
across the entire bid solvency cone when $\theta\ge\theta_c$, we
eliminate purchases backward date by date on finite deterministic grids
(replacing each net purchase by a convex combination of the continuation
policy and the bank plan) and then pass to general singular trading
policies by shifting trades onto vanishing-mesh grids with a stopped
fallback cushion. The complete proof is given in
Appendix~\ref{app:freeze}.

\begin{corollary}[Strict consumption response at purchase]
\label{cor:buystrict}
Let $1<\theta_1<\theta_2$ and $t\in[0,T)$. If both buy boundaries
$\overline x_b(t;\theta_1)$ and $\overline x_b(t;\theta_2)$ are finite,
then the buy-side inequalities in
Proposition~\ref{prop:consumption-propensity} are strict for $R\ne1$.
\end{corollary}
\begin{proof}
Finiteness of both buy boundaries and \eqref{eq:last-buy} yield
$1<\theta_1<\theta_2<\theta_c(\tau)$. For $R\ne1$, on the common
ask-normalized buy region
$z\ge\max(\overline x_b(t;\theta_1),\overline x_b(t;\theta_2))$,
Proposition~\ref{prop:consumption-propensity} gives
$\overline w_i(z,t)=\log(z+1)+C_{b,i}(t)$ and
$\kappa_b(t;\theta_i)=e^{-aC_{b,i}(t)}$. Since an ask state $(z,1)$
corresponds to raw stock $(1+\lambda_i)^{-1}$ and bid stock
$(1-\mu_i)/(1+\lambda_i)=\rho_i$, power homogeneity gives
\[
 \overline\Phi^{\theta_i}(z,1,t)
 =\widehat\Phi^{\theta_i}(z,\rho_i,t)
 =\rho_i^\gamma\widehat\Phi^{\theta_i}(z/\rho_i,1,t),
 \qquad z>0.
\]
Applying \eqref{eq:cashsqueeze} at $z/\rho_i$ with $\rho_i\theta_i=1$
and using homogeneity at $\widehat y=0$ yields, for both
$\gamma\in(0,1)$ and $\gamma<0$,
\[
 (z+\rho_i)^\gamma\widehat\Phi^{\theta_i}(1,0,t)
 \le\overline\Phi^{\theta_i}(z,1,t)
 \le(z+1)^\gamma\widehat\Phi^{\theta_i}(1,0,t).
\]
Applying the strictly increasing map $q\mapsto\gamma^{-1}\log(\gamma q)$
and subtracting $\log(z+1)$ gives
\[
 \log\frac{z+\rho_i}{z+1}
 +\frac1\gamma\log\bigl(\gamma\widehat\Phi^{\theta_i}(1,0,t)\bigr)
 \le C_{b,i}(t)
 \le\frac1\gamma\log\bigl(\gamma\widehat\Phi^{\theta_i}(1,0,t)\bigr).
\]
Letting $z\to\infty$ identifies
$C_{b,i}(t)=\gamma^{-1}\log\bigl(\gamma\widehat\Phi^{\theta_i}(1,0,t)\bigr)$.
Since $\theta_1<\theta_2<\theta_c(\tau)$ and $a=(1-R)/R\ne0$,
Theorem~\ref{thm:plateau} gives
\[
 \widehat\Phi^{\theta_1}(1,0,t)>\widehat\Phi^{\theta_2}(1,0,t)
 \implies C_{b,1}(t)>C_{b,2}(t)
 \implies
 \begin{cases}
  \kappa_b(t;\theta_1)>\kappa_b(t;\theta_2) & (R>1,\ a<0),\\
  \kappa_b(t;\theta_1)<\kappa_b(t;\theta_2) & (0<R<1,\ a>0),
 \end{cases}
\]
which completes the proof.
\end{proof}

\subsection{A sell plateau with a finite buy boundary}

Theorem~\ref{thm:plateau} identifies $\theta_c=e^{m\tau}$ as the exact
cutoff beyond which the option to purchase stock loses value for an
all-cash investor and across the entire state space. Under leverage
($\pi_M>1$, equivalently $d=m-R\sigma^2>0$), however, an investor already
in debt ($x\le0$) stops caring about the spread ratio strictly earlier.
Two economic forces drive this separation. First, unlike an all-cash
investor whose marginal stock purchase carries no first-order portfolio
variance, a leveraged investor already bears full stock exposure; the
resulting volatility risk penalty $R\sigma^2$ lowers the effective
hurdle rate from $m$ to $d=m-R\sigma^2$, ensuring that once
$\theta\ge e^{d\tau}$ buying stock is strictly suboptimal throughout
the negative-cash region $z<0$. Second, with no purchases in $z\le0$,
debt interest ($rX_s\le0$) and positive consumption ($-c_s<0$) pull the
cash balance further negative away from the sell boundary, while
deleveraging sales occur strictly inside the leveraged region
($\widehat x_s\le-d/m<0$). At the pure-stock boundary $z=0$, diffusion
in $z$ vanishes ($A(0)=0$) and positive consumption creates an inward
drift into debt ($B>0$), dynamically sealing off nonpositive cash
states from the positive-cash buy region. As Theorem~\ref{thm:separation}
shows, the bid-normalized value on $x\le0$ and the bid-adjusted sell
boundary therefore freeze at $\theta\ge e^{d\tau}$, even while
cash-rich investors continue to buy stock on $[e^{d\tau},\theta_c)$.

\begin{theorem}[Separation under leverage]
\label{thm:separation}
Let $R>0$, $t\in[0,T)$, $\tau=T-t>0$, $m=\alpha-r$, and suppose
$d=m-R\sigma^2>0$. If $\theta\ge e^{d\tau}$, then
\begin{align}
 \widehat\Phi^\theta(x,\widehat y,t)
   &=\widehat\Phi^{\rm np}(x,\widehat y,t)
      \qquad(-\widehat y<x\le0),\label{eq:negative-cash}\\
 \widehat x_s(t;\theta)&=\widehat x_s^{\rm np}(t).
 \label{eq:partial-freeze}
\end{align}
In particular, for $e^{d\tau}\le\theta<\theta_c=e^{m\tau}$, the
bid-adjusted sell boundary and its consumption propensity are constant,
the buy boundary is finite, and the all-cash value decreases strictly
with $\theta$.
\end{theorem}

\paragraph{Proof sketch.}
Compare $\theta_1=\theta$ against any $\theta_2>\max(\theta,\theta_c)$
in bid units over remaining time $s\in[0,\tau]$, relying on a local weak
comparison principle on bounded intervals away from $z=0$
(Lemma~\ref{lem:local-comp} in Appendix~\ref{app:freeze}). First, an
explicit lower barrier $H(z,s)=(z+e^{ds})^{-1}$ paired with a
logarithmic penalty near $z=0$ gives $q_i(z,s)\ge(z+e^{ds})^{-1}>(z+\theta_i)^{-1}$
on $(-1,0)\times(0,\tau)$, ruling out buy contact throughout the
negative-cash half-domain. Second, subtracting the two level PDEs on
$(-1,0)$ yields a linear parabolic inequality for $h=w_1-w_2\ge0$ whose
drift $B$ is strictly positive near $z=0$ because of positive
consumption; a singular barrier $-\log(-z)-Kz+Ls$ rules out any positive
interior maximum and forces $h\equiv0$ on $(-1,0]$, identifying both the
value on $-\widehat y<x\le0$ and the sell contact set with the
no-purchase problem. The complete proof is given in
Appendix~\ref{app:freeze}.

\citet[Theorem~2]{QianLi2026} establish separation for logarithmic
utility under a stationary high-cost condition with $\beta\le1$, and for
$0<\gamma<1$ the sign bound in Step~1 also follows from the
no-consumption crossing time and consumption comparison of
\citet[Proposition~4.1 and Theorem~4.3]{DaiJiangLiYi2009}. When $d>0$,
the horizon-dependent condition $\theta\ge e^{d\tau}$ suffices for
separation under both power and logarithmic utility for every $\beta>0$.
At $d=0$, \eqref{eq:sign-xs} gives $x_s\equiv0$.

\subsection{Divergence of the buy boundary at the cutoff}

Theorem~\ref{thm:separation} shows that under leverage the sell
boundary is already invariant on $[e^{d\tau},\theta_c)$, whereas
\eqref{eq:last-buy} guarantees that the buy boundary remains finite
throughout this interval. How rapidly does a cash-rich investor's buy
trigger retreat as $\theta$ approaches $\theta_c$ from below? As the
spread approaches the entry breakeven $\theta_c$, the remaining net
expected return over $\tau$ shrinks proportionally to $\theta_c-\theta$.
Because buying stock still delivers a positive first-order gain only
when the existing risky share is small enough that marginal portfolio
variance does not outweigh this dwindling net return, the ask-valued
buy trigger $\pi_b^{\rm ask}$ must collapse linearly in
$\theta_c-\theta$, meaning that $1+\overline x_b$ diverges on the order
of $(\theta_c-\theta)^{-1}$. We prove this sharp two-sided rate by
constructing upper and lower barriers for the reduced marginal value on
$z\ge1$.

\begin{theorem}[Rate of divergence at a fixed date]
\label{thm:rate}
Fix $R>0$ and $t\in[0,T)$, and set $\tau=T-t>0$, $m=\alpha-r$, and
$\theta_c=e^{m\tau}$. There exist constants $0<c<C<\infty$, independent
of $\theta$ sufficiently close to $\theta_c$ from below, such that
\begin{equation}
 \frac{c}{\theta_c-\theta}\le 1+\overline x_b(t;\theta)
                 \le\frac{C}{\theta_c-\theta}.
 \label{eq:buyrate}
\end{equation}
Equivalently, the ask-valued buy trigger $\pi_b^{\rm ask}(t;\theta)$
vanishes at a rate proportional to $\theta_c-\theta$.
\end{theorem}

\paragraph{Proof sketch.}
Working in bid units on the positive-cash tail $z\ge1$ with shifted
coordinate $\xi=1+z\ge2$ and frozen consumption multiplier, we apply
Lemma~\ref{lem:local-comp} on expanding intervals to explicit lower and
upper barriers built around $h_j(\xi)=(\xi-1+j)^{-1}$. For the lower
bound on $1+\widehat x_b$, a subsolution
$h_{e^{ms}}+k_0 s\xi^{-3}-M e^{Bs}\xi^{-4}$ lies strictly above the
buy obstacle $h_\theta$ at $s=\tau$ and
$\xi=k_0\tau/(2(\theta_c-\theta))$ for $\theta$ sufficiently close to
$\theta_c$. For
the upper bound, we first propagate an $O(\xi^{-3})$ supersolution from
$s=0$ to the cutoff time $s_0=\log\theta/m$, and then attach a compactly
supported quadratic-positive-part barrier
$h_\theta+e^{B_1(s-s_0)}[(\sqrt{H_0}-k_1(s-s_0)\xi)^+]^2\xi^{-3}$ on
$[s_0,\tau]$ that collapses onto $h_\theta$ for
$\xi\ge C'(\tau-s_0)^{-1}=O((\theta_c-\theta)^{-1})$; converting back
to ask units gives \eqref{eq:buyrate}. The complete proof is given in
Appendix~\ref{app:freeze}.

\begin{corollary}[The buy boundary moves while the sell boundary stays fixed]
\label{cor:move}
Let $R>0$, $t\in[0,T)$, $\tau=T-t>0$, $m=\alpha-r$, $\theta_c=e^{m\tau}$,
and suppose $d=m-R\sigma^2>0$. For each $\theta_1\in[e^{d\tau},\theta_c)$
and each $K>0$, there exists $\theta_2\in(\theta_1,\theta_c)$ such that
\[
 \widehat x_s(t;\theta_2)=\widehat x_s(t;\theta_1),
 \qquad
 \overline x_b(t;\theta_1)+K<\overline x_b(t;\theta_2)<\infty.
\]
At both spread ratios, the marginal propensity to consume is identical
on the sell side and, for $R\ne1$, strictly different on the buy side.
\end{corollary}
\begin{proof}
For every $\theta_2\in(\theta_1,\theta_c)$, Theorem~\ref{thm:separation}
gives $\widehat x_s(t;\theta_2)=\widehat x_s^{\rm np}(t)=\widehat x_s(t;\theta_1)$,
while \eqref{eq:last-buy} and Theorem~\ref{thm:rate} give
\[
 \overline x_b(t;\theta_2)<\infty \quad (\theta_2<\theta_c),
 \qquad
 \lim_{\theta_2\uparrow\theta_c}\overline x_b(t;\theta_2)=+\infty.
\]
Choosing $\theta_2\in(\theta_1,\theta_c)$ sufficiently close to
$\theta_c$ therefore yields
$\overline x_b(t;\theta_1)+K<\overline x_b(t;\theta_2)<\infty$.
Because $d>0$ implies $\widehat x_s^{\rm np}(t)<0$ by \eqref{eq:sign-xs},
the common sell region lies inside $\{-\widehat y<x\le0\}$, where
Theorem~\ref{thm:separation} gives $\widehat\Phi^{\theta_1}=\widehat\Phi^{\theta_2}$
and hence $\kappa_s(t;\theta_1)=\kappa_s(t;\theta_2)$; on the buy side,
Corollary~\ref{cor:buystrict} gives
$\kappa_b(t;\theta_1)\ne\kappa_b(t;\theta_2)$ for $R\ne1$.
\end{proof}

Viewed across remaining horizons $\tau=T-t$ for fixed spread ratios
$1<\theta_1<\theta_2$, the last-buy formula \eqref{eq:last-buy} implies
that both buy boundaries are infinite on $0<\tau\le\log\theta_1/m$,
whereas on $\log\theta_1/m<\tau\le\log\theta_2/m$ the lower-cost buy
boundary $\overline x_b(t;\theta_1)$ is already finite while
$\overline x_b(t;\theta_2)=+\infty$.

\subsection{Raw boundaries and the choice of marking unit}

The two plateau regimes of Theorems~\ref{thm:plateau} and~\ref{thm:separation}
also sharpen the distinction between economic rebalancing triggers and
nominal cash-to-stock ratios introduced in Section~7.4. Whenever the
bid-adjusted sell boundary is frozen at $\widehat x_s^{\rm np}(t)$, any
movement in the raw sell boundary $x_s=(1-\mu)\widehat x_s^{\rm np}$
comes solely from the bid-valuation factor $1-\mu$, producing opposite
nominal shifts in unleveraged and leveraged markets.

\begin{corollary}[Terminal-layer phase diagram for the raw sell boundary]
\label{cor:terminal-raw-phase}
Fix $R>0$, $t\in[0,T)$, and $\tau=T-t>0$, and let two cost pairs
$(\lambda_i,\mu_i)$ ($i=1,2$) satisfy
$\theta_i=(1+\lambda_i)/(1-\mu_i)\ge\theta_c(\tau)$.  Then
\begin{equation}
 x_s(t;\lambda_i,\mu_i)=(1-\mu_i)\widehat x_s^{\mathrm{np}}(t),
 \qquad x_b(t;\lambda_i,\mu_i)=+\infty.
 \label{eq:terminal-raw-scaling}
\end{equation}
Consequently:
\begin{enumerate}
\item holding $\mu$ fixed, any change of $\lambda$ within the common no-buy
layer leaves the raw sell boundary stationary;
\item holding $\lambda$ fixed and taking $\mu_2>\mu_1$,
\begin{equation}
 x_s(t;\lambda,\mu_2)-x_s(t;\lambda,\mu_1)
 =-(\mu_2-\mu_1)\widehat x_s^{\mathrm{np}}(t).
 \label{eq:terminal-raw-difference}
\end{equation}
\end{enumerate}
Moreover,
\begin{equation}
 \operatorname{sgn}\widehat x_s^{\mathrm{np}}(t)
 =\operatorname{sgn}\!\bigl(R\sigma^2-(\alpha-r)\bigr).
 \label{eq:terminal-plateau-sign}
\end{equation}
Thus a higher sale cost rate moves the raw sell boundary outward when
the frictionless position is unleveraged, leaves it fixed in the
all-stock knife-edge case, and moves it inward when the frictionless
position is leveraged. In every case, the bid-adjusted sell boundary
and bid-valued risky-share trigger remain unchanged.
\end{corollary}

\begin{proof}
Combining \eqref{eq:bid-boundaries}, \eqref{eq:last-buy}, and
Theorem~\ref{thm:plateau} gives \eqref{eq:terminal-raw-scaling}, and subtracting the two values at
$\mu_1,\mu_2$ yields \eqref{eq:terminal-raw-difference}. Since
$1-\mu_i>0$, the sign identity \eqref{eq:terminal-plateau-sign} follows
directly from \eqref{eq:sign-xs}, and
\[
 \pi_M=\frac{\alpha-r}{R\sigma^2}\lesseqgtr 1
 \iff R\sigma^2-(\alpha-r)\gtreqless 0
\]
gives the three leverage regimes.
\end{proof}

\paragraph{Example.}
Take $\alpha=0.10$, $r=0.02$, $\sigma=0.20$, $\beta=0.03$, $R=0.5$, and
$\tau=0.25$, so $m=\alpha-r=0.08$, $d=m-R\sigma^2=0.06$,
$x_M^{(R)}=-0.75$, $d\tau=0.015$, and $m\tau=0.020$.
\begin{enumerate}
\item[(a)] \emph{Common no-buy layer.} With $\lambda=0.02$,
$\mu_1=0.01$, and $\mu_2=0.05$, both spread ratios exceed
$\theta_c(\tau)=e^{0.020}$. By \eqref{eq:Merton-sandwich} and
Corollary~\ref{cor:terminal-raw-phase}, the bid-adjusted sell boundary
is unchanged while the raw sell boundary shifts inward by
\[
 x_s(t;0.02,0.05)-x_s(t;0.02,0.01)
 =-0.04\,\widehat x_s^{\rm np}(t)\ge0.03.
\]
\item[(b)] \emph{Leverage separation plateau with finite buy boundaries.}
Keep the same market parameters and set $\lambda=0$ and
$\mu_i=1-\exp(-\eta_i)$ with $\eta_1=0.016$ and $\eta_2=0.019$ (so
$\theta_i=e^{\eta_i}$). Since $d\tau=0.015<\eta_1<\eta_2<m\tau=0.020$,
both buy boundaries are finite, yet Theorem~\ref{thm:separation} gives
the same sell-side plateau and a raw increase of at least
$0.75(\mu_2-\mu_1)>0$.
\end{enumerate}
In both regimes the factor $1-\mu$ accounts for the entire change in
the raw sell boundary: what appears as an inward shift of $x_s$ in
nominal units is purely the collateral haircut imposed on leveraged
equity by a higher sale cost rate.

Having established the qualitative boundary orderings, consumption and
welfare effects, and saturation thresholds analytically, we now turn to
numerical computations to quantify their economic magnitudes and assess
the two complementary boundary directions across a broad parameter
space.

\section{Numerical magnitude and robustness}
\label{sec:numerics}

Our theoretical analysis leaves two practical questions for portfolio
management. First, how large are the shifts in the bid-valued sell
trigger and ask-valued buy trigger in standard risky-share units, and
how stark is the finite-horizon asymmetry between buy-side retreat and
sell-side stability predicted by Section~\ref{sec:freeze}? Second,
across realistic and extreme parameter configurations, do the two
complementary boundary directions not globally signed by
Theorem~\ref{thm:main} (the sell boundary for $R<1$ and the buy
boundary for $R>1$) exhibit any economically meaningful violation of
monotonicity? Section~9.1 describes our constraint-preserving numerical
scheme, Sections~9.2--9.3 examine benchmark trigger paths and fixed-horizon
economic magnitudes, and Section~9.4 reports randomized screens of the
complementary directions.

\subsection{Constraint-preserving numerical method}

Throughout this section, let $\tau=T-t\in[0,T]$ denote time to maturity,
let $\xi=\log(1+z)$ denote the log-shifted bid spatial coordinate
(written $s$ in the ancillary code), and recall $G(\tau)=g(T-\tau)$ from
Lemma~\ref{lem:bounds} and the bid-normalized reduced value
$\widehat w(z,t;\theta)$ from \eqref{eq:w-transform}. For $\gamma\ne0$,
define the recentered function
\begin{equation}
 J_\gamma(\xi,\tau)=
 \widehat w(e^\xi-1,T-\tau;\theta)-\xi-\frac{\log G(\tau)}{\gamma},
 \label{eq:J-transform}
\end{equation}
and put $J_0(\xi,\tau)=\widehat w(e^\xi-1,T-\tau;\theta)-\xi$ for
logarithmic utility ($\gamma=0$). Since
$\partial_\xi J(\xi,\tau)=e^\xi\widehat v(e^\xi-1,T-\tau;\theta)-1$ for
either $J\in\{J_\gamma,J_0\}$, substituting the bid-normalized gradient
constraints $(e^\xi-1+\theta)^{-1}\le\widehat v\le e^{-\xi}$ from
\eqref{eq:bid-obstacles} yields
\begin{equation}
 -\frac{\theta-1}{e^\xi+\theta-1}\le \partial_\xi J(\xi,\tau)\le0.
 \label{eq:J-gradient}
\end{equation}
This form permits an exact discrete intervention step. Put
\[
 \psi_\theta(\xi):=\xi-\log(e^\xi+\theta-1).
\]
In bid units from $(e^\xi-1,1)$, selling stock to reach $\tilde\xi\ge\xi$
at constant bid liquidation wealth $e^\xi$ rescales stock holdings by
$e^{\xi-\tilde\xi}$, whereas buying stock to reach $\tilde\xi\le\xi$ at
constant ask-marked wealth $e^\xi+\theta-1$ rescales stock holdings by
$(e^\xi+\theta-1)/(e^{\tilde\xi}+\theta-1)$. By homogeneity, if $J^c$
is the recentered value after one continuation step, the value after
allowing an instantaneous trade is
\begin{equation}
 (\mathcal M_\theta J^c)(\xi)=
 \max\left\{
   \sup_{\tilde\xi\ge\xi}J^c(\tilde\xi),
   \sup_{\tilde\xi\le\xi}\{J^c(\tilde\xi)+\psi_\theta(\tilde\xi)\}-\psi_\theta(\xi)
 \right\}.
 \label{eq:intervention-operator}
\end{equation}
Because $\psi_\theta'(\xi)=(\theta-1)/(e^\xi+\theta-1)$, the two
running maxima enforce both inequalities in \eqref{eq:J-gradient}
exactly without a penalty parameter. Between intervention steps, we
discretize the spatially variable linear convection--diffusion operator
by backward Euler with centered diffusion and sign-adapted upwinding,
yielding an M-matrix, while treating the remaining nonlinear Hamiltonian
explicitly with a local Lax--Friedrichs flux. Prefix and suffix running
maxima evaluate $\mathcal M_\theta$ in linear time, and local quadratic
interpolation around each pre-intervention peak locates the free
boundaries at subgrid accuracy.

The benchmark grid uses $\xi\in[-4.8,4.8]$ with 601 spatial nodes and
4,800 time steps, applying a bank-only boundary approximation at the
right truncation point during the continuation substep. Buy candidates
with bid coordinate $\xi\ge4.45$ are treated as unresolved and coded as
infinite, so first finite buy detection on the truncated domain can lag
the analytical cutoff slightly. At $\theta=1.05$ and $\tau=1.5$,
coarsening the grid to 301 nodes and 2,400 time steps changes the
adjusted sell and buy boundaries by at most $0.0069$ and $0.0142$ across
the three benchmark risk aversions, and the maximum interior discrete
complementarity residual after splitting on the fine grid is
$1.2\times10^{-3}$. Supplementary Tables~S1--S3 report the boundary
estimates, discrete diagnostics, and grid-resolution checks,
respectively.

\subsection{Trading-trigger paths and terminal attachment}

\begin{figure}[ht]
\centering
\includegraphics[width=\textwidth]{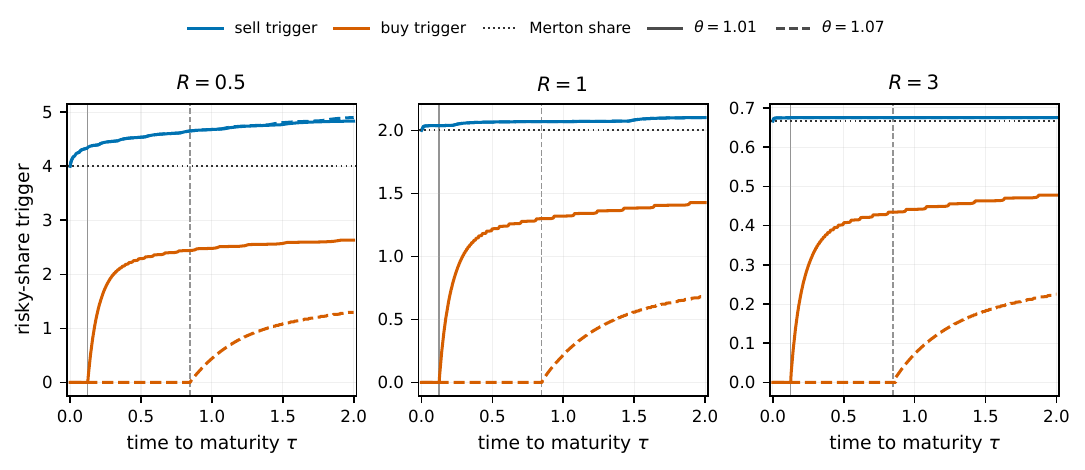}
\caption{Full-horizon adjusted boundary geometry in risky-share coordinates
under the benchmark parameters \eqref{eq:numerical-parameters}
($\alpha=0.10$, $r=0.02$, $\sigma=0.20$, $\beta=0.03$, $T=2$).
Blue curves are bid-valued sell triggers $\pi_s^{\rm bid}$ and orange curves
are ask-valued buy triggers $\pi_b^{\rm ask}$; solid and dashed curves
correspond to $\theta=1.01$ and $1.07$. The dotted horizontal lines are the
Merton shares $\pi_M$. The gray vertical lines mark the exact last-buy times
$\tau_0(\theta)$ for the corresponding line styles.}
\label{fig:full-horizon}
\end{figure}

We begin by tracing the full-horizon evolution of the bid-valued sell
trigger and ask-valued buy trigger to visualize how the no-trade
region responds to the spread ratio and closes on the buy side as
maturity approaches. We set
\begin{equation}
 \alpha=0.10,\qquad r=0.02,\qquad \sigma=0.20,\qquad
 \beta=0.03,\qquad T=2,                         \label{eq:numerical-parameters}
\end{equation}
and first compare $R\in\{0.5,1,3\}$ at $\theta=1.01$ and $1.07$ across
the entire horizon in the risky-share coordinates of
\eqref{eq:trigger-shares} (Figure~\ref{fig:full-horizon}). In each panel,
the horizontal dotted line marks the frictionless Merton share
$\pi_M=(\alpha-r)/(R\sigma^2)$, which lies strictly between the buy and
sell triggers whenever buying is active, and the two vertical lines mark
the exact last-buy cutoffs $\tau_0(\theta)=\log\theta/(\alpha-r)$. For
remaining horizons $\tau\le\tau_0(\theta)$, the buy boundary is
$+\infty$ and therefore appears as a zero risky-share trigger. Across the
two spread ratios, the sell curves for $R\ge1$ and the buy curves for
$R\le1$ obey the global monotonicity of Theorem~\ref{thm:main}.

\begin{figure}[ht]
\centering
\includegraphics[width=0.88\textwidth]{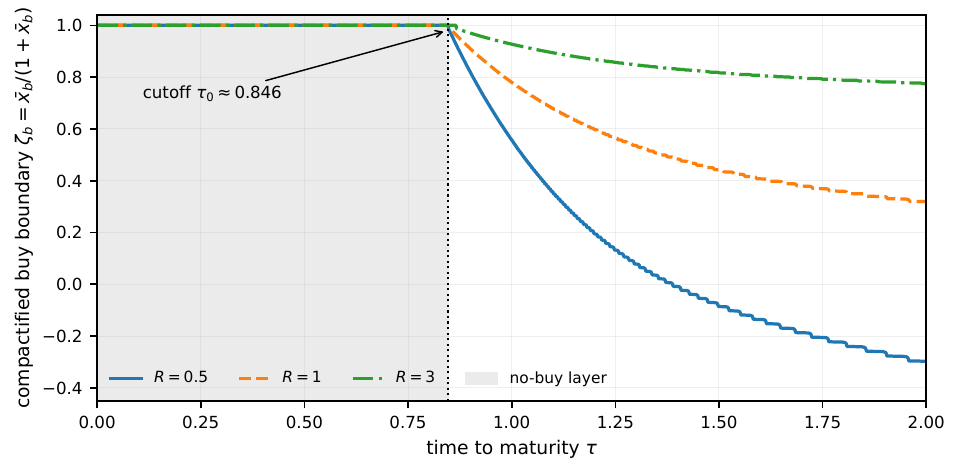}
\caption{Compactified ask-adjusted buy boundary
$\zeta_b=\overline x_b/(1+\overline x_b)$ for $\theta=1.07$ under the
benchmark parameters \eqref{eq:numerical-parameters} ($\alpha=0.10$,
$r=0.02$, $\sigma=0.20$, $\beta=0.03$, $T=2$). The shaded region is the
common no-buy layer and the dotted line is the exact cutoff
$\tau_0=\log(1.07)/(\alpha-r)$. The value $\zeta_b=1$ represents
$\overline x_b=+\infty$ or an unresolved finite estimate.}
\label{fig:buy-endpoint}
\end{figure}

To visualize how the buy boundary attaches to infinity at the cutoff,
define the compactified ask-adjusted buy boundary
$\zeta_b(\tau;\theta):=\overline x_b(T-\tau;\theta)/(1+\overline x_b(T-\tau;\theta))
=1-\pi_b^{\rm ask}(T-\tau;\theta)\in[0,1]$, with $\zeta_b=1$ representing
$\overline x_b=+\infty$ (the no-buy layer). Figure~\ref{fig:buy-endpoint}
tracks $\zeta_b$ across the remaining horizon $\tau$ at $\theta=1.07$,
where the analytical cutoff is $\tau_0\simeq0.84573$ years. On the
truncated grid, finite buy estimates first enter the resolved domain at
$\tau=0.84750$, $0.85125$, and $0.86625$ years for $R=0.5,1,3$,
respectively, reflecting the steeper near-cutoff divergence at higher
risk aversion; Theorem~\ref{thm:rate} establishes the complementary
$(\theta_c-\theta)^{-1}$ divergence rate when $\tau$ is fixed and
$\theta\uparrow\theta_c$.

Comparing the fine-grid trigger paths against interpolated coarse-grid
paths across the full horizon yields a maximum sell-share difference of
$0.0412$ and, outside $0.06$-year neighborhoods of the respective
last-buy cutoffs, a maximum buy-share difference of $0.0393$
(Supplementary Tables~S4 and~S5).

\subsection{Economic magnitude at a fixed horizon}

While Figures~\ref{fig:full-horizon} and~\ref{fig:buy-endpoint} track
the boundaries over time at two fixed spread ratios, portfolio managers
and empirical liquidity studies typically ask how strongly trading
triggers respond as the spread widens at a fixed investment horizon. We
next fix $\tau=1.5$ and evaluate
$\theta\in\{1.01,1.02,1.035,1.05,1.07\}$. Table~\ref{tab:numerics}
reports the endpoints of this spread-ratio range in the risky-share
coordinates of \eqref{eq:trigger-shares}. The Merton shares are $4$,
$2$, and $2/3$, so the experiment spans both leveraged ($R=0.5,1$) and
unleveraged ($R=3$) policies.

\begin{table}[htbp]
\centering
\caption{Computed risky-share trading triggers at time to maturity
$\tau=1.5$ under the benchmark parameters \eqref{eq:numerical-parameters}
($\alpha=0.10$, $r=0.02$, $\sigma=0.20$, $\beta=0.03$, $T=2$). Sell shares
value stock at the bid and buy shares value it at the ask.}
\label{tab:numerics}
\begin{tabular}{@{}crrrrr@{}}
\toprule
$R$ & $\pi_M$ &
\multicolumn{2}{c}{$\pi_s^{\rm bid}$} &
\multicolumn{2}{c}{$\pi_b^{\rm ask}$}\\
\cmidrule(lr){3-4}\cmidrule(lr){5-6}
& & $\theta=1.01$ & $\theta=1.07$ & $\theta=1.01$ & $\theta=1.07$\\
\midrule
$0.5$ & $4.000$ & $4.772$ & $4.805$ & $2.571$ & $1.086$\\
$1.0$ & $2.000$ & $2.083$ & $2.083$ & $1.383$ & $0.557$\\
$3.0$ & $0.667$ & $0.676$ & $0.676$ & $0.463$ & $0.183$\\
\bottomrule
\end{tabular}
\end{table}

\begin{figure}[ht]
\centering
\includegraphics[width=\textwidth]{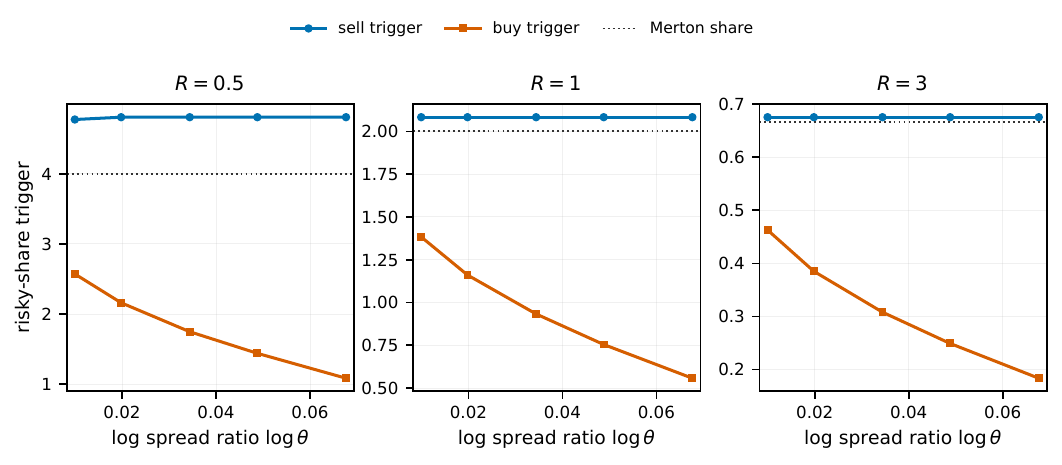}
\caption{Bid-valued sell trigger $\pi_s^{\rm bid}$ and ask-valued buy
trigger $\pi_b^{\rm ask}$ against the log spread ratio $\log\theta$ at
$\tau=1.5$ under the benchmark parameters \eqref{eq:numerical-parameters}
($\alpha=0.10$, $r=0.02$, $\sigma=0.20$, $\beta=0.03$, $T=2$). The dotted
line is the frictionless Merton share $\pi_M$.}
\label{fig:crra-spread}
\end{figure}

Figure~\ref{fig:crra-spread} plots the full five-point spread-ratio responses
whose endpoints appear in Table~\ref{tab:numerics}; the underlying benchmark
values are reported in Supplementary Table~S1.

In this calibration, the economic adjustment is overwhelmingly
concentrated on the buy side. Raising $\theta$ from $1.01$ to $1.07$
lowers the ask-valued buy share $\pi_b^{\rm ask}$ by $57.8\%$,
$59.7\%$, and $60.4\%$ for $R=0.5$, $1$, and $3$, respectively. By
contrast, the bid-valued sell share $\pi_s^{\rm bid}$ rises by only
$0.7\%$ for $R=0.5$ and changes by less than the reported precision for
$R=1$ and $R=3$. The analytical results of Section~\ref{sec:freeze}
explain this stark asymmetry directly. At $\tau=1.5$ with
$m=\alpha-r=0.08$, the last-buy cutoff is
$\theta_c=e^{0.12}\approx1.1275$, so a $7\%$ round-trip spread already
absorbs more than half of the cumulative log excess return available to
amortize new stock purchases before liquidation, triggering the steep
buy-side compression of Theorem~\ref{thm:rate}. On the sell side,
however, trading is governed by risk control above $\pi_M$ rather than
entry amortization. In fact, for the leveraged logarithmic investor
($R=1$, $d=0.04$), Theorem~\ref{thm:separation}'s separation threshold
is $e^{d\tau}=e^{0.06}\approx1.0618<1.07$, so $\pi_s^{\rm bid}$ has
already entered its exact sell plateau before $\theta$ reaches $1.07$,
whereas for $R=0.5$ ($d=0.06$, $e^{d\tau}=e^{0.09}\approx1.0942>1.07$)
the sell trigger still exhibits a small positive shift. Thus, over
moderate finite horizons, wider bid--ask spreads primarily deter equity
accumulation rather than delay deleveraging.

Numerical accuracy checks confirm that these qualitative and
quantitative patterns are well resolved. On finite observations, the
largest discrepancy from the Merton bounds in adjusted cash-to-stock
units is $1.24\times10^{-4}$. Comparing adjacent spread ratios at dates
with two finite estimates of the tested boundary, the largest sell-side
departure from weak monotonicity is $8.66\times10^{-11}$, and no
buy-side departure occurs. Across all fifteen calibrations, the largest
absolute gap between first finite detection and the analytical last-buy
time is $0.0205$ years. At each of the 298 dates in the common no-buy
layer, the bid-adjusted sell ratios for $\theta=1.01$ and $1.07$ differ
by less than $9\times10^{-12}$ for each of the three values of $R$
(Supplementary Table~S4).

\subsection{Numerical tests of the complementary orders}

In the benchmark calibration of Table~\ref{tab:numerics} and
Figure~\ref{fig:crra-spread}, both cost-adjusted boundaries move
monotonically outward across all three values of $R$, including the two
complementary directions not globally signed by Theorem~\ref{thm:main}.
To test whether reversals arise under more extreme risk aversions,
volatilities, discount rates, or spreads, we examine the sell
boundaries for $R<1$ and the buy boundaries for $R>1$ across 240 random
parameter draws with a fixed seed. We draw
$R\in\{0.10,0.25,0.50,0.75,0.90\}$ below one and
$R\in\{1.10,1.50,2,3,5,10\}$ above one, together with $r\in[0,0.08]$,
$m=\alpha-r\in[0.012,0.35]$ on a logarithmic scale, $\sigma\in[0.08,0.75]$,
$\beta\in[0,0.35]$, and $T\in[0.5,6]$. The lower spread ratio is fixed
at $1.01$, while the higher spread ratio is drawn uniformly on
$[1.06,1.45]$ when $R<1$ and on
$[1.011,\max(1.012,\min(1.16,e^{0.75mT}))]$ when $R>1$. For $R<1$, the
test statistic is the maximum increase in the bid-adjusted sell
boundary; for $R>1$, it is the maximum decrease in the ask-adjusted buy
boundary. The maximum is taken over dates $\tau\ge0.02T$ at which both
estimates of the tested boundary are finite, lie inside the truncation
margins, and satisfy the relevant one-sided Merton bound within
$10^{-10}$. This filter retains 168 draws with at least one eligible
date (Supplementary Table~S6):
\begin{itemize}
\item \emph{Buy side ($R>1$, 69 draws):} every buy statistic is
strictly negative, with a maximum of $-0.00281$.
\item \emph{Sell side ($R<1$, 99 draws):} 91 statistics are positive,
with a maximum of $7.84\times10^{-9}$. In nine cases the sell maximum
occurs in the common no-buy layer, and in the other 90 it occurs when
one buy boundary is finite and the other is infinite; 43 of the 99
horizons include dates with two finite buy boundaries.
\end{itemize}

To check whether any positive sell-side difference persists under grid
refinement, we set a threshold of $10^{-8}$ to re-evaluate up to three
largest cases on a finer mesh. Because every observed statistic falls
below $10^{-8}$, no draw requires refinement (Supplementary Table~S7).

\section{Conclusion}

This paper clarifies how proportional transaction costs shape
finite-horizon portfolio rebalancing, consumption, and investor welfare
under constant relative risk aversion. Once stock positions are valued
consistently at the bid price for sales and at the ask price for
purchases, all cost effects collapse to the round-trip spread ratio
$\theta=(1+\lambda)/(1-\mu)$. Intermediate consumption couples the
marginal rebalancing condition to continuation welfare, making unit
relative risk aversion ($R=1$, where the elasticity of intertemporal
substitution equals one) the dividing line for global comparative
statics. When $R>1$ ($\mathrm{EIS}<1$), the wealth effect dominates:
wider spreads lower consumption propensities on trading regions and
raise the bid-valued sell trigger weakly, while bid-unit proportional
welfare losses rise with initial cash holdings and peak at an all-cash
portfolio. When $0<R<1$ ($\mathrm{EIS}>1$), intertemporal substitution
dominates: wider spreads raise consumption propensities on trading
regions and lower the ask-valued buy trigger weakly, while ask-unit
proportional losses decline with the cash-to-stock ratio and fall most
heavily on equity-heavy portfolios. Both orderings hold simultaneously
at $R=1$.

A finite horizon further creates a sharp economic asymmetry between
stock entry and deleveraging. The value of an all-cash portfolio falls
strictly as $\theta$ rises to the last-buy cutoff
$\theta_c=e^{(\alpha-r)\tau}$, at and above which every initial
portfolio attains its no-purchase value in bid units. Under leverage
($\pi_M>1$), however, volatility risk lowers the relevant threshold for
indebted investors to $e^{d\tau}=e^{(\alpha-r-R\sigma^2)\tau}<\theta_c$,
and consumption-driven cash outflows decouple nonpositive cash states
from the positive-cash buy region. On $[e^{d\tau},\theta_c)$, the
bid-adjusted sell boundary is already frozen while cash-rich investors
continue to buy at a finite ask-adjusted trigger that diverges at rate
$(\theta_c-\theta)^{-1}$ as $\theta\uparrow\theta_c$. Consistent with
this theory, our benchmark calibrations show that wider spreads over
moderate horizons compress buy triggers dramatically while leaving sell
triggers nearly unchanged, and that apparent inward shifts of raw sell
boundaries under leverage stem from the collateral haircut $1-\mu$
rather than reduced economic risk tolerance.

Near logarithmic utility, the $L^1$ marginal-value defect on the
complementary side is bounded by $O(|1-R|\tau^3)$ uniformly across
spread ratios, and randomized numerical tests uncover no reversal
exceeding $10^{-8}$. Because each free boundary is determined by
tangential contact with its obstacle, however, an $L^1$ bound on the
marginal-value defect does not by itself control pointwise boundary
displacement. Two global monotonicity questions therefore remain open
for future analytical work: whether the bid-adjusted sell boundary is
nonincreasing in $\theta$ for $0<R<1$, and whether the ask-adjusted buy
boundary is nondecreasing in $\theta$ for $R>1$.

\clearpage
\appendix

\section{Proofs for Section~\ref{sec:main}}
\label{app:main}

Recall from Sections~\ref{sec:compare} and~\ref{sec:main} that
$s=T-t\in[0,T]$ denotes time to maturity, $\partial_s$ denotes
differentiation with respect to $s$, $A(z)=\frac12\sigma^2 z^2$,
$m=\alpha-r$, $d=m-R\sigma^2$, $a=(1-R)/R$, $p=1/R=1+a$,
$Q(q)=q^2+q_z$ (with $Q(q_i)\le0$ almost everywhere away from $z=0$ by
concavity), and $x^+=\max(x,0)$. Throughout this appendix,
$(w_i,q_i)$ denotes the time-reversed reduced value and reduced marginal
value under $\theta_i$ ($1<\theta_1<\theta_2$) in either bid or ask
units.

\subsection{Proof of Lemma~\ref{lem:kato}}

\begin{proof}[Proof of Lemma~\ref{lem:kato}]
Work first away from $z=0$. Choose a smooth convex function
$\varphi_\epsilon\in C^\infty(\mathbb R)$ satisfying
$\varphi_\epsilon(x)=0$ on $(-\infty,\epsilon]$,
$\varphi_\epsilon'(x)=1$ on $[2\epsilon,\infty)$, and
$0\le\varphi_\epsilon'\le1$. Setting $\varphi:=\varphi_\epsilon(h)$,
the local Sobolev chain rule (using local boundedness of $h_z$ away from
$z=0$ from one-dimensional parabolic Sobolev embedding for $j>3$;
\citealp[Chapter~II, Lemma~3.3]{LadyzenskajaSolonnikovUralceva1968})
yields, almost everywhere away from $z=0$,
\begin{align*}
 \partial_s\varphi-(A\varphi_z)_z+(b\varphi)_z+c_0\varphi
 &=\varphi_\epsilon'(h)\big[\partial_s h-(Ah_z)_z+(bh)_z+c_0 h\big]
   -A\varphi_\epsilon''(h)h_z^2\\
 &\quad+(b_z+c_0)\big(\varphi-h\varphi_\epsilon'(h)\big).
\end{align*}
Every term vanishes almost everywhere on $\{h\le\epsilon\}$. On
$\{h>\epsilon\}\subset\{h>0\}$, convexity ($\varphi_\epsilon''\ge0$),
$A\ge0$, $0\le\varphi_\epsilon'\le1$, and \eqref{eq:sub} give
\[
 \partial_s\varphi-(A\varphi_z)_z+(b\varphi)_z+c_0\varphi
 \le\mathbf 1_{\{h>0\}}f^++(b_z+c_0)\big(\varphi-h\varphi_\epsilon'(h)\big)
 \qquad\text{a.e. off }z=0
\]
(extending $\mathbf 1_{\{h>0\}}f^+$ by $0$ off $\{h>0\}$). Moreover,
using $0\le\varphi_\epsilon(x)\le\epsilon$ and
$0\le x\varphi_\epsilon'(x)\le2\epsilon$ on $(\epsilon,2\epsilon)$
gives
\[
 \varphi_\epsilon(x)-x\varphi_\epsilon'(x)
 \begin{cases}
  =0, & x\le\epsilon,\\
  \in[-2\epsilon,\epsilon], & \epsilon<x<2\epsilon,\\
  =\varphi_\epsilon(2\epsilon)-2\epsilon\in[-2\epsilon,0], & x\ge2\epsilon,
 \end{cases}
\]
so $|\varphi_\epsilon(x)-x\varphi_\epsilon'(x)|\le2\epsilon$ on
$\mathbb R$. Testing against any nonnegative
$\psi\in C_c^\infty((I\setminus\{0\})\times(0,T))$, integrating by parts
(twice on diffusion, once on time and drift), and letting
$\epsilon\downarrow0$ yields the distributional inequality away from
$z=0$:
\[
 \iint\bigl[-h^+\partial_{\tilde s}\psi
  -h^+\bigl((A\psi_z)_z+b\psi_z\bigr)+c_0 h^+\psi\bigr]\dd z\,\dd\tilde s
 \le\iint_{\{h>0\}}f^+\psi\,\dd z\,\dd\tilde s.
\]

To cross $z=0$, take any nonnegative $\psi\in C_c^\infty(I\times(0,T))$,
fix $0<\delta<|\ell|/2$ (so $[-2\delta,2\delta]\subset I$), and set
$\psi_\delta(z,\tilde s):=\psi(z,\tilde s)\chi(z/\delta)$,
where $\chi\in C^\infty(\mathbb R)$ satisfies $0\le\chi\le1$,
$\chi(y)=0$ for $|y|\le1$, and $\chi(y)=1$ for $|y|\ge2$. Since
$\operatorname{supp}\psi_\delta\subset(I\setminus\{0\})\times(0,T)$,
the distributional inequality above holds for $\psi_\delta$. Expanding
its spatial derivatives gives
\begin{align*}
 (A\partial_z\psi_\delta)_z
 &=(A\psi_z)_z\chi(z/\delta)
  +(2A\psi_z+A'\psi)\delta^{-1}\chi'(z/\delta)
  +A\psi\,\delta^{-2}\chi''(z/\delta),\\
 b\partial_z\psi_\delta
 &=b\psi_z\chi(z/\delta)+b\psi\,\delta^{-1}\chi'(z/\delta).
\end{align*}
On the transition strips $\{\delta\le|z|\le2\delta\}$, we have
$A(z)=O(\delta^2)$ and $A'(z)=O(\delta)$, so the diffusion cutoff error
satisfies
\begin{align*}
 &\left|\iint h^+\bigl[(2A\psi_z+A'\psi)\delta^{-1}\chi'(z/\delta)
  +A\psi\,\delta^{-2}\chi''(z/\delta)\bigr]\dd z\,\dd\tilde s\right|\\
 &\qquad\le C\int_0^T\!\int_{\delta\le|z|\le2\delta}\dd z\,\dd\tilde s
  =O(\delta)\xrightarrow{\delta\downarrow0}0.
\end{align*}
For the drift cutoff error, using
$\int_{\mathbb R}\delta^{-1}\chi'(z/\delta)\dd z=\chi(+\infty)-\chi(-\infty)=0$
and $\int_{\mathbb R}|\delta^{-1}\chi'(z/\delta)|\dd z=\|\chi'\|_{L^1}<\infty$,
subtracting $(bh^+\psi)(0,\tilde s)$ gives
\begin{align*}
 &\left|\iint (bh^+\psi)(z,\tilde s)\,\delta^{-1}\chi'(z/\delta)\,\dd z\,\dd\tilde s\right|\\
 &\qquad=\left|\iint\bigl[(bh^+\psi)(z,\tilde s)-(bh^+\psi)(0,\tilde s)\bigr]
   \delta^{-1}\chi'(z/\delta)\,\dd z\,\dd\tilde s\right|\\
 &\qquad\le\|\chi'\|_{L^1}\int_0^T\sup_{|z|\le2\delta}
   \bigl|(bh^+\psi)(z,\tilde s)-(bh^+\psi)(0,\tilde s)\bigr|\dd\tilde s
  \xrightarrow{\delta\downarrow0}0
\end{align*}
by uniform continuity of $bh^+\psi$ on compact subsets of
$I\times(0,T)$. Because $c_0 h^+$ and $\mathbf 1_{\{h>0\}}f^+$ are
locally integrable across $z=0$, dominated convergence lets
$\delta\downarrow0$ in all remaining terms, extending the distributional
inequality to every nonnegative $\psi\in C_c^\infty(I\times(0,T))$.

When $s=0$, \eqref{eq:kato} reduces to $0\le0$ because $h^+(\cdot,0)=0$.
Fix $0<s_1<s\le T$, and take $L$ sufficiently large that the large-$z$
bounds on $b$ and $h^+$ hold on $[L,2L]\times(0,T]$. Choose
$\chi_L\in C_c^\infty(I)$ with $0\le\chi_L\le1$, $\chi_L=1$ on
$[\ell+\delta_0,L]$, $\chi_L=0$ near $\ell$ and on $[2L,\infty)$, and
$|\chi_L^{(j)}|\le C L^{-j}$ on $[L,2L]$ ($j=1,2$). For $n>4/(s-s_1)$,
test with $\chi_L(z)\varrho_n(\tilde s)$, where
$\varrho_n\in C_c^\infty((s_1,s))\subset C_c^\infty((0,T))$ satisfies
$0\le\varrho_n\le1$, $\varrho_n\uparrow\mathbf 1_{(s_1,s)}$,
$\varrho_n=1$ on $[s_1+2/n,s-2/n]$, $\varrho_n'\ge0$ on
$[s_1+1/n,s_1+2/n]$, and $\varrho_n'\le0$ on $[s-2/n,s-1/n]$. Passing
to the limit as $n\to\infty$ via continuity of
$\tilde s\mapsto\int_I\chi_L(z)h^+(z,\tilde s)\dd z$ on $[0,T]$ (for
the time-derivative term), monotone convergence (for the source term),
and dominated convergence (for the $[L,2L]$ cutoff integral), and
dropping $c_0 h^+\ge0$ yields
\begin{align*}
 \int_I \chi_L(z)h^+(z,s)\dd z
 &\le \int_I \chi_L(z)h^+(z,s_1)\dd z
 +\int_{s_1}^s\!\int_{I\cap\{h(\cdot,\tilde s)>0\}}
       \chi_L(z) f^+(z,\tilde s)\dd z\,\dd\tilde s\\
 &\quad +\int_{s_1}^s\!\int_L^{2L}
       h^+(z,\tilde s)\big[(A\chi_L')'+b\chi_L'\big]\dd z\,\dd\tilde s.
\end{align*}
Sending $s_1\downarrow0$, continuity of $h^+$ up to $s=0$ with
$h^+(\cdot,0)=0$ kills the initial integral on $\operatorname{supp}\chi_L$,
monotone convergence passes the source integral to $[0,s]$, and
dominated convergence (via the uniform bound on $[L,2L]\times(0,T]$
below) passes the cutoff integral to $[0,s]$. On $[L,2L]$, the bounds
$A=O(L^2)$, $A'=O(L)$, $|b|\le C(1+z)=O(L)$,
$|\chi_L^{(j)}|\le CL^{-j}$ ($j=1,2$), and $h^+=O(L^{-2})$ uniformly in
$\tilde s\in(0,T]$ yield
\begin{align*}
 \bigl|(A\chi_L')'+b\chi_L'\bigr|
 &=\bigl|A\chi_L''+(A'+b)\chi_L'\bigr|\le C_1,\\
 \left|\int_0^s\!\int_L^{2L}
   h^+\bigl[(A\chi_L')'+b\chi_L'\bigr]\dd z\,\dd\tilde s\right|
 &\le C_2 s L^{-1}\xrightarrow{L\to\infty}0.
\end{align*}
Since $h^+=0$ on $(\ell,\ell+\delta_0]$ and $h^+(\cdot,s)\in L^1(I)$,
letting $L\to\infty$ gives \eqref{eq:kato} by dominated convergence when
the right side is finite, and automatically when it is $+\infty$.
\end{proof}

\subsection{Proof of Lemma~\ref{lem:bounds}}

\begin{proof}[Proof of Lemma~\ref{lem:bounds}]
Immediate liquidation from normalized initial state $(z,1)$ yields
initial cash $W_{t-}^{\rm fric}:=z+c_i$, establishing the bank lower
bound. For the upper bound, value normalized stock at the sale price
$c_i$ (so initial frictionless wealth is $W_{t-}^{\rm fric}=z+c_i$ and
stock trades settle at price $c_i$ in cash). Executing any admissible
transaction-cost policy in this frictionless market keeps the stock path
unchanged, while the cash surplus $X_u^{\rm fric}-X_u$ satisfies
\[
 \dd(X_u^{\rm fric}-X_u)=r(X_u^{\rm fric}-X_u)\dd u+\dd A_u^{\rm save},
 \qquad X_{t-}^{\rm fric}-X_{t-}=0,
\]
with $\dd A_u^{\rm save}:=(\theta_i-1)\dd\widehat L_u\ge0$ in bid units
and $\dd A_u^{\rm save}:=(1-\rho_i)\dd\overline L_u\ge0$ in ask units.
Hence $X_u^{\rm fric}\ge X_u$ and therefore $W_u^{\rm fric}\ge W_u\ge0$
on $[t,T]$ (preserving admissibility and terminal-wealth ordering), so
the frictionless Merton value from initial capital $z+c_i$ bounds the
transaction-cost value above.

For unit initial capital and remaining horizon $s$, the bank ($j=r$) and
frictionless Merton ($j=r+k$) power value functions equal
$D_s(j)^R/\gamma$ \citep{Merton1971}, where
\begin{equation}
 D_s(j):=\int_0^s e^{(\gamma j-\beta)\tilde s/R}\dd\tilde s
                    +e^{(\gamma j-\beta)s/R}
 \label{eq:Ds-def}
\end{equation}
(attained by holding risky fraction $0$ or $m/(R\sigma^2)$ and consuming
$1/D_{s-\tilde s}(j)$ of wealth at elapsed time $\tilde s$). Since
$(\gamma j-\beta)/R=a(j-\beta)-\beta$, $R/\gamma=1/a$, and
$(R-1)/\gamma=-1$, converting to certainty equivalents yields
\begin{align*}
 D_s(j)&=G(s)\int_{[0,s]} e^{a(j-\beta)\tilde s}\nu_s(\dd\tilde s),\\
 \left(\frac{D_s(j)^R}{G(s)}\right)^{1/\gamma}
 &=G(s)^{-1}\!\left(\int_{[0,s]} e^{a(j-\beta)\tilde s}\nu_s(\dd\tilde s)\right)^{1/a}
  =C_s(j)\qquad(R\ne1).
\end{align*}
For logarithmic utility ($R=1$, $a=0$), optimal consumption is
$1/G(s-\tilde s)$ of wealth at elapsed time $\tilde s$, and integrating
expected log wealth gives the geometric-mean limit
\[
 \log C_s(j)=-\log G(s)+(j-\beta)\int_{[0,s]}\tilde s\,\nu_s(\dd\tilde s).
\]
Using $0\le k\tilde s\le ks$ on $[0,s]$ (reversing both exponential
inequalities before taking the $1/a$ power when $a<0$) yields
\[
 1\le\frac{M_s}{l_s}=\frac{C_s(r+k)}{C_s(r)}\le e^{ks}
 \implies 0\le\log(M_s/l_s)\le ks.
\]

Because $z\mapsto E_i(z,s)$ is concave and $C^1$ on $(-c_i,\infty)$,
\[
 l_s(\tilde z+c_i)\le E_i(\tilde z,s)
 \le E_i(z,s)+\eta_i(z,s)(\tilde z-z)
 \qquad(\tilde z,z>-c_i).
\]
Passing to $\tilde z\downarrow-c_i$ (where $E_i(\tilde z,s)\to0$ by the
envelope bounds) and $\tilde z\to\infty$ yields
\begin{align*}
 \tilde z\downarrow-c_i:&\quad
  0\le E_i(z,s)-\eta_i(z,s)(z+c_i)
  \implies \eta_i(z,s)\le\frac{E_i(z,s)}{z+c_i}\le M_s,\\
 \tilde z\to\infty:&\quad
  \eta_i(z,s)\ge\liminf_{\tilde z\to\infty}
   \frac{l_s(\tilde z+c_i)-E_i(z,s)}{\tilde z-z}=l_s.
\end{align*}
Finally, since $l_s,M_s\to1$ as $s\downarrow0$, \eqref{eq:envelope}
implies
\[
 \eta_i(\cdot,s)\to1\ \text{uniformly},\qquad
 E_i(\cdot,s)\to z+c_i,\qquad
 q_i(z,s)=\frac{\eta_i(z,s)}{E_i(z,s)}\to\frac1{z+c_i}
\]
locally uniformly on $(-c_i,\infty)$ as $s\downarrow0$.
\end{proof}

\subsection{Proof of Theorem~\ref{thm:defect}}

\begin{proof}[Proof of Theorem~\ref{thm:defect}]
The obstacle argument in the proof of Theorem~\ref{thm:main} does not
depend on $\operatorname{sgn}\gamma$, so \eqref{eq:sub} holds with
$f=\mathfrak R$ in bid units and $f=-\mathfrak R$ in ask units. We
factor $|\mathfrak R|$ into a uniformly bounded prefactor times the
integrable curvature density $-Q(q_1)/q_1$, integrate via Tonelli's
theorem, and apply Lemma~\ref{lem:kato}.

Fix $\tilde s\in(0,s]$ and set
$\Delta(z,\tilde s):=w_1(z,\tilde s)-w_2(z,\tilde s)=\log(E_1/E_2)\ge0$.
On $\{h>0\}$, \eqref{eq:envelope} yields
\begin{align*}
 \text{bid}:&\quad \frac{E_1}{E_2}\le\frac{M_{\tilde s}}{l_{\tilde s}},\\
 \text{ask}\ (q_1>q_2):&\quad
  \frac{E_1}{E_2}=\frac{\eta_1}{\eta_2}\frac{q_2}{q_1}
  \le\frac{M_{\tilde s}}{l_{\tilde s}},
\end{align*}
so $0\le\Delta\le L_{\tilde s}$ and
\[
 \frac{l_{\tilde s}^2}{M_{\tilde s}}
 \le E_2 q_1=\eta_1 e^{-\Delta}\le\eta_1\le M_{\tilde s}
 \qquad\text{on }\{h>0\}.
\]
Using $e^{w_i}=G(\tilde s)^{1/\gamma}E_i$, $a/\gamma=1/R$, and $p=1+a$
gives $e^{-aw_i}q_1^{-p}=G(\tilde s)^{-1/R}(E_i q_1)^{-a}q_1^{-1}$,
whence almost everywhere off $z=0$,
\[
 |\mathfrak R|=
 G(\tilde s)^{-1/R}\bigl|\eta_1^{-a}-(E_2q_1)^{-a}\bigr|
 \frac{-Q(q_1)}{q_1}.
\]
Applying the mean-value theorem to $y\mapsto e^{-ay}$ between
$\log(E_2q_1)$ and $\log\eta_1$ (an interval of length
$\Delta\le L_{\tilde s}$ on which
$e^y\in[l_{\tilde s}^2/M_{\tilde s},M_{\tilde s}]$) gives, on $\{h>0\}$,
\[
 \bigl|\eta_1^{-a}-(E_2q_1)^{-a}\bigr|
 \le|a|\,L_{\tilde s}\max_{l_{\tilde s}^2/M_{\tilde s}\le x\le M_{\tilde s}}x^{-a}.
\]

For almost every $\tilde s\in(0,s]$, $\log\eta_1(\cdot,\tilde s)$ is
locally absolutely continuous on each side of $z=0$ by local Sobolev
regularity of $q_1$, and
\[
 -\partial_z\log\eta_1=-\partial_z(\log E_1+\log q_1)
 =-\left(q_1+\frac{q_{1z}}{q_1}\right)=\frac{-Q(q_1)}{q_1}\ge0
 \qquad\text{a.e. off }z=0.
\]
Writing $\ell$ for the left endpoint of $I$ ($\ell=-1$ in bid units and
$\ell=-\rho_2$ in ask units), concavity of $E_1$ gives
$\eta_1(-\delta,\tilde s)\ge\eta_1(\delta,\tilde s)$, so for every
$\ell<z_-<-\delta<0<\delta<z_+$,
\[
 \int_{[z_-,-\delta]\cup[\delta,z_+]}\frac{-Q(q_1(z,\tilde s))}{q_1(z,\tilde s)}\dd z
 =\log\frac{\eta_1(z_-,\tilde s)}{\eta_1(z_+,\tilde s)}
  -\log\frac{\eta_1(-\delta,\tilde s)}{\eta_1(\delta,\tilde s)}
 \le\log\frac{M_{\tilde s}}{l_{\tilde s}}=L_{\tilde s}.
\]
Monotone exhaustion ($z_-\downarrow\ell$, $\delta\downarrow0$,
$z_+\to\infty$) yields
$\int_{I\setminus\{0\}}(-Q(q_1)/q_1)\dd z\le L_{\tilde s}$. Because
$\mathbf 1_{\{h>0\}}f^+\ge0$ is jointly measurable on $I\times(0,s)$ and
$\{z=0\}$ has Lebesgue measure zero, Tonelli's theorem gives
\begin{align*}
 \int_0^s\!\int_{I\cap\{h(\cdot,\tilde s)>0\}} f^+(z,\tilde s)\dd z\,\dd\tilde s
 &\le |a|\int_0^s G(\tilde s)^{-1/R}L_{\tilde s}
  \Bigl(\max_{l_{\tilde s}^2/M_{\tilde s}\le x\le M_{\tilde s}} x^{-a}\Bigr)\\
 &\qquad\times\left(\int_{I\setminus\{0\}}
   \frac{-Q(q_1(z,\tilde s))}{q_1(z,\tilde s)}\dd z\right)\dd\tilde s\\
 &\le |a|\int_0^s G(\tilde s)^{-1/R}L_{\tilde s}^2
  \max_{l_{\tilde s}^2/M_{\tilde s}\le x\le M_{\tilde s}} x^{-a}\,\dd\tilde s.
\end{align*}
Since this bound holds for every $s\in(0,T]$ (in particular $s=T$),
$\mathbf 1_{\{h>0\}}f^+$ is integrable on $I\times(0,T)$ (hence locally
integrable across $z=0$), so Lemma~\ref{lem:kato} establishes
\eqref{eq:defect}.

Finally, on any compact $R$-interval in $(0,\infty)$ containing $1$, the
explicit formulas for $k=m^2/(2R\sigma^2)$, $G(\tilde s)$, $l_{\tilde s}$,
$M_{\tilde s}$ (including the geometric-mean limit at $R=1$) bound all
of them and their reciprocals uniformly on $[0,T]$. Since
$L_{\tilde s}\le k\tilde s$ and $|a|=|1-R|/R$,
\[
 |a|\int_0^s G(\tilde s)^{-1/R}L_{\tilde s}^2
  \max_{l_{\tilde s}^2/M_{\tilde s}\le x\le M_{\tilde s}} x^{-a}\,\dd\tilde s
 \le C'|1-R|\int_0^s \tilde s^2\dd\tilde s
 =C|1-R|s^3,
\]
while at $R=1$ the defect vanishes identically by Theorem~\ref{thm:main}.
\end{proof}

\section{Proofs for Section~\ref{sec:freeze}}
\label{app:freeze}

\subsection{Proof of Theorem~\ref{thm:plateau}}

\begin{proof}[Proof of Theorem~\ref{thm:plateau}]
The proof proceeds in four steps after establishing a uniform
integrability bound from the bid risk-neutral budget constraint. Step~1
identifies the all-cash value at $\theta\ge\theta_c$ via a
$\mathbb P$-supermartingale multiplier and shows strict dominance over
the bank value for $\theta<\theta_c$. Step~2 proves strict pairwise
decrease in $\theta$ on $(1,\theta_c]$ from an all-cash position.
Steps~3 and~4 then prove \eqref{eq:freezing-single-value} across the
entire bid solvency cone when $\theta\ge\theta_c$, first by eliminating
purchases backward on finite deterministic grids and then by passing to
general singular trading policies.

\emph{Preliminaries: bank benchmark and uniform integrability.}
Work in bid units throughout, using forward calendar time $s\in[t,T]$
as in \eqref{eq:bid-dynamics}. Let $\mathcal B_u(h)$ denote the
deterministic bank value from initial resources $h\ge0$ at date
$u\in[t,T]$. For $h>0$, define the bank-optimal consumption stream and
terminal bequest
\[
 c_{u+\tilde u}^0(h):=\frac{h\,e^{(r-\beta)\tilde u/R}}{D_{T-u}(r)}
 \quad(\tilde u\in[0,T-u]),\qquad
 W_T^0(h):=\frac{h\,e^{(r-\beta)(T-u)/R}}{D_{T-u}(r)}>0,
\]
where $D_{T-u}(r)$ is given by \eqref{eq:Ds-def} (reducing to $G(T-u)$
when $R=1$). These payments exhaust the discounted budget
$\int_0^{T-u}e^{-r\tilde u}c_{u+\tilde u}^0(h)\dd\tilde u+e^{-r(T-u)}W_T^0(h)=h$
and equate discounted marginal utilities per unit of initial capital, so
by concavity they are optimal, measurable in $h$, and yield the smooth,
strictly increasing, concave value
\[
 \mathcal B_u(h)=
 \begin{cases}
  \gamma^{-1}D_{T-u}(r)^R h^\gamma, & R\ne1,\\
  G(T-u)\log h+\mathrm{const}(T-u), & R=1.
 \end{cases}
\]

For any admissible plan $(\widehat L,\widehat M,c)$ with terminal bid
liquidation wealth $W_T:=X_T+\widehat Y_T$, define the realized
discounted payoff from $u\in[t,T]$, discounted payout, and cumulative
discounted purchases by
\begin{align*}
 \Psi_u&:=\int_u^T e^{-\beta(\tilde u-u)}U_R(c_{\tilde u})\dd\tilde u
          +e^{-\beta(T-u)}U_R(W_T),\\
 H_u&:=\int_u^T e^{-r(\tilde u-u)}c_{\tilde u}\dd\tilde u+e^{-r(T-u)}W_T,\qquad
 H:=H_t,\qquad
 P:=\int_{[t,T]}e^{-r(\tilde u-t)}\dd\widehat L_{\tilde u}.
\end{align*}
Because $(c|_{[u,T]},W_T)$ is feasible in the bank problem from initial
capital $H_u$, we have $\Psi_u\le\mathcal B_u(H_u)$ pathwise (in
particular, $\Psi_t\le\mathcal B_t(H)$). For any deterministic
continuously differentiable multiplier $k:[t,T]\to[1,\theta]$ and
$s\in[t,T]$, define
\begin{align*}
 Z_s^k:={}&e^{-r(s-t)}(X_s+k_s\widehat Y_s)
            +\int_t^s e^{-r(\tilde u-t)}c_{\tilde u}\dd\tilde u\\
 &+\int_{[t,s]}e^{-r(\tilde u-t)}
       \big[(\theta-k_{\tilde u})\dd\widehat L_{\tilde u}
            +(k_{\tilde u}-1)\dd\widehat M_{\tilde u}\big].
\end{align*}
Applying It\^o's product rule and Stieltjes integration by parts to
\eqref{eq:bid-dynamics} cancels all consumption and trade terms
(including any initial jump at $t$) and yields
\[
 \dd Z_s^k=e^{-r(s-t)}\bigl[(k_s'+mk_s)\widehat Y_s\dd s
                            +\sigma k_s\widehat Y_{s-}\dd B_s\bigr],
 \qquad Z_{t-}^k=x+k_t\widehat y.
\]
For $k\equiv1$, we have $k_s'+mk_s=m$ and $Z_s^1\ge0$ (by solvency
$X_s+\widehat Y_s\ge0$ and $\theta>1$). Under the bid risk-neutral
measure $\mathbb Q$ with density
$\dd\mathbb Q/\dd\mathbb P=\exp[-(m/\sigma)(B_T-B_t)-(m/\sigma)^2\tau/2]$,
Girsanov's theorem \citep[Section~3.5, Theorem~5.1]{KaratzasShreve1991}
makes $B_s^{\mathbb Q}:=B_s-B_t+(m/\sigma)(s-t)$ a $\mathbb Q$-Brownian
motion. Since $\widehat Y$ is right-continuous with left limits, $Z^1$
is a nonnegative $\mathbb Q$-local martingale and hence a
$\mathbb Q$-supermartingale
\citep[Section~1.5, Problem~5.19]{KaratzasShreve1991} (see also
\citealp{CvitanicKaratzas1996}), yielding
\[
 \dd Z_s^1=e^{-r(s-t)}\sigma\widehat Y_{s-}\dd B_s^{\mathbb Q}
 \implies
 \E_{\mathbb Q}\bigl[H+(\theta-1)P\bigr]=\E_{\mathbb Q}[Z_T^1]
 \le Z_{t-}^1=x+\widehat y.
\]
Because $\log(\dd\mathbb P/\dd\mathbb Q)$ is Gaussian under $\mathbb Q$,
all positive power moments of $\dd\mathbb P/\dd\mathbb Q$ under
$\mathbb Q$ are finite, so H\"older's inequality yields, for every
$\delta_1\in(0,1)$,
\[
 \E[H^{\delta_1}]\le (x+\widehat y)^{\delta_1}
 \left(\E_{\mathbb Q}\!\left[(\dd\mathbb P/\dd\mathbb Q)^{1/(1-\delta_1)}\right]\right)^{1-\delta_1}<\infty.
\]
Choose $\max(0,\gamma)<\delta_0<\delta_1<1$. Since
$U_R^+(h)\le C(1+h^{\delta_0})$, H\"older's inequality on $[t,T]$ gives
\begin{align*}
 \int_t^T c_s^{\delta_0}\dd s
 &\le\tau^{1-\delta_0}\!\left(\int_t^T c_s\dd s\right)^{\delta_0}
  \le\tau^{1-\delta_0}e^{r\delta_0\tau}H^{\delta_0},
 \qquad
 W_T^{\delta_0}\le e^{r\delta_0\tau}H^{\delta_0},\\
 (\Psi_t)^+
 &\le\int_t^T e^{-\beta(s-t)}U_R^+(c_s)\dd s+e^{-\beta\tau}U_R^+(W_T)
  \le C'(1+H^{\delta_0}).
\end{align*}
Since $\E[H^{\delta_1}]<\infty$ with $\delta_1>\delta_0$, the family of
positive parts $(\Psi_t)^+$ (and likewise $\mathcal B_t(H)^+$, by the
explicit formula for $\mathcal B_t$) is uniformly integrable over all
admissible policies at fixed $(x,\widehat y)$. At $x+\widehat y=0$,
$\E_{\mathbb Q}[H]\le0$ forces $c\equiv0$ almost everywhere and
$W_T=0$, which immediate liquidation attains in both problems.

\emph{Step 1. All cash.}
Suppose $\theta\ge\theta_c$ and set $k_s:=e^{m(T-s)}$ for $s\in[t,T]$.
Then $1\le k_s\le\theta_c\le\theta$, $k_s'+mk_s=0$, and
$X_s+k_s\widehat Y_s=(X_s+\widehat Y_s)+(k_s-1)\widehat Y_s\ge0$, so
$Z^k$ is a nonnegative $\mathbb P$-local martingale and hence a
$\mathbb P$-supermartingale
\citep[Section~1.5, Problem~5.19]{KaratzasShreve1991}. Dropping the
nonnegative trade expenses on $(u,T]$ gives, for every deterministic
$u\in[t,T]$,
\[
 e^{-r(u-t)}H_u\le Z_T^k-Z_u^k+e^{-r(u-t)}(X_u+k_u\widehat Y_u).
\]
Taking conditional expectations via $\E[Z_T^k\mid\mathcal F_u]\le Z_u^k$
(and $\E[Z_T^k]\le Z_{t-}^k$ at $u=t-$) and multiplying by $e^{r(u-t)}$
yields
\begin{equation}
 \E H\le x+k_t\widehat y,\qquad
 \E[H_u\mid\mathcal F_u]\le X_u+k_u\widehat Y_u,
 \label{eq:conditional-budget}
\end{equation}
with the post-trade state on the right. At $\widehat y=0$, Jensen's
inequality gives
\[
 \E[\Psi_t]\le\E\bigl[\mathcal B_t(H)\bigr]\le\mathcal B_t(\E H)\le\mathcal B_t(x),
\]
which is attained by the bank plan.

Suppose instead that $\theta<\theta_c$. Set
$S_s:=\exp\bigl((\alpha-\frac12\sigma^2)(s-t)+\sigma(B_s-B_t)\bigr)$
(so $S_t=1$ and $\E_t[S_T]=e^{\alpha\tau}$), and let $(c^0,W_T^0)$
denote the bank-optimal plan from $(x,0)$ at date $t$ (with $W_T^0>0$).
Consider the buy-and-hold perturbation
\[
 \bigl(\widehat L^\epsilon,\widehat M^\epsilon,c^\epsilon\bigr)
 :=\bigl(\epsilon\,\mathbf 1_{[t,T]},\,0,\,c^0\bigr),
 \qquad 0<\epsilon<\frac{W_T^0}{2\theta e^{r\tau}},
\]
whose cash balance stays strictly positive on $[t,T]$ and whose terminal
wealth satisfies
\[
 W_T^\epsilon:=W_T^0+\epsilon\bigl(S_T-\theta e^{r\tau}\bigr)
 \ge\frac{W_T^0}{2}>0.
\]
By concavity of $U_R$ and the mean-value theorem,
\[
 \frac{|U_R(W_T^\epsilon)-U_R(W_T^0)|}{\epsilon}
 \le U_R'(W_T^0/2)\bigl|S_T-\theta e^{r\tau}\bigr|\in L^1(\mathbb P),
\]
so dominated convergence justifies differentiating under $\E_t$ at
$\epsilon=0$:
\[
 e^{-\beta\tau}\left.\frac{\mathrm d}{\mathrm d\epsilon}
   \E_t\bigl[U_R(W_T^\epsilon)\bigr]\right|_{\epsilon=0}
 =e^{-\beta\tau}U_R'(W_T^0)\bigl(e^{\alpha\tau}-\theta e^{r\tau}\bigr)>0.
\]
Hence $\widehat\Phi^\theta(x,0,t)>\mathcal B_t(x)$.

\emph{Step 2. Strict pairwise comparison.}
Suppose $1<\theta_1<\theta_2$ with $\theta_1<\theta_c$, and assume
toward a contradiction that
$\widehat\Phi^{\theta_1}(x,0,t)=\widehat\Phi^{\theta_2}(x,0,t)$. Choose
finite-payoff policies $(\widehat L^{(n)},\widehat M^{(n)},c^{(n)})$
admissible at $\theta_2$ from $(x,0)$ whose realized payoffs
$\Psi_t^{(n),\theta_2}$ satisfy
$\widehat\Phi^{\theta_2}(x,0,t)-\E[\Psi_t^{(n),\theta_2}]\le\varepsilon_n\to0$.
Applying the $n$th policy at $\theta_1$ leaves consumption unchanged
and increases terminal wealth from $W_{T,n}$ to
$W_{T,n}+(\theta_2-\theta_1)e^{r\tau}P_n$, yielding realized payoff
$\Psi_t^{(n),\theta_1}$ such that
\[
 0\le\E\bigl[\Psi_t^{(n),\theta_1}-\Psi_t^{(n),\theta_2}\bigr]
 =e^{-\beta\tau}\E\Bigl[U_R\bigl(W_{T,n}+(\theta_2-\theta_1)e^{r\tau}P_n\bigr)
                        -U_R(W_{T,n})\Bigr]
 \le\varepsilon_n\to0.
\]
For any $\eta,K>0$, concavity of $U_R$ implies that on
$\{P_n\ge\eta,\ W_{T,n}\le K\}$,
\[
 U_R\bigl(W_{T,n}+(\theta_2-\theta_1)e^{r\tau}P_n\bigr)-U_R(W_{T,n})
 \ge U_R\bigl(K+(\theta_2-\theta_1)e^{r\tau}\eta\bigr)-U_R(K)
 =:\Delta_U(K,\eta)>0,
\]
so $\mathbb P(P_n\ge\eta,\ W_{T,n}\le K)\le e^{\beta\tau}\varepsilon_n/\Delta_U(K,\eta)\to0$.
Since $(W_{T,n})$ is tight by the uniform bound on $\E[H_n^{\delta_1}]$,
\begin{align*}
 \limsup_{n\to\infty}\mathbb P(P_n\ge\eta)
 &\le\limsup_{n\to\infty}\mathbb P(P_n\ge\eta,\ W_{T,n}\le K)
    +\sup_n\mathbb P(W_{T,n}>K)\\
 &=\sup_n\mathbb P(W_{T,n}>K)\xrightarrow{K\to\infty}0,
\end{align*}
which gives $P_n\to0$ in probability.

Define the discounted bid price $\widetilde S_u:=e^{-r(u-t)}S_u$. By
It\^o's product rule applied to $\widehat Y_u S_u^{-1}$ using
\eqref{eq:bid-dynamics}, drift and diffusion cancel and we obtain
$\dd(\widehat Y_u/S_u)=(\dd\widehat L_u-\dd\widehat M_u)/S_u$. Starting
from $\widehat y=0$, integrating from $t-$ to $T$ gives
$\widehat Y_{T,n}/S_T+\int_{[t,T]}S_u^{-1}\dd\widehat M_{u,n}
=\int_{[t,T]}S_u^{-1}\dd\widehat L_{u,n}$. Integrating
$\dd(e^{-r(u-t)}X_{u,n})$ and adding $e^{-r(T-t)}\widehat Y_{T,n}$
therefore yields, pathwise,
\begin{align*}
 H_n&=x-\theta_2 P_n+\int_{[t,T]}\widetilde S_u\frac{\dd\widehat M_{u,n}}{S_u}
      +\widetilde S_T\frac{\widehat Y_{T,n}}{S_T}\\
 &\le x+\Bigl(\sup_{u\in[t,T]}\widetilde S_u\Bigr)
        \int_{[t,T]}\frac{\dd\widehat L_{u,n}}{S_u}
  \le x+\frac{\sup_{u\in[t,T]}\widetilde S_u}{\inf_{u\in[t,T]}\widetilde S_u}\,P_n,
\end{align*}
using $\int_{[t,T]}\widetilde S_u S_u^{-1}\dd\widehat L_{u,n}=P_n$ and
$-\theta_2 P_n\le0$. Because the price ratio is finite almost surely,
$\mathbb P(H_n>x+\eta)\to0$ for every $\eta>0$. Splitting on
$\{H_n\le x+\eta\}$ (where $\Psi_t^{(n),\theta_2}\le\mathcal B_t(H_n)\le\mathcal B_t(x+\eta)$)
and its complement (using uniform integrability of $(\Psi_t^{(n),\theta_2})^+$)
gives
\[
 \E\bigl[\Psi_t^{(n),\theta_2}\bigr]
 \le\mathcal B_t(x+\eta)\,\mathbb P(H_n\le x+\eta)
    +\E\bigl[(\Psi_t^{(n),\theta_2})^+\mathbf 1_{\{H_n>x+\eta\}}\bigr]
 \xrightarrow{n\to\infty}\mathcal B_t(x+\eta).
\]
Letting $\eta\downarrow0$ (by continuity of $\mathcal B_t$) yields
$\widehat\Phi^{\theta_1}(x,0,t)=\widehat\Phi^{\theta_2}(x,0,t)\le\mathcal B_t(x)$,
contradicting Step~1 for $\theta_1<\theta_c$.

\emph{Step 3. Removing purchases on a finite grid.}
Fix $\theta\ge\theta_c$. Take any finite-payoff plan whose purchases
occur only on a finite deterministic grid $\mathcal G\subset[t,T]$
containing $t$ and $T$, while sales and consumption remain unrestricted.
We eliminate purchases backward one grid date at a time. At a grid date
$u\in\mathcal G$ with no later purchases, let $(x_0,y_0)$ denote the
random pre-trade bid state, let $L:=\Delta\widehat L_u\ge0$ and
$M:=\Delta\widehat M_u\ge0$ denote the jumps at $u$, set
\[
 (x',y'):=(x_0-\theta L+M,\ y_0+L-M),\qquad h:=x_0+\theta y_0,
\]
and put $J:=\E[\Psi_u\mid\mathcal F_u]$. On $\{y'\le y_0\}$, replacing
$(L,M)$ with the single net sale $(0,y_0-y')$ yields post-trade state
\[
 (\tilde x',\tilde y'):=\bigl(x_0+(y_0-y'),\,y'\bigr)
 =\bigl(x'+(\theta-1)L,\,y'\bigr),
\]
preserving the stock path while leaving the cash saving
$(\theta-1)L\ge0$ in the bank account, so following the original
continuation weakly improves the conditional payoff.

On $\{y'>y_0\}$, post-trade solvency $x'+y'\ge0$ and $y'>y_0\ge0$ give
\[
 h=x'+\theta y'+(\theta-1)M\ge x'+\theta y'\ge(\theta-1)y'>0,
\]
and \eqref{eq:conditional-budget} with $k_u\le\theta$ gives
$\E[H_u\mid\mathcal F_u]\le x'+k_u y'\le h$. When $R\ge1$, the
finite-payoff hypothesis implies $H_u>0$ almost surely (otherwise
$\Psi_u=-\infty$ on $\{H_u=0\}$). By concavity of $\mathcal B_u$,
\[
 \Psi_u\le\mathcal B_u(H_u)\le\mathcal B_u(h)+\mathcal B_u'(h)(H_u-h)
 \qquad\text{pathwise on }\{y'>y_0\}.
\]
On each $\mathcal F_u$-measurable event
$E_n:=\{y'>y_0,\ 1/n\le h\le n\}$, both $\mathcal B_u(h)$ and
$\mathcal B_u'(h)>0$ are bounded and
$\E[H_u\mathbf 1_{E_n}]\le\E[h\mathbf 1_{E_n}]\le n<\infty$; taking
conditional expectation given $\mathcal F_u$ yields
\[
 J=\E[\Psi_u\mid\mathcal F_u]
 \le\mathcal B_u(h)+\mathcal B_u'(h)\bigl(\E[H_u\mid\mathcal F_u]-h\bigr)
 \le\mathcal B_u(h)
 \qquad\text{a.s. on }E_n,
\]
and exhausting $\{y'>y_0\}=\bigcup_{n\ge1}E_n$ gives
$J\le\mathcal B_u(h)$ almost surely on $\{y'>y_0\}$. Set
$\omega:=y_0/y'\in[0,1)$. From the state identity
\[
 (x_0,y_0)=\omega(x',y')+(1-\omega)(h,0)
           +\bigl(\omega(\theta-1)M,0\bigr),
\]
we omit both jumps at $u$, keep the extra cash $\omega(\theta-1)M\ge0$
in the bank account, and follow on $(u,T]$ the adapted convex
combination
\[
 \bigl(\dd\widehat L^{\rm new},\dd\widehat M^{\rm new},c^{\rm new}\bigr)
 :=\bigl(0,\,\omega\,\dd\widehat M,\,\omega c+(1-\omega)c^0(h)\bigr)
\]
(the same construction applies at $u=T$, where only terminal liquidation
enters). Because $\omega,h$ are $\mathcal F_u$-measurable, linearity of
\eqref{eq:bid-dynamics} preserves admissibility with no purchases on
$[u,T]$. By concavity of $U_R$, the resulting realized continuation
payoff $\Psi_u^{\rm new}$ satisfies
\[
 \E\bigl[\Psi_u^{\rm new}\mid\mathcal F_u\bigr]
 \ge\omega J+(1-\omega)\mathcal B_u(h)\ge J
 \qquad\text{a.s. on }\{y'>y_0\}.
\]
The modified plan has integrable positive utility by the budget moment
bound, and its conditional lower bound by the integrable original
continuation payoff ensures integrability of its negative part as well.
Backward induction over $\mathcal G$ yields a no-purchase strategy
whose expected payoff is at least that of the original plan.

\emph{Step 4. Passage to singular policies.}
Fix an admissible finite-payoff policy $(\widehat L,\widehat M,c)$ at
$(x,\widehat y)$ with $x+\widehat y>0$, and augment initial cash by
$\epsilon>0$ for its grid approximations. Define the nondecreasing share
measures $\dd P^S:=\dd\widehat L/S$ and $\dd Q^S:=\dd\widehat M/S$;
both total variations $P_T^S,Q_T^S$ are finite almost surely because
$\inf_{u\in[t,T]}S_u>0$. Take a sequence of finite deterministic grids
$\mathcal G\subset[t,T]$ containing $t$ and $T$ with
$\mathrm{mesh}(\mathcal G)\to0$. For each $\tilde u\in[t,T]$, let
$\mathfrak t(\tilde u):=\min\{v\in\mathcal G:v\ge\tilde u\}$ and define
the forward-shifted share measures
\[
 P_u^{S,\mathcal G}:=\int_{[t,T]}\mathbf 1_{\{\mathfrak t(\tilde u)\le u\}}\dd P_{\tilde u}^S,
 \qquad
 Q_u^{S,\mathcal G}:=\int_{[t,T]}\mathbf 1_{\{\mathfrak t(\tilde u)\le u\}}\dd Q_{\tilde u}^S,
\]
without altering consumption. This shifted policy is adapted, matches
original share holdings after each grid batch, and keeps share holdings
nonnegative between grid dates.

Let $\varpi:=\sup_{|u_1-u_2|\le\mathrm{mesh}(\mathcal G)}|\widetilde S_{u_1}-\widetilde S_{u_2}|$
denote the modulus of continuity of $\widetilde S$ at the grid mesh, and
write $\widetilde W_u:=e^{-r(u-t)}(X_u+\widehat Y_u)$ and
$\widetilde W_u^{\mathcal G}$ for the original and proposed
grid-shifted discounted liquidation wealth processes. Using the
discounted cash and share-balance formulas from Step~2, at every
$u\in[t,T]$,
\begin{align*}
 \widetilde W_u^{\mathcal G}-\widetilde W_u
 &=\epsilon
  +\int_{\mathfrak t(\tilde u)\le u}\bigl(\widetilde S_{\mathfrak t(\tilde u)}-\widetilde S_{\tilde u}\bigr)
                         \bigl(\dd Q^S_{\tilde u}-\theta\dd P^S_{\tilde u}\bigr)\\
 &\quad+\int_{\tilde u\le u<\mathfrak t(\tilde u)}
  \Bigl[\bigl(\theta\widetilde S_{\tilde u}-\widetilde S_u\bigr)\dd P^S_{\tilde u}
              +\bigl(\widetilde S_u-\widetilde S_{\tilde u}\bigr)\dd Q^S_{\tilde u}\Bigr]\\
 &\ge\epsilon-\theta\varpi(P^S_T+Q^S_T),
\end{align*}
with the same lower bound for $\widetilde W_{u-}^{\mathcal G}-\widetilde W_{u-}$
at every pre-batch state by taking left limits. Define the stopping time
\[
 \tau_{\mathcal G}:=\inf\bigl\{u\in[t,T]:\widetilde W_u^{\mathcal G}\le\epsilon/2\bigr\}
 \wedge\inf\bigl\{u\in\mathcal G:\widetilde W_{u-}^{\mathcal G}\le\epsilon/2\bigr\}
 \qquad(\inf\emptyset:=+\infty),
\]
skipping the batch at $u\in\mathcal G$ whenever
$\widetilde W_u^{\mathcal G}\le\epsilon/2$. Because wealth moves
continuously between grid dates and $\widetilde W_{u-}^{\mathcal G}\ge\epsilon/2$
at stopping, immediate liquidation at $\tau_{\mathcal G}\le T$ leaves a
discounted bank balance of at least $\epsilon/2$. Deploying it on
$[\tau_{\mathcal G},T]$ into the deterministic fallback consumption rate
\[
 c_s^{\rm fb}:=\frac{\epsilon}{4\tau}e^{r(s-t)}
 \qquad(s\in[\tau_{\mathcal G},T])
\]
(which uses discounted budget at most $\epsilon/4$) leaves a
deterministic terminal bequest floor
\[
 e^{-r\tau}W_T^{\mathcal G}\ge\frac{\epsilon}{4}
\]
on every path (including stopping at $u=T$, where the full balance
$\ge\epsilon/2$ is retained, and unstopped paths, where
$\widetilde W_T^{\mathcal G}>\epsilon/2$).

Let $\Psi_t^{\mathcal G}$ denote the realized discounted payoff of the
stopped grid policy. Writing $x^-:=\max(-x,0)$ (which vanishes
identically on $U_R$ when $0<R<1$), the deterministic floors on
$c^{\rm fb}$ and $W_T^{\mathcal G}$ give the grid-uniform lower bound
\[
 \bigl(\Psi_t^{\mathcal G}\bigr)^-
 \le\int_t^T e^{-\beta(s-t)}\bigl(U_R^-(c_s)+U_R^-(c_s^{\rm fb})\bigr)\dd s
    +e^{-\beta\tau}U_R^-\!\left(\frac{\epsilon}{4}e^{r\tau}\right)
 =:Y_{\rm dom}\in L^1(\mathbb P),
\]
where integrability of $U_R^-(c_s)$ follows from finiteness of the
original payoff. Together with $\E[(\Psi_t^{\mathcal G})^+]<\infty$ from
the Preliminaries, this ensures that each stopped grid policy has finite
payoff; because stopping triggers only a sale and cancels later trades,
all of its purchases remain confined to $\mathcal G$, so Step~3 yields
$\E[\Psi_t^{\mathcal G}]\le\widehat\Phi^{\rm np}(x+\epsilon,\widehat y,t)$.
On almost every path, $\varpi\to0$ as
$\mathrm{mesh}(\mathcal G)\downarrow0$, so
$\theta\varpi(P_T^S+Q_T^S)<\epsilon/2$ for all sufficiently fine grids;
hence $\tau_{\mathcal G}=+\infty$, consumption coincides with $c$, and
$W_T^{\mathcal G}\to W_T+e^{r\tau}\epsilon$, giving
$\liminf_{\mathrm{mesh}(\mathcal G)\downarrow0}\Psi_t^{\mathcal G}\ge\Psi_t$
almost surely. Applying Fatou's lemma to $\Psi_t^{\mathcal G}+Y_{\rm dom}\ge0$,
then sending $\epsilon\downarrow0$ (since for every $\widehat y\ge0$,
$x\mapsto\widehat\Phi^{\rm np}(x,\widehat y,t)$ is finite and concave on
$(-\widehat y,\infty)$ by linearity of \eqref{eq:no-purchase-dynamics}
and concavity of $U_R$, hence continuous there), yields
\[
 \E[\Psi_t]
 \le\liminf_{\mathrm{mesh}(\mathcal G)\downarrow0}\E\bigl[\Psi_t^{\mathcal G}\bigr]
 \le\widehat\Phi^{\rm np}(x+\epsilon,\widehat y,t)
 \xrightarrow{\epsilon\downarrow0}\widehat\Phi^{\rm np}(x,\widehat y,t).
\]
Taking the supremum over admissible policies gives
$\widehat\Phi^\theta\le\widehat\Phi^{\rm np}$, while the reverse
inequality holds because $\mathcal A_t^{\rm np}(x,\widehat y)$ embeds
into the unrestricted admissible set. For $\theta<\theta_c$ and $x>0$,
Step~1 gives $\widehat\Phi^\theta(x,0,t)>\mathcal B_t(x)=\widehat\Phi^{\rm np}(x,0,t)$,
establishing necessity of $\theta\ge\theta_c$, and equality of the
reduced marginal values yields equality of the sell contact sets.
\end{proof}

\subsection{Local comparison principle and proof of Theorem~\ref{thm:separation}}

The barrier proofs of Theorems~\ref{thm:separation} and~\ref{thm:rate}
both rely on the following local weak comparison principle away from
the degeneracy $z=0$.

\begin{lemma}[Local weak comparison principle]
\label{lem:local-comp}
Let $I_0=(z_1,z_2)\subset\mathbb R$ be a bounded open interval with
$0\notin\overline{I_0}$, let $0\le s_1<s_2\le T$, and set
$Q_0:=I_0\times(s_1,s_2]$. Recall $A(z)=\frac12\sigma^2 z^2$ (so
$\inf_{I_0}A>0$), and let $b,c$ be bounded measurable functions on
$Q_0$. Define the linear parabolic operator
\[
 \mathcal D f:=\partial_s f-A\partial_{zz}f+b\partial_z f+c f.
\]
Suppose $f$ is continuous on $\overline{Q_0}$, belongs to
$W^{2,1}_{2,\mathrm{loc}}(I_0\times(s_1,s_2))$ (note that any
$C^1(I_0\times(s_1,s_2))$ barrier with locally bounded weak second
spatial derivative automatically lies in
$W^{2,1}_{2,\mathrm{loc}}(I_0\times(s_1,s_2))$), and satisfies
$\mathcal D f\le0$ almost everywhere on $\{f>0\}\cap Q_0$. If $f\le0$ on
the parabolic boundary
$\partial_p Q_0:=(\overline{I_0}\times\{s_1\})\cup(\{z_1,z_2\}\times[s_1,s_2])$,
then $f\le0$ on $\overline{Q_0}$. Without assuming $f\le0$ on
$\partial_p Q_0$, if $c\ge0$ on $Q_0$ and
$M_0\ge\max(0,\sup_{\partial_p Q_0} f)$, then $f\le M_0$ on
$\overline{Q_0}$.
\end{lemma}

\begin{proof}
Set $\tilde f:=e^{-Ns}f$ with $N>0$ large enough that
$\tilde c:=c+N\ge0$ on $Q_0$; then
\[
 \partial_s\tilde f-A\partial_{zz}\tilde f+b\partial_z\tilde f+\tilde c\tilde f\le0
 \qquad\text{a.e. on }\{\tilde f>0\}\cap Q_0.
\]
Fix $\eta>0$ and $s_*\in(s_1,s_2)$. By continuity on $\overline{Q_0}$
and $\tilde f\le0$ on $\partial_p Q_0$, the positive excess
$p_\eta:=(\tilde f-\eta)^+$ vanishes outside an inner compact cylinder
$[z_1+\delta_1,z_2-\delta_1]\times[s_0,s_*]\Subset Q_0$, on which
$\tilde f\in W^{2,1}_2$. By Stampacchia's Sobolev chain rule
\citep[Lemma~7.6]{GilbargTrudinger2001}, $p_\eta$ has weak derivatives
\[
 \partial_z p_\eta=\mathbf 1_{\{\tilde f>\eta\}}\partial_z\tilde f,
 \qquad
 \partial_s p_\eta=\mathbf 1_{\{\tilde f>\eta\}}\partial_s\tilde f,
\]
and $s\mapsto\frac12\int_{I_0}p_\eta(z,s)^2\dd z$ is absolutely
continuous on $[s_1,s_*]$. Testing the differential inequality against
$p_\eta$, integrating by parts in space via
\[
 -\int_{I_0}A(\partial_{zz}\tilde f)p_\eta\dd z
 =\int_{I_0}A(\partial_z p_\eta)^2\dd z
  +\int_{I_0}A'p_\eta\partial_z p_\eta\dd z,
\]
dropping $\tilde c\tilde f p_\eta\ge0$, and applying Young's inequality
yield, for almost every $s\in(s_1,s_*)$,
\[
 \tfrac12\frac{\mathrm d}{\mathrm ds}\int_{I_0} p_\eta^2\dd z
 +\int_{I_0} A\,(\partial_z p_\eta)^2\dd z
 \le \int_{I_0} |A'+b|\,p_\eta\,|\partial_z p_\eta|\dd z
 \le \tfrac12\int_{I_0} A\,(\partial_z p_\eta)^2\dd z
     +C\int_{I_0} p_\eta^2\dd z,
\]
where $C<\infty$ depends on $\sup_{Q_0}|A'+b|$ and $\inf_{I_0}A>0$.
Since $p_\eta(\cdot,s_1)=0$, Gronwall's inequality gives
$p_\eta\equiv0$ on $I_0\times[s_1,s_*]$. Letting $\eta\downarrow0$ and
$s_*\uparrow s_2$ (using continuity on $\overline{Q_0}$) yields
$f\le0$ on $\overline{Q_0}$. When $c\ge0$ and
$M_0\ge\max(0,\sup_{\partial_p Q_0}f)$, applying the same energy test
to $(f-M_0-\eta)^+$ uses $cf\ge cM_0\ge0$ on $\{f>M_0\}$ and yields
$f\le M_0$ on $\overline{Q_0}$.
\end{proof}

\begin{proof}[Proof of Theorem~\ref{thm:separation}]
Pass to remaining time $s=T-t'\in[0,\tau]$ in bid units, and compare
$\theta_1=\theta$ with any $\theta_2>\max(\theta,\theta_c)$. Step~1
constructs an explicit lower barrier for $q_i$ on $(-1,0)$ to exclude
buy contact throughout the negative-cash half-domain, and Step~2 uses a
singular barrier at $z=0$ to prove $w_1-w_2\equiv0$ on $(-1,0]$. All
differential comparisons below take place strictly to the left of $z=0$.

\emph{Step 1. Excluding purchases on the negative half-domain.}
Choose $\ell\in(-1,-d/m)$ inside the common sell strip for $\theta_1$
and $\theta_2$ over $[0,\tau]$ (which exists because
$-1<-d/m=x_M^{(R)}<0$ and each $\widehat x_s(T-s;\theta_i)$ is bounded
away from $-1$ uniformly on $[0,\tau]$, as in Section~\ref{sec:main}).
Define $\mathcal P_0(F):=\partial_s F-\mathcal L_1^\gamma F$, and for
any differentiable function $j=j(s)\ge1$ set $h_j(z):=(z+j)^{-1}$.
Substituting $\partial_z h_j=-h_j^2$ and $\partial_{zz}h_j=2h_j^3$ into
\eqref{eq:L1} gives
\begin{equation}
 \mathcal P_0(h_j)=(mj-j')h_j^2-R\sigma^2j^2h_j^3 .
 \label{eq:base-residual}
\end{equation}
For $J(s):=e^{ds}$, the comparison function $H(z,s):=h_{J(s)}(z)$
satisfies
\[
 H\le h_1,\qquad
 \mathcal P_0(H)=R\sigma^2 Jz H^3\le0
       \qquad(\ell\le z<0).
\]
Fix either reduced marginal value $q=q_i$ ($i\in\{1,2\}$), and set
$f:=H-q$. Define
\begin{align*}
 b&:=(d-\sigma^2)z-\gamma\sigma^2 z^2 q,\\
 c&:=d-\gamma\sigma^2\{z^2 H_z+z(H+q)\}.
\end{align*}
On $\{f>0\}=\{H>q\}$, we have $q<h_1$, so \eqref{eq:vVI-original} and
\eqref{eq:curvature} imply
$\mathcal P_0(q)\ge-\mathcal C_1(w_i,q)\ge0$. Because
$HH_z-qq_z=qf_z+H_zf$, subtracting gives $\mathcal D f\le0$ almost
everywhere on $\{f>0\}$, where $\mathcal D$ is the operator of
Lemma~\ref{lem:local-comp} with coefficients $b,c$. By the obstacle
bounds, $|b|\le C|z|$ and $c$ is bounded on $[\ell,0)\times[0,\tau]$.
Moreover, $f(\cdot,0)=0$ and $f(\ell,\cdot)\le0$. Near the right
endpoint $z=0$, set $\psi(z,s):=e^{Ns}(1-\log(-z))$. Since
\[
 A\psi_{zz}=\tfrac12\sigma^2 e^{Ns},\qquad
 |b\psi_z|\le C e^{Ns}
 \implies \mathcal D\psi>0\quad\text{on }[\ell,0)\times[0,\tau]
\]
for $N$ sufficiently large, boundedness of $f$ and
$\psi(z,s)\to+\infty$ as $z\uparrow0$ provide, for each $\epsilon>0$, a
threshold $\bar\delta>0$ such that on $Q_\delta:=(\ell,-\delta)\times(0,\tau]$
($0<\delta<\bar\delta$) the function $f_\epsilon:=f-\epsilon\psi$
satisfies
\begin{align*}
 \mathcal D f_\epsilon&\le-\epsilon\mathcal D\psi<0
  \qquad\text{a.e. on }\{f_\epsilon>0\}\cap Q_\delta,\\
 f_\epsilon(\cdot,0)&\le0,\qquad
 f_\epsilon(\ell,\cdot)\le0,\qquad
 f_\epsilon(-\delta,\cdot)<0.
\end{align*}
Applying Lemma~\ref{lem:local-comp} to $f_\epsilon$ on $Q_\delta$, then
letting $\delta\downarrow0$ and $\epsilon\downarrow0$, yields
$q_i\ge H$ on $[\ell,0)\times[0,\tau]$. To the left of $\ell$,
$q_i=h_1\ge H$ by sell contact. In particular,
\[
 q_i(z,s)\ge (z+e^{ds})^{-1}>(z+\theta_i)^{-1}
      \qquad(-1<z<0,\ 0<s<\tau).
\]
For $\theta_1=e^{d\tau}$, the strict inequality follows from
$e^{ds}<e^{d\tau}$ on $(0,\tau)$.

\emph{Step 2. Equality of values on the negative half-domain.}
Set $h:=w_1-w_2\ge0$ by Lemma~\ref{lem:value-order}; $h$ is constant in
$z$ on $(-1,\ell]$ at each $s$. For $\xi\in[0,1]$, put
$w_\xi^*:=(1-\xi)w_2+\xi w_1$ and $q_\xi^*:=(1-\xi)q_2+\xi q_1$, and
define
\begin{align*}
 B&:=dz-\gamma A(q_1+q_2)
        +\int_0^1 e^{-aw_\xi^*}(q_\xi^*)^{-p}\dd\xi,\\
 C&:=\int_0^1 e^{-aw_\xi^*}(q_\xi^*)^{-a}\dd\xi,
\end{align*}
replacing the exponentials by $1/G(s)$ for logarithmic utility ($R=1$).
Wherever $q_1<h_1$ on $[\ell,0)$ and $0<s<\tau$, Step~1 implies
equality in the level equation \eqref{eq:wVI} for $w_1$, while the
residual for $w_2$ is nonnegative; subtracting and applying the
fundamental theorem of calculus to $\mathcal C_0(w_1,q_1)-\mathcal C_0(w_2,q_2)$
(using $-\frac{1-\gamma}{\gamma}(-a)=1$ and $a+1=p$) gives
\[
 \partial_s h-Ah_{zz}+B h_z+C h\le0.
\]
On $[\ell,0]\times[0,\tau]$, the obstacle bounds and \eqref{eq:envelope}
bound $w_i$ and $q_i$ uniformly above and below (with $q_i>0$), so $B$
and $C$ are bounded with $C>0$. Moreover,
\[
 dz-\gamma A(q_1+q_2)=O(|z|),
 \qquad
 \inf_{[\ell,0]\times[0,\tau]}\int_0^1 e^{-aw_\xi^*}(q_\xi^*)^{-p}\dd\xi>0
 \implies B\ge b_0>0\text{ near }z=0
\]
uniformly in $s\in[0,\tau]$ (with $e^{-aw_\xi^*}$ replaced by
$G(s)^{-1}$ at $R=1$).

Set $\phi(z):=-\log(-z)-Kz$ with $K>m/d$. On $[\ell,0)$,
\[
 \phi(z)>0,\qquad
 \phi'(z)=|z|^{-1}-K
 \begin{cases}
  <0, & z\in[\ell,-d/m],\\
  \to+\infty, & z\uparrow0,
 \end{cases}
 \qquad
 A\phi''(z)=\tfrac12\sigma^2.
\]
Since $B\ge b_0>0$ near $z=0$, the product $B\phi'$ is nonnegative near
$z=0$ and bounded below on $[\ell,0)\times[0,\tau]$. Writing
$\mathcal D$ for the operator of Lemma~\ref{lem:local-comp} with drift
$B$ and reaction $C$, choosing $L>0$ sufficiently large gives
\[
 \mathcal D(\phi+Ls)=L-A\phi''+B\phi'+C(\phi+Ls)
 \ge L-A\phi''+B\phi'\ge1
 \qquad\text{on }[\ell,0)\times[0,\tau].
\]
Suppose toward a contradiction that $h>0$ somewhere on
$(-1,0)\times(0,\tau)$. Spatial constancy on $(-1,\ell]$ supplies a
point $(z_+,s_+)\in[\ell,0)\times(0,\tau)$ with $h(z_+,s_+)>0$. Fix
$s_0\in[s_+,\tau)$. Since $h$ is bounded on $[\ell,0)\times[0,s_0]$ by
\eqref{eq:envelope} and $\phi(z)\to+\infty$ as $z\uparrow0$, choosing
$\epsilon>0$ small enough that $h(z_+,s_+)>\epsilon(\phi(z_+)+Ls_+)$
ensures that $\tilde h:=h-\epsilon(\phi+Ls)$ attains a strictly positive
maximum over $[\ell,0)\times[0,s_0]$ at some
$(z_*,s_*)\in[\ell,0)\times[0,s_0]$. Here $s_*>0$ (since $h(\cdot,0)=0$)
and $z_*>\ell$ (since $\partial_z\tilde h(\ell,s)=-\epsilon\phi'(\ell)>0$).
At $(z_*,s_*)$, we have $q_1<h_1$ in both subregions:
\begin{align*}
 z_*\le -d/m:&\quad
  \partial_z\tilde h(z_*,s_*)=0
  \implies q_1-q_2=\epsilon\phi'(z_*)<0
  \implies q_1<q_2\le h_1,\\
 z_*>-d/m:&\quad
  \widehat x_s(T-s_*;\theta_1)\le x_M^{(R)}=-d/m<z_*
  \implies q_1<h_1.
\end{align*}
By continuity of $q_1$ and $h_1$, there exist $r_1,r_2>0$ such that the
backward cylinder $Q_0:=(z_*-r_1,z_*+r_1)\times(s_*-r_2,s_*]$ satisfies
$\overline{Q_0}\subset(\ell,0)\times(0,s_0]$ and $q_1<h_1$ on
$\overline{Q_0}$; hence $\mathcal D\tilde h\le-\epsilon$ almost
everywhere on $Q_0$.

Set $\tilde h_\eta(z,s):=\tilde h(z,s)-\eta[(z-z_*)^2+(s-s_*)^2]$ with
$\eta>0$ small enough that $\mathcal D\tilde h_\eta<0$ almost everywhere
on $Q_0$. Then
\[
 M_0:=\max\Bigl(0,\,\sup_{\partial_p Q_0}\tilde h_\eta\Bigr)
 <\tilde h_\eta(z_*,s_*).
\]
Because $C>0$, the second statement of Lemma~\ref{lem:local-comp}
applied to $\tilde h_\eta$ forces $\tilde h_\eta\le M_0$ on
$\overline{Q_0}$, a contradiction. Hence $h\equiv0$ on
$(-1,0)\times(0,\tau)$, and continuity of $w_1,w_2$ extends $h\equiv0$
to $(-1,0]\times[0,\tau]$. Using homogeneity,
$\widehat x_s(t;\theta_i)\le x_M^{(R)}=-d/m<0$ from
\eqref{eq:Merton-sandwich}, and Theorem~\ref{thm:plateau} for
$\theta_2>\theta_c$, we conclude
\begin{align*}
 \widehat\Phi^\theta(x,\widehat y,t)
 &=\widehat\Phi^{\theta_2}(x,\widehat y,t)
  =\widehat\Phi^{\rm np}(x,\widehat y,t)
  \qquad(-\widehat y<x\le0),\\
 q_1&=q_2\ \text{on }(-1,0)
  \implies \widehat x_s(t;\theta)=\widehat x_s(t;\theta_2)=\widehat x_s^{\rm np}(t),
\end{align*}
proving \eqref{eq:negative-cash}--\eqref{eq:partial-freeze}. The
remaining assertions follow from \eqref{eq:last-buy},
Theorem~\ref{thm:plateau}, and the contact formula for $\kappa_s$.
\end{proof}

\subsection{Proof of Theorem~\ref{thm:rate}}

\begin{proof}[Proof of Theorem~\ref{thm:rate}]
Working in bid units on the positive-cash tail $z\ge1$ in remaining
time $s\in[0,\tau]$, we first establish a tail comparison principle and
perturbation estimate \eqref{eq:perturb} for barriers built around
$h_j$ from \eqref{eq:base-residual}. We then construct a subsolution on
$[0,\tau]$ yielding the lower bound on $1+\widehat x_b$, and a
two-stage supersolution split at the cutoff time $s_0=\log\theta/m$
yielding the matching upper bound. Converting from bid to ask units
completes the proof.

Throughout this proof, let $\xi:=1+z\ge2$ denote the shifted spatial
coordinate, set $P(s):=e^{ms}$ (so $P(\tau)=\theta_c$), restrict
$\theta$ to $(1,\theta_c)$, and write $v(z,s):=\widehat v(z,T-s;\theta)$
and $w(z,s):=\widehat w(z,T-s;\theta)$. Recall $h_j(z)=(z+j)^{-1}$ and
$\mathcal P_0(F)=\partial_s F-\mathcal L_1^\gamma F$ from
\eqref{eq:base-residual}. Freeze the consumption multiplier
$D:=e^{-aw}v^{-p}$ at the actual solution (with $D:=1/(G(s)v)$ for
logarithmic utility), and set
\[
 \mathcal P(F):=\mathcal P_0(F)+D(F^2+F_z).
\]
For $z\ge1$ ($\xi\ge2$), we have $1/(\theta_c\xi)\le v\le1/\xi$ and
$l_s\xi\le E\le M_s\xi$ by \eqref{eq:envelope}. Since $p-a=1$ and
$D=G(s)^{-1/R}E^{-a}v^{-p}$ for power utility, there is a constant
$C_D<\infty$ such that $0<D\le C_D\xi$ uniformly for $s\in[0,\tau]$ and
$\theta\in(1,\theta_c)$. Moreover, $\mathcal P(h_j)=\mathcal P_0(h_j)$
because $h_j^2+(h_j)_z=0$.

\emph{Comparison on the tail.}
On a tail cylinder $[z_0,\infty)\times[s_1,s_2]$ ($z_0\ge1$), together
with the initial and left-boundary orders, the barrier differential
conditions are:
\begin{align*}
 \text{upper barrier }(F\ge h_\theta):&\quad
  v>F\ge h_\theta\implies \mathcal P(v)\le0,
  &&\text{require }\mathcal P(F)\ge0\text{ on }\{v>F\},\\
 \text{lower barrier }(F\le h_1):&\quad
  v<F\le h_1\implies \mathcal P_0(v)\ge\mathcal P(v)\ge0,
  &&\text{require }\mathcal P_0(F)\le0\text{ on }\{F>v\},
\end{align*}
where the lower-barrier implication uses $D(v^2+v_z)\le0$ from
\eqref{eq:curvature}. To verify tail comparison, set $(f,D_*):=(v-F,D)$
for an upper barrier and $(f,D_*):=(F-v,0)$ for a lower barrier, and
define
\begin{align*}
 b&:=(d-\sigma^2)z-\gamma\sigma^2z^2 v+D_*,\\
 c&:=d-\gamma\sigma^2[z^2 F_z+z(v+F)]+D_*(v+F).
\end{align*}
Using $vv_z-FF_z=v(v-F)_z+F_z(v-F)$ gives
$\partial_s f-Af_{zz}+b f_z+c f\le0$ almost everywhere on $\{f>0\}$.
Each barrier constructed below satisfies $F=O(\xi^{-1})$ and
$F_z=O(\xi^{-2})$ uniformly over its time interval, so $c$ is bounded
and $b=O(\xi)$. Choosing $N>0$ large enough that $c+N\ge0$ and setting
$\tilde f:=e^{-Ns}f$, uniform decay $f=O(\xi^{-1})$ yields, for every
$\epsilon>0$ and all sufficiently large $Z_L>z_0$, on
$Q_{Z_L}:=(z_0,Z_L)\times(s_1,s_2]$,
\begin{align*}
 \partial_s\tilde f-A\tilde f_{zz}+b\tilde f_z+(c+N)\tilde f&\le0
  \qquad\text{a.e. on }\{\tilde f>0\}\cap Q_{Z_L},\\
 \tilde f|_{\{s=s_1\}\cup\{z=z_0\}}&\le0,\qquad
 \tilde f|_{z=Z_L}\le\epsilon.
\end{align*}
Applying the second statement of Lemma~\ref{lem:local-comp} with
$M_0=\epsilon$ gives $\tilde f\le\epsilon$ on $\overline{Q_{Z_L}}$;
letting $Z_L\to\infty$ and $\epsilon\downarrow0$ yields $f\le0$ on
$[z_0,\infty)\times[s_1,s_2]$. Note that Lemma~\ref{lem:local-comp}
covers barriers with continuous first derivatives and locally bounded
weak second spatial derivatives.

For either operator $\mathcal Q\in\{\mathcal P_0,\mathcal P\}$, if
$F=h_j+r_*$ with $1\le j\le\theta_c$ and $0<F\le\xi^{-1}$, then
\begin{equation}
 \bigl|\mathcal Q(F)-\mathcal Q(h_j)-\partial_s r_*\bigr|
 \le C_0\big(|r_*|+\xi|\partial_z r_*|+\xi^2|\partial_{zz}r_*|\big).
 \label{eq:perturb}
\end{equation}
Indeed, $FF_z-h_j(h_j)_z=F\partial_z r_*+r_*(h_j)_z$ and
$F^2-h_j^2=(F+h_j)r_*$; using $0<z<\xi$, $0<F\le\xi^{-1}$,
$0<h_j\le\xi^{-1}$, $|(h_j)_z|=(z+j)^{-2}\le\xi^{-2}$, and
$0<D\le C_D\xi$ in \eqref{eq:L1} and in
$D[(F^2+F_z)-(h_j^2+(h_j)_z)]=D[(F+h_j)r_*+\partial_z r_*]$ gives
\eqref{eq:perturb} with $C_0$ independent of the barrier parameters and
$\theta$. We apply \eqref{eq:perturb} on the violation sets below.

\emph{Lower bound.}
On $z\ge1$ ($\xi\ge2$), define
\[
 F:=h_{P(s)}+k_0 s\,\xi^{-3}-M e^{Bs}\xi^{-4},
\]
choosing $0<k_0\le\min(1,m/\theta_c)$, $M>8+2\tau$, and $B>0$. Then
\[
 F(1,s)\le0<v(1,s),\qquad
 F(z,0)\le h_1(z)=v(z,0),\qquad
 h_1-h_{P(s)}\ge\frac{ms}{\theta_c\xi^2}\implies F\le h_1,
\]
so on $\{F>v\}$ we have $0<v<F\le\xi^{-1}$. By \eqref{eq:base-residual},
$\mathcal P_0(h_{P(s)})\le-R\sigma^2\theta_c^{-3}\xi^{-3}$. Since the
weighted derivative sum in \eqref{eq:perturb} multiplies $\xi^{-n}$ by
$1+n+n(n+1)$ ($16$ for $n=3$, $25$ for $n=4$), on $\{F>v\}$ we obtain
\[
 \mathcal P_0(F)\le
 \bigl[-R\sigma^2\theta_c^{-3}+(1+16C_0\tau)k_0\bigr]\xi^{-3}
       +(25C_0-B)M e^{Bs}\xi^{-4}.
\]
Decreasing $k_0$ if necessary so that
$(1+16C_0\tau)k_0\le R\sigma^2\theta_c^{-3}$ and taking $B>25C_0$ gives
$\mathcal P_0(F)\le0$ on $\{F>v\}$, so tail comparison yields $v\ge F$.
Setting $\Delta:=\theta_c-\theta>0$ and evaluating at
$\xi=k_0\tau/(2\Delta)$, for all sufficiently small $\Delta$ we have
$\xi>2$ and $M e^{B\tau}/\xi<k_0\tau/2$, so at $s=\tau$
\[
 h_\theta-h_{\theta_c}\le\Delta\xi^{-2}
   =\tfrac12 k_0\tau\xi^{-3}<F-h_{\theta_c}
 \implies v>h_\theta.
\]
Because the buy contact set is $[\widehat x_b,\infty)$ (empty when
$\widehat x_b=+\infty$), we conclude
$1+\widehat x_b>k_0\tau/(2\Delta)$ in $(0,\infty]$.

\emph{Upper bound up to the cutoff time.}
Put $s_0:=\log\theta/m$. Choose $Z\ge2$ so that
$R\sigma^2\theta_c/(Z+1)\le m/2$. By \eqref{eq:base-residual}, for all
$z\ge Z$,
\[
 \mathcal P(h_\theta)=
 \theta h_\theta^2(m-R\sigma^2\theta h_\theta)
 \ge c_*\xi^{-2},\qquad c_*:=\frac{m}{2\theta_c^2}.
\]
On $0\le s\le s_0$, set $F:=h_{P(s)}+K e^{B_0s}\xi^{-3}$ with
$B_0>16C_0+1$ and $K>\max\bigl(R\sigma^2\theta_c^2,(\theta_c-1)(Z+1)\bigr)$.
Using $P(s)\le\theta$ and $h_1-h_{P(s)}\le(\theta_c-1)\xi^{-2}$ gives
the obstacle and boundary orders
\[
 F\ge h_\theta,\qquad
 F(z,0)\ge h_1(z)=v(z,0),\qquad
 F(Z,s)\ge h_{P(s)}(Z)+\frac{\theta_c-1}{(Z+1)^2}\ge h_1(Z)\ge v(Z,s),
\]
while \eqref{eq:base-residual} and \eqref{eq:perturb} give, on $\{v>F\}$,
\[
 \mathcal P(F)\ge
 \bigl[-R\sigma^2\theta_c^2+(B_0-16C_0)K e^{B_0s}\bigr]\xi^{-3}\ge0.
\]
Tail comparison yields $v(z,s_0)\le h_\theta(z)+K e^{B_0\tau}\xi^{-3}$
for all $z\ge Z$.

\emph{Upper bound after the cutoff time.}
For $\delta:=s-s_0\ge0$, choose
$H_0>\max\bigl(K e^{B_0\tau},4(\theta_c-1)(Z+1)\bigr)$, and define
\[
 b_*:=k_1\delta\xi,\qquad u:=(\sqrt{H_0}-b_*)^+,\qquad
 r_*:=e^{B_1\delta}u^2\xi^{-3},\qquad F:=h_\theta+r_*.
\]
At $\delta=0$, $F$ dominates the estimate just obtained at $s_0$; at
$z=Z$, whenever $k_1\delta(Z+1)\le\sqrt{H_0}/2$ we have $u^2\ge H_0/4$
and hence $F(Z,s)\ge h_1(Z)\ge v(Z,s)$. Where $u>0$, direct
differentiation gives
\begin{align*}
 \partial_s r_*&=B_1r_*-2k_1e^{B_1\delta}u\xi^{-2},\\
 \xi\partial_z r_*&=-e^{B_1\delta}\xi^{-3}(3u^2+2b_*u),\\
 \xi^2\partial_{zz}r_*&=e^{B_1\delta}\xi^{-3}(12u^2+12b_*u+2b_*^2).
\end{align*}
Using $16u^2+14b_*u+2b_*^2\le 23(u^2+b_*^2)$ (by $2b_*u\le u^2+b_*^2$)
and $b_*^2\le k_1\delta\xi\sqrt{H_0}$ on $\{u>0\}$, \eqref{eq:perturb}
yields on $\{v>F,\ u>0\}$
\[
 \mathcal P(F)\ge c_*\xi^{-2}
 +e^{B_1\delta}\Bigl[(B_1-23C_0)u^2\xi^{-3}
       -(2+23C_0\delta)k_1\sqrt{H_0}\,\xi^{-2}\Bigr].
\]
Where $b_*>\sqrt{H_0}$, $r_*\equiv0$ and $\mathcal P(F)=\mathcal P(h_\theta)>0$;
since $x\mapsto(x^+)^2$ is $C^1$ with locally bounded weak second
derivative, $\{b_*=\sqrt{H_0}\}$ contributes no singular residual.
Choose $B_1>23C_0$, $\delta_*>0$ with $e^{B_1\delta_*}\le2$, and then
$k_1>0$ (all independent of $\theta$) such that
\[
 k_1\delta_*(Z+1)\le\sqrt{H_0}/2,\qquad
 2(2+23C_0\delta_*)k_1\sqrt{H_0}\le c_*/2.
\]
Tail comparison on $[s_0,\min(\tau,s_0+\delta_*)]$ yields
$h_\theta\le v\le F$, so $v=h_\theta$ whenever
$0<\delta\le\min(\delta_*,\tau-s_0)$ and
$\xi\ge\max\bigl(Z+1,\sqrt{H_0}/(k_1\delta)\bigr)$.

Finally, for $\theta$ sufficiently close to $\theta_c$ from below that
$\tau-s_0\le\delta_*$, evaluating at $\delta=\tau-s_0$ ($s=\tau$) and
converting to ask units via $\overline x_b=\widehat x_b/\theta$ from
\eqref{eq:bid-boundaries} and \eqref{eq:ask-boundary} gives
\begin{align*}
 \frac{\Delta}{m\theta_c}&\le\tau-s_0=\frac1m\log\frac{\theta_c}{\theta}
  \le\frac{\Delta}{m\theta},\\
 \frac{k_0\tau}{2\Delta}&<1+\widehat x_b(t;\theta)
  \le\max\!\left(Z+1,\,\frac{m\theta_c\sqrt{H_0}}{k_1\Delta}\right),\\
 1+\overline x_b(t;\theta)&=1+\frac{\widehat x_b(t;\theta)}{\theta}
  =\frac{(1+\widehat x_b(t;\theta))+(\theta-1)}{\theta},
\end{align*}
which, since $1<\theta<\theta_c$, establishes \eqref{eq:buyrate}.
\end{proof}

\section*{Use of artificial intelligence}
The author used OpenAI Codex for literature organization, mathematical
derivations, code development, numerical checks, and editing, and takes
responsibility for the manuscript.

\section*{Data and code availability}
The ancillary files include the numerical routines, calibration
records, plotting scripts, and Supplementary Tables~S1--S7. The
accompanying documentation describes the computational environment,
replication steps, and table contents. The symbolic verification script
checks algebraic identities in the marginal comparison, the elimination
of purchases, and the barrier constructions.

\bibliographystyle{plainnat}
\bibliography{references}

@article{AkianMenaldiSulem1996,
  author  = {Akian, M. and Menaldi, J. L. and Sulem, A.},
  year    = {1996},
  title   = {On an investment--consumption model with transaction costs},
  journal = {SIAM Journal on Control and Optimization},
  volume  = {34},
  pages   = {329--364},
  doi     = {10.1137/S0363012993247159}
}

@article{Bichuch2012,
  author  = {Bichuch, M.},
  year    = {2012},
  title   = {Asymptotic analysis for optimal investment in finite time with transaction costs},
  journal = {SIAM Journal on Financial Mathematics},
  volume  = {3},
  pages   = {433--458},
  doi     = {10.1137/100808046}
}

@article{ChoiSirbuZitkovic2013,
  author  = {Choi, J. H. and S{\^{\i}}rbu, M. and {\v{Z}}itkovi{\'c}, G.},
  year    = {2013},
  title   = {Shadow prices and well-posedness in the problem of optimal investment and consumption with transaction costs},
  journal = {SIAM Journal on Control and Optimization},
  volume  = {51},
  pages   = {4414--4449},
  doi     = {10.1137/120881373}
}

@article{CvitanicKaratzas1996,
  author  = {Cvitani{\'c}, J. and Karatzas, I.},
  year    = {1996},
  title   = {Hedging and portfolio optimization under transaction costs: A martingale approach},
  journal = {Mathematical Finance},
  volume  = {6},
  pages   = {133--165},
  doi     = {10.1111/j.1467-9965.1996.tb00075.x}
}

@article{DaiJiangLiYi2009,
  author  = {Dai, M. and Jiang, L. and Li, P. and Yi, F.},
  year    = {2009},
  title   = {Finite horizon optimal investment and consumption with transaction costs},
  journal = {SIAM Journal on Control and Optimization},
  volume  = {48},
  pages   = {1134--1154},
  doi     = {10.1137/070703685}
}

@article{DaiYang2016,
  author  = {Dai, M. and Yang, Z.},
  year    = {2016},
  title   = {A note on finite horizon optimal investment and consumption with transaction costs},
  journal = {Discrete and Continuous Dynamical Systems -- B},
  volume  = {21},
  pages   = {1445--1454},
  doi     = {10.3934/dcdsb.2016005}
}

@article{DaiYi2009,
  author  = {Dai, M. and Yi, F.},
  year    = {2009},
  title   = {Finite-horizon optimal investment with transaction costs: A parabolic double obstacle problem},
  journal = {Journal of Differential Equations},
  volume  = {246},
  pages   = {1445--1469},
  doi     = {10.1016/j.jde.2008.11.003}
}

@article{DaiZhong2010,
  author  = {Dai, M. and Zhong, Y.},
  year    = {2010},
  title   = {Penalty methods for continuous-time portfolio selection with proportional transaction costs},
  journal = {Journal of Computational Finance},
  volume  = {13},
  pages   = {1--31},
  doi     = {10.21314/JCF.2010.221}
}

@article{DavisNorman1990,
  author  = {Davis, M. H. A. and Norman, A. R.},
  year    = {1990},
  title   = {Portfolio selection with transaction costs},
  journal = {Mathematics of Operations Research},
  volume  = {15},
  pages   = {676--713},
  doi     = {10.1287/moor.15.4.676}
}

@article{DumasLuciano1991,
  author  = {Dumas, B. and Luciano, E.},
  year    = {1991},
  title   = {An exact solution to a dynamic portfolio choice problem under transactions costs},
  journal = {The Journal of Finance},
  volume  = {46},
  pages   = {577--595},
  doi     = {10.1111/j.1540-6261.1991.tb02675.x}
}

@article{GerholdMuhleKarbeSchachermayer2012,
  author  = {Gerhold, S. and Muhle-Karbe, J. and Schachermayer, W.},
  year    = {2012},
  title   = {Asymptotics and duality for the {Davis} and {Norman} problem},
  journal = {Stochastics},
  volume  = {84},
  pages   = {625--641},
  doi     = {10.1080/17442508.2011.619699}
}

@article{HobsonTseZhu2019,
  author  = {Hobson, D. and Tse, A. S. L. and Zhu, Y.},
  year    = {2019},
  title   = {Optimal consumption and investment under transaction costs},
  journal = {Mathematical Finance},
  volume  = {29},
  pages   = {483--506},
  doi     = {10.1111/mafi.12187}
}

@article{JanecekShreve2004,
  author  = {Jane{\v{c}}ek, K. and Shreve, S. E.},
  year    = {2004},
  title   = {Asymptotic analysis for optimal investment and consumption with transaction costs},
  journal = {Finance and Stochastics},
  volume  = {8},
  pages   = {181--206},
  doi     = {10.1007/s00780-003-0113-4}
}

@article{KallsenMuhleKarbe2010,
  author  = {Kallsen, J. and Muhle-Karbe, J.},
  year    = {2010},
  title   = {On using shadow prices in portfolio optimization with transaction costs},
  journal = {The Annals of Applied Probability},
  volume  = {20},
  pages   = {1341--1358},
  doi     = {10.1214/09-AAP648}
}

@article{KallsenMuhleKarbe2017,
  author  = {Kallsen, J. and Muhle-Karbe, J.},
  year    = {2017},
  title   = {The general structure of optimal investment and consumption with small transaction costs},
  journal = {Mathematical Finance},
  volume  = {27},
  pages   = {659--703},
  doi     = {10.1111/mafi.12106}
}

@article{LiuLoewenstein2002,
  author  = {Liu, H. and Loewenstein, M.},
  year    = {2002},
  title   = {Optimal portfolio selection with transaction costs and finite horizons},
  journal = {The Review of Financial Studies},
  volume  = {15},
  pages   = {805--835},
  doi     = {10.1093/rfs/15.3.805}
}

@article{MagillConstantinides1976,
  author  = {Magill, M. J. P. and Constantinides, G. M.},
  year    = {1976},
  title   = {Portfolio selection with transactions costs},
  journal = {Journal of Economic Theory},
  volume  = {13},
  pages   = {245--263},
  doi     = {10.1016/0022-0531(76)90018-1}
}

@article{Merton1971,
  author  = {Merton, R. C.},
  year    = {1971},
  title   = {Optimum consumption and portfolio rules in a continuous-time model},
  journal = {Journal of Economic Theory},
  volume  = {3},
  pages   = {373--413},
  doi     = {10.1016/0022-0531(71)90038-X}
}

@misc{MiaoZhang2026,
  author       = {Miao, Y. and Zhang, Q.},
  year         = {2026},
  title        = {Optimal investment and consumption strategies with general cost structure under {CRRA} utility},
  howpublished = {arXiv:2304.07672},
  note         = {Revised June 2026},
  url          = {https://arxiv.org/abs/2304.07672}
}

@article{QianLi2026,
  author  = {Qian, S. and Li, J.},
  year    = {2026},
  title   = {Comparative statics of trading boundary in finite-horizon portfolio selection problem with proportional transaction costs},
  journal = {Mathematics and Financial Economics},
  volume  = {20},
  pages   = {259--282},
  doi     = {10.1007/s11579-026-00415-8}
}

@article{ShreveSoner1994,
  author  = {Shreve, S. E. and Soner, H. M.},
  year    = {1994},
  title   = {Optimal investment and consumption with transaction costs},
  journal = {The Annals of Applied Probability},
  volume  = {4},
  pages   = {609--692},
  doi     = {10.1214/aoap/1177004966}
}

@article{TaksarKlassAssaf1988,
  author  = {Taksar, M. and Klass, M. J. and Assaf, D.},
  year    = {1988},
  title   = {A diffusion model for optimal portfolio selection in the presence of brokerage fees},
  journal = {Mathematics of Operations Research},
  volume  = {13},
  pages   = {277--294},
  doi     = {10.1287/moor.13.2.277}
}

@article{Yang2025,
  author  = {Yang, W.},
  year    = {2025},
  title   = {Evaluation of optimal selling and buying boundaries in optimal investment with transaction costs},
  journal = {Mathematics and Financial Economics},
  volume  = {19},
  pages   = {381--406},
  doi     = {10.1007/s11579-025-00385-3}
}

@article{HerdegenHobsonTse2026,
  author = {Herdegen, M. and Hobson, D. and Tse, A. S. L.},
  title = {Portfolio optimisation under transaction costs with recursive preferences},
  journal = {Transactions of the American Mathematical Society},
  year = {2026},
  volume = {379},
  pages = {8163--8240},
  doi = {10.1090/tran/9736}
}

@book{GilbargTrudinger2001,
  author    = {Gilbarg, D. and Trudinger, N. S.},
  year      = {2001},
  title     = {Elliptic Partial Differential Equations of Second Order},
  series    = {Classics in Mathematics},
  publisher = {Springer},
  address   = {Berlin}
}

@book{KaratzasShreve1991,
  author    = {Karatzas, I. and Shreve, S. E.},
  year      = {1991},
  title     = {Brownian Motion and Stochastic Calculus},
  edition   = {2nd},
  series    = {Graduate Texts in Mathematics},
  volume    = {113},
  publisher = {Springer},
  address   = {New York}
}

@book{LadyzenskajaSolonnikovUralceva1968,
  author    = {Lady{\v{z}}enskaja, O. A. and Solonnikov, V. A. and Ural'ceva, N. N.},
  year      = {1968},
  title     = {Linear and Quasilinear Equations of Parabolic Type},
  series    = {Translations of Mathematical Monographs},
  volume    = {23},
  publisher = {American Mathematical Society},
  address   = {Providence, RI}
}
\end{document}